\documentclass[review]{elsarticle}

\usepackage[left=1in, right=1in, top=1in, bottom=1in]{geometry}
\usepackage[utf8]{inputenc}
\usepackage{lineno}
\usepackage{graphicx}
\usepackage{subcaption}
\usepackage{amsmath}
\usepackage{upgreek}
\usepackage{bm}
\usepackage[version=4]{mhchem}
\usepackage{siunitx}
\usepackage{longtable,tabularx,makecell}
\usepackage{hyperref}
\usepackage{xcolor}
\usepackage[percent]{overpic}
\usepackage{amssymb}

\modulolinenumbers[5]
\definecolor{ABReviewRed}{rgb}{1,0,0}
\definecolor{ABReviewBlue}{rgb}{0,0,1}
\definecolor{ABReviewMagenta}{rgb}{1,0,1}
\definecolor{ABReviewCyan}{rgb}{0,0.7,0.7}
\definecolor{ABReviewGreen}{rgb}{0,0.7,0}
\newif\ifABreview
\ABreviewtrue
\newif\ifABreviewOLD
\ABreviewOLDfalse

\protected\long\def\KOLD#1{\ifABreviewOLD{\color{ABReviewRed}#1}\fi}
\protected\long\def\KCHECK#1{{\ifABreview\color{ABReviewMagenta}\fi#1}}
\usepackage{overpic,trimclip,pgffor,xcolor}

\NewDocumentCommand{\SBLIaxes}{m m m s}{%
  \put(#1,#2){%
    \begin{picture}(0,0)
      \color{black}\linethickness{0.4pt}
      \put(0,0){\framebox(88.3,19){}}
      \foreach \yy/\val/\valstar in {0/0/0,4.75/2.5/2,9.5/5/4,14.25/7.5/6,19/10/8}{%
        \put(0,\yy){\line(-1,0){0.8}}%
        \put(-1.35,\yy){\makebox(0,0)[r]{\scriptsize $\IfBooleanTF{#4}{\valstar}{\val}$}}%
      }%
      \put(-5.35,9.5){\makebox(0,0){\footnotesize $\IfBooleanTF{#4}{y^*}{\frac{y}{\delta}}$}}%
      \foreach \xx/\val in {9.1/-20,17.8/-15,26.8/-10,35.7/-5,44.6/0,
                           53.3/5,62.1/10,71.1/15,79.9/20}{%
        \put(\xx,0){\line(0,-1){0.8}}%
        \ifnum#3=1\relax
          \put(\xx,-1.25){\makebox(0,0)[t]{\scriptsize $\val$}}%
        \fi
      }%
      \ifnum#3=1\relax
        \put(44.6,-4.4){\makebox(0,0)[t]{\footnotesize $\IfBooleanTF{#4}{x^*}{\frac{x}{\delta}}$}}%
      \fi
    \end{picture}%
  }%
}

\begin{document}

\begin{frontmatter}

\title{
Fully Coupled Aero--Thermo--Elastic Investigation of Shock-Induced Panel Oscillations over a Turbulent Boundary Layer}

\author[inst1]{Akash K. Mittal\fnref{eq}}
\author[inst1]{Al Shahriar\fnref{eq}}
\author[inst1]{Kourosh Shoele\corref{cor1}}

\cortext[cor1]{Corresponding author. Email address: \href{mailto:kshoele@eng.famu.fsu.edu}{kshoele@eng.famu.fsu.edu}}
\fntext[eq]{These authors contributed equally to this work.}

\affiliation[inst1]{
organization={Department of Mechanical and Aerospace Engineering, Joint College of Engineering, Florida State University-Florida A\&M University},
city={Tallahassee},
state={Florida},
postcode={32310},
country={USA}
}

\begin{abstract}
In shock-wave/turbulent-boundary-layer interactions (STBLIs) over compliant panels, shock-induced separation can generate unsteady pressure loads that drive panel oscillations. Heat transfer between the flow and the panel makes this coupled response sensitive to the panel's thermal boundary condition, which matters when predicting aerothermal loads and structural response in high-speed vehicles.
We simulate three-dimensional shock-wave/turbulent-boundary-layer
interaction (STBLI) at Mach~2 over a clamped panel with
adiabatic, cooled, and heated back-face conditions. A partitioned
fluid--thermal--structure interaction framework couples a
finite-difference compressible flow solver with a finite-element
thermoelastic solver through the exchange of aerodynamic loads,
wall motion, and thermal conditions at the interface. The
solid model includes thermal expansion and thermally induced
stresses with fixed material properties.
We compare mean velocity and Reynolds
normal and shear stresses to characterize the boundary-layer
response. Proper orthogonal decomposition (POD) of the
wall-normal panel displacement identifies the dominant
deformation patterns.
Relative to the adiabatic case, cooling strengthens
streamwise velocity fluctuations in the recirculation
region and increases the relative weight of higher
deformation modes. Heating reduces near-wall streamwise
and spanwise velocity fluctuations and produces larger
departures from the adiabatic mean velocity profiles than
cooling does in the recirculation region and downstream.
With the mean retained in the POD snapshots, the leading
mode largely reflects the mean panel deflection in all
three cases.
We adapt a pressure partitioning method (PPM) to the
three-dimensional turbulent interaction and examine surface
pressure contributions associated with unsteadiness, density
gradients, vorticity, boundary terms, and viscosity. Near the
onset of the interaction, the density-gradient term shows a
pronounced low-frequency signature in its variance-normalized
spectrum.
These findings show that 
the propagation speeds inferred from surface-pressure
fluctuations along the panel midspan vary little with
thermal loading within and downstream of the separation
region.
\end{abstract}

\begin{keyword}
Shock-wave/turbulent-boundary-layer interaction \sep fluid--thermal--structure interaction \sep compliant panel \sep aero--thermo--elasticity 
\sep pressure partitioning method
\end{keyword}

\end{frontmatter}


\section{Introduction}
Shock-wave/turbulent-boundary-layer interactions (STBLIs) occur in supersonic and hypersonic flows and remain an active area of research after more than seven decades. These interactions pose challenges for high-speed vehicles and turbomachinery in flows over airfoils and flight control surfaces and through rocket nozzles and high-speed engine inlets \cite{gaitonde2015progress,gaitonde2022dynamics,niessen_2017,delery2009some,dolling2001fifty}.
In 2001, Dolling reviewed the state of STBLI research, summarizing the principal physical mechanisms, discussing problems that had been resolved and those that remained open, and outlining directions for further work \cite{dolling2001fifty}. The flow and thermal responses associated with STBLIs include the formation of separation bubbles, low-frequency oscillations, and local peaks in wall heating \cite{babinsky2011shock}.
Much of the literature has focused on the flow physics of shock interactions over rigid walls. Numerical and experimental studies have examined interactions with laminar \cite{pagella2002numerical,robinet2007bifurcations,guiho2016instabilities,gs2017global,shahriar2018aero,sansica2014forced}, turbulent \cite{ganapathisubramani2007effects,wu2007direct,delery2009some,touber2009large,nichols2017stability,priebe2012low,piponniau2009simple,pirozzoli2006direct}, and transitional \cite{benay2006shock,sandham2014transitional,shinde2018panel} boundary layers.
Numerical studies have used techniques such as large-eddy simulation (LES) \cite{agostini2012zones,aubard2013large,grilli2012analysis,touber2009large,garnier2009stimulated} and direct numerical simulation (DNS) \cite{fang2014investigation,pirozzoli2006direct,wu2008analysis}.
 
In many high-speed applications, wall compliance allows panel motion to alter the boundary-layer dynamics and feed back on STBLI unsteadiness. The canonical panel-flutter problem provides a framework for studying this aeroelastic coupling \cite{ostoich2013interaction,vedeneev2012panel,sander1973finite}.
Unsteady pressure loads can force panel oscillations, and fluid--structure feedback can lead to self-excited flutter. Identifying flutter requires evidence of an aeroelastic instability. Ostoich et al.~\cite{ostoich2013interaction} observed growth of initially low-amplitude unstable modes in the boundary layer as the panel developed a wave-like deflection and the shocks oscillated.

Early studies of STBLI over compliant panels showed that deformation can alter the shock system. Using an inviscid formulation, Visbal et al.~\cite{visbal2012interaction} found that flutter-induced traveling waves can propagate through the expansion fan, reattachment region, and reflected shock, with shock strength affecting both the amplitude and frequency of the resulting limit-cycle oscillations. A subsequent viscous study coupled a Navier--Stokes solver with the nonlinear von K\'arm\'an plate equations and reported nonperiodic self-excited oscillations, suggesting a possible role for aeroelastic panels in passive flow control~\cite{visbal2014viscous}.
Subsequent studies clarified how panel deformation changes the interaction topology.
Willems et al.~\cite{willems2013shock} linked pressure-induced static deflection and the resulting tensile and bending loads to the excitation of panel modes. Brouwer et al.~\cite{brouwer2017interplay} showed that both static and dynamic deformation influence the extent of the separation bubble. More recent efforts indicate that panel deformation can change the size of the interaction region, shift shock-induced high-pressure loading downstream, and concentrate pressure--structure coupling in the dominant deformation modes~\cite{Kokkinakis2025AeroelasticEffectsFlexiblePanels}.

In transitional and turbulent STBLI, unsteadiness in separation, reattachment, and the separated shear layer contributes to the pressure loading that excites the panel.
In a transitional interaction, Shinde et al.~\cite{shinde2018panel} observed increased downstream skin friction and a concentration of spectral energy near reattachment. Pasquariello et al.~\cite{pasquariello2018analysis} showed that panel oscillations can generate compression and expansion waves that amplify separation-shock unsteadiness.
Kronheimer et al.~\cite{Kronheimer2025AeroelasticCouplingSBLI} showed that panel motion can couple strongly to separation and shock motion, making two-way coupling important when deformation appreciably changes the flow. When that feedback is weak, one-way FSI analyses can isolate the panel response to turbulent shock loading or the flow response to prescribed panel motion~\cite{Suri2026OneWayCompliantPanels}.
Experimental and data-driven studies have also highlighted the roles of boundary-layer thickness and pressure-field structure in panel excitation~\cite{freydin2022response}. Gao et al.~\cite{gao2023high} reported larger pressure fluctuations and changes in separation, suggesting a low-frequency flow response on timescales comparable to those of the panel vibrations.
Using wall-resolved LES of an impinging STBLI, Laguarda et al.~\cite{Laguarda2024shock} found that the mean panel deformation enlarged the separated region and that motion in the first bending mode enhanced separation-shock unsteadiness. Together, these studies show how shock motion and separation shape the pressure loads that excite panel modes, and how the resulting deformation feeds back on the interaction.

In high-enthalpy flows, thermal loading can alter a panel's effective stiffness and modal response, adding to the feedback between the flow and the structure. Aerodynamic loading, heat transfer, and panel deformation span a wide range of timescales. Of particular interest is how the dominant timescale of panel motion compares with that of the low-frequency oscillation of the separation bubble.
When these timescales are comparable, changes in the panel's thermal state can influence how its motion couples to the separated flow \cite{Meng2025AerothermoelasticSharpFinSBLI}. Experiments at Mach~5.33 revealed strong coupling between the flow and panel oscillations, along with substantial changes in panel stiffness under thermal loading \cite{daub2022experiments}. Gaitonde and Adler~\cite{gaitonde2022dynamics} highlighted amplification at frequencies below those characteristic of boundary-layer turbulence and noted the challenges of accounting for wall thermal conditions and localized heating in STBLIs.
For a swept STBLI induced by a sharp fin, Meng et al.~\cite{Meng2025AerothermoelasticSharpFinSBLI} found that aeroelastic coupling alone produced small panel deformations and limited changes to the flow. Including thermal coupling substantially increased panel deformation, weakened the quasi-conical symmetry of the flow, disrupted the $\lambda$-shock system, and produced an irregular three-dimensional separation region.

Thermally induced changes in panel stiffness and vibration are also relevant to fatigue assessment in high-speed flows~\cite{spottswood2019exploring,thornton1992thermal}. Fluid--thermal--structural models have been developed to examine how aerodynamic heating and structural deformation interact in high-speed configurations~\cite{culler2011fluid,culler2010studies,culler2010coupled,purwar2017methodology}. Analytical and combined numerical--analytical approaches make these calculations tractable by simplifying aspects of the flow or structural response. For compliant panels under STBLI, the modeling challenge is to capture how heating changes the panel dynamics and how the resulting deformation feeds back on shock motion and separation.

The need for advanced theoretical frameworks is underscored by the increasing complexity of modern aerospace applications, where precise control of thermal and structural interactions is crucial for performance and safety. To examine how heating and cooling change the interaction, we model the exchange of aerodynamic loads, wall motion, and heat at the fluid--solid interface. Surface pressure plays a direct role in this feedback because it loads the panel and responds to changes in the flow as the panel deforms. Examining the pressure field can therefore help explain how thermal loading changes the coupled response.

We use a pressure partitioning method (PPM) to examine how different flow quantities contribute to the surface pressure in STBLIs. The method draws on the aerodynamic force theory reviewed by Chang et al.~\cite{Chang1998aerodynamics}, in which an auxiliary potential relates terms in the force decomposition to flow quantities such as vorticity and dilatation.
Tavanashad and Shoele.~\cite{Vahid2021PPM} applied pressure partitioning to a two-dimensional shock-wave/laminar-boundary-layer interaction over a flexible plate. We adapt their formulation to the surface pressure on a compliant panel in a three-dimensional compressible turbulent flow. The decomposition allows us to examine which pressure terms show a pronounced low-frequency signature and where that signature appears within the interaction region.

The present study examines three-dimensional turbulent STBLI over a thermally active compliant panel using a coupled aero-thermoelastic framework. Previous studies have characterized turbulent shock interactions over rigid walls, the aeroelastic response of compliant panels under adiabatic or isothermal conditions, and the thermoelastic response of structures in high-speed flows. Bringing these aspects together allows us to examine how the thermal boundary condition affects both the separated flow and the panel that it loads.
A central question is how heating and cooling change the dominant patterns of panel deformation and their relative contributions as the separated flow responds to the panel motion. Building on our previous work~\cite{shahriar2018aero,SHAHRIAR2024104047}, we simulate an impinging shock in a Mach~2 turbulent boundary layer over a compliant panel with adiabatic, cooled, and heated back-face conditions. The coupled calculation accounts for the exchange of aerodynamic loads, wall motion, and heat at the fluid--solid interface, with thermal expansion and thermally induced stresses represented using fixed solid material properties.
We use the rigid-wall and adiabatic compliant-panel cases to assess the effect of compliance, then compare the three compliant-panel cases to determine how heating and cooling change the mean velocity, Reynolds stresses, and dominant deformation patterns. Pressure partitioning complements these comparisons by showing how low-frequency signatures and propagation behavior differ among the terms that contribute to the surface pressure. These results provide a basis for assessing unsteady pressure loads and panel deformation together when evaluating compliant surfaces in high-speed flows.

\section{Formulation and computational setup}
We couple a finite-difference flow solver to a finite-element thermoelastic solver using a partitioned approach~\cite{heil2008solvers}. Each solver advances its own governing equations, and the two solvers exchange aerodynamic loads, wall motion, and thermal data at the fluid--solid interface. 

\subsection{Flow solver}
The flow solver combines a sharp-interface immersed boundary formulation with a sixth-order compact central finite-difference scheme for spatial discretization \citep{lele1992compact,bhardwaj2014computational,bhardwaj2012benchmarking}. Time integration uses a third-order total variation diminishing Runge--Kutta method (RK3-TVD) \citep{gottlieb1998total}.
The flow equations are nondimensionalized using the inflow boundary-layer thickness $\delta$ and the free-stream velocity $U_\infty$, temperature $T_\infty$, density $\rho_\infty$, dynamic viscosity $\mu_\infty$, and thermal conductivity $\kappa_\infty$. The dimensional free-stream quantities satisfy $p_\infty=\rho_\infty R T_\infty$, where $R$ is the specific gas constant.
\begin{equation}
\label{NondimIndependent}
\tilde{\boldsymbol{x}}  ={\frac{\boldsymbol{x}}{\delta}}, \quad {\tilde{t}}=\frac{t}{\delta / U_\infty},\quad  \tilde{\rho}= \frac{\rho}{\rho_{\infty}}, \quad \tilde{\boldsymbol{u}} = \frac{\boldsymbol{u}}{U_\infty}, \quad  \tilde{{p}}  ={\frac{{p}}{\rho_\infty U_\infty^2}}
, \quad 
{\tilde{T}}=\frac{T}{T_\infty}, \quad  \tilde{{E}}  ={\frac{E}{U_\infty^2}}, \quad  \tilde{\mu}= \frac{\mu}{\mu_{\infty}},\quad \tilde{{\kappa}} = \frac{{\kappa}}{\kappa_\infty}
\end{equation}
Here $\rho$, $\boldsymbol{u}$, $p$, $T$, $E$, $\mu$, and $\kappa$ denote density, velocity, pressure, temperature, total energy per unit mass, dynamic viscosity, and thermal conductivity, respectively. The tildes are omitted from nondimensional quantities hereafter. The nondimensional conservation equations for mass, momentum, and total energy of a calorically perfect gas are

\begin{equation}
\label{fgoverning1}
\frac{\partial \rho}{ \partial t} + \boldsymbol{\nabla} \cdot (\rho \boldsymbol{u}) = 0 ,\\
\end{equation}
\begin{equation}
\label{fgoverning2}
\frac{\partial (\rho \boldsymbol{u})}{ \partial t} + \boldsymbol{\nabla} \cdot \left[\rho \boldsymbol{u} \otimes \boldsymbol{u} + p\mathbf{I} - \frac{1}{\text{Re}} \boldsymbol{\upsigma}_f\right] = 0 ,\\
\end{equation}
 \begin{equation}
\label{fgoverning3}
\frac{\partial \left(\rho E\right)}{ \partial t} + \boldsymbol{\nabla} \cdot \left[ (\rho E + p)\,\boldsymbol{u} - \frac{1}{\text{Re}} \KOLD{(\boldsymbol{\upsigma}_f \odot \boldsymbol{u})} {(\boldsymbol{\upsigma}_f \cdot \boldsymbol{u})} + \frac{1}{\text{Re}\,\text{Pr}\,(\gamma-1)\,\text{Ma}^2} \,\boldsymbol{q} \right] = 0 ,
\end{equation}
The specific heat ratio $\gamma=c_{p,\infty}/c_{v,\infty}$ is held constant at $1.4$. The free-stream Mach number, the Reynolds number based on $\delta$, and the Prandtl number are defined as \begin{equation}\label{Nondim}
\mathrm{Ma}=\frac{U_\infty}{c_\infty},\qquad \mathrm{Re}=\frac{\rho_\infty U_\infty\delta}{\mu_\infty},\qquad \mathrm{Pr}=\frac{\mu_\infty c_{p,\infty}}{\kappa_\infty},
\end{equation} 
where $c_\infty$ is the free-stream speed of sound. The Prandtl number is fixed at $0.72$ over the temperature range considered.

The nondimensional total energy per unit mass and the ideal-gas equation of state are given by \begin{equation}
\label{totalEnergy}E=\frac{p}{\rho(\gamma-1)}+\frac{1}{2}\boldsymbol{u}\cdot\boldsymbol{u},\qquad p=\frac{\rho T}{\gamma\,\mathrm{Ma}^2}.
\end{equation}

The viscous stress tensor $\boldsymbol{\upsigma}_f$ and the heat flux $\boldsymbol{q}$ are defined as,
\begin{equation}
\label{heatflux}
\begin{gathered}
\boldsymbol{\upsigma}_f\,=\,2\left(\mu+\mu^*\right)\,\mathbf{S}+\left(\beta^*-\frac{2}{3}\mu\right)(\boldsymbol{\nabla}\cdot \boldsymbol{u}) \textbf{I},\\
\boldsymbol{q}\,=\,-\left(\kappa+\kappa^*\right) \boldsymbol{\nabla} T
\end{gathered}
 \end{equation}
where the strain rate tensor is,
\begin{equation}
\label{strainRateTensor}
\mathbf{S} = \frac{1}{2}\left[\boldsymbol{\nabla} \otimes \boldsymbol{u} + (\boldsymbol{\nabla} \otimes \boldsymbol{u})^T \right]
\end{equation}
and  $\mu$ and $\kappa$ are the scaled dynamic viscosity and thermal conductivity, defined based on Sutherland’s formula. In addition, $\mu^*$, $\beta^*$ and $\kappa^*$ are the artificial shear viscosity, artificial bulk viscosity, and artificial thermal diffusivity defined on a non-uniform Cartesian grid as \cite{cook2005hyperviscosity,cook2004high,fiorina2007artificial,kawai2007localized},
\begin{equation}
\label{artviscoeff}
\mu^* = C_{\mu} \, \rho\overline{|\boldsymbol{\nabla}^4 \mathbf{S}| \Delta^{6} }, \hspace{1cm}
\beta^* = C_{\beta} \,  \rho\overline{|\boldsymbol{\nabla}^4 \mathbf{S} | \Delta^{6}}, \hspace{1cm}
\kappa^* = C_{\kappa}\, \frac{\rho\,c}{T}\overline{\left|\boldsymbol{\nabla}^4 \left(\frac{RT}{\gamma-1}\right)\right|\Delta^{5}}
\end{equation}
Here $\Delta$ denotes the grid-spacing measure, and the overbar denotes an approximate truncated Gaussian filter. The coefficients are set to $C_\mu=0.002$, $C_\beta=1.0$, and $C_\kappa=0.01$, following Kawai and Lele~\cite{kawai2007localized}. The fourth derivatives in Eq.~\eqref{artviscoeff} are evaluated using the central compact scheme~\cite{lele1992compact}.

\subsection{Solid Solver}

In the present study, the geometric nonlinearity is retained by formulating the constitutive relation in terms of the Green--Lagrange strain tensor $\mathbf{E}$ and the second Piola--Kirchhoff stress tensor $\mathbf{S}$. The elastic strain $\mathbf{E}_e$ is obtained by subtracting the thermal strain $\mathbf{E}_T$ from the total strain,
\begin{equation}
\mathbf{S}=\mathbb{C}:\mathbf{E}_e,\qquad
\mathbf{E}_e=\mathbf{E}-\mathbf{E}_T,\qquad
\mathbf{E}=\frac{1}{2}\left(\mathbf{F}^T\mathbf{F}-\mathbf{I}\right),
\end{equation}
where $:$ denotes double contraction, $\mathbf{F}$ is the deformation gradient from the reference configuration to the current configuration, and $\mathbb{C}$ is the elasticity tensor determined by Young's modulus and Poisson's ratio.
Moreover, the thermal strain is represented using the small-strain approximation for isotropic thermal expansion,
\begin{equation}
\label{eq:thermal_strain}
\mathbf{E}_T=\alpha(T_s-T_{\mathrm{ref}})\mathbf{I},
\end{equation}
where $\alpha$ is the coefficient of linear thermal expansion, $T_s$ is the solid temperature, and $T_{\mathrm{ref}}$ is the initial reference temperature of the panel. The reference temperature is set to the turbulent recovery temperature $T_r$, or $T_r/T_\infty$ when temperatures are expressed in free-stream units. The recovery factor is taken to be $\mathrm{Pr}^{1/3}$.

The nondimensional equation of motion for the solid displacement $\boldsymbol{d}$ is written in terms of the Cauchy number $C_a$ and the mass number $M^*$,
\begin{equation}
\frac{d^2\boldsymbol{d}}{dt^2}
=\frac{M^*}{C_a}\,\boldsymbol{\nabla}\cdot\boldsymbol{\upsigma}_s+\boldsymbol{f}_s,
\qquad
C_a=\frac{\rho_\infty U_\infty^2}{E},
\qquad
M^*=\frac{\rho_\infty}{\rho_s}.
\end{equation}
Here $\boldsymbol{\upsigma}_s$ is the solid Cauchy stress normalized by Young's modulus $E$, and $\rho_s$ is the solid density. The displacement and time are scaled by $\delta$ and $\delta/U_\infty$, respectively, and $\boldsymbol{f}_s$ is the nondimensional body force per unit mass.
Moreover, here the panel is considered as a conductive material with a small thermal expansion coefficient. The transient heat conduction problem in the compliant surface can be represented by the local heat balance equation as follows,
Transient heat conduction within the panel is governed by the local energy balance, written here in dimensional form,
\begin{equation}
\label{eq:solid_heat_conduction}
\rho_s c_V\frac{\partial T_s}{\partial t}
+\boldsymbol{\nabla}\cdot\boldsymbol{q}_s-Q=0.
\end{equation}
The product $\rho_s c_V$ is the volumetric heat capacity of the solid, where $c_V$ is the specific heat per unit mass, and $Q$ denotes the volumetric heat-generation rate. Heat generation associated with deformation is neglected in the present model. The solid heat flux is given by Fourier's law,
\begin{equation}
\boldsymbol{q}_s=-\boldsymbol{\kappa}_s\boldsymbol{\nabla}T_s,
\end{equation}
where $\boldsymbol{\kappa}_s$ is the $3\times3$ thermal conductivity tensor of the solid.
The heat conduction equation is discretized in space using linear finite elements and integrated in time using the trapezoidal rule.

The solid equations are solved in Tahoe, an open-source, three-dimensional Lagrangian finite-element solver~\cite{osti_1230555}. Galerkin spatial discretization of the structural equations gives the semidiscrete system for the nodal displacement vector $\boldsymbol{X}(t)$,
\begin{equation}
\label{nodalDisplacement}
\mathbf{M}\ddot{\boldsymbol{X}}
+\mathbf{C}\dot{\boldsymbol{X}}
+\boldsymbol{R}(\boldsymbol{X})
=\boldsymbol{F}_s.
\end{equation}
Here $\mathbf{M}$ and $\mathbf{C}$ denote the mass and damping matrices, $\boldsymbol{R}$ is the nonlinear internal-force vector, and $\boldsymbol{F}_s$ is the external nodal-force vector. The structural equations are integrated in time using the Hilber--Hughes--Taylor (HHT) scheme~\cite{hilber1977improved}. Denoting the nodal acceleration, velocity, and displacement at $t_n$ by $\boldsymbol{A}_n$, $\boldsymbol{V}_n$, and $\boldsymbol{D}_n$, respectively, the kinematic updates are
\begin{equation}
\begin{aligned}
\boldsymbol{D}_{n+1}
&=\boldsymbol{D}_n+\Delta t\,\boldsymbol{V}_n
+\Delta t^2\left[\left(\frac{1}{2}-\beta\right)\boldsymbol{A}_n
+\beta\boldsymbol{A}_{n+1}\right],\\
\boldsymbol{V}_{n+1}
&=\boldsymbol{V}_n+\Delta t\left[(1-\gamma)\boldsymbol{A}_n
+\gamma\boldsymbol{A}_{n+1}\right].
\end{aligned}
\end{equation}

The HHT discretization of Eq.~\eqref{nodalDisplacement} is written as
\begin{equation}
\mathbf{M}\boldsymbol{A}_{n+1}
+\mathbf{C}\boldsymbol{V}_{n+1+\alpha_f}
+\boldsymbol{R}_{n+1+\alpha_f}
=\boldsymbol{F}_s(t_{n+1+\alpha_f}),
\end{equation}
where $\boldsymbol{R}_n=\boldsymbol{R}(\boldsymbol{D}_n)$ and the weighted quantities are defined by
\begin{equation}
\begin{aligned}
t_{n+1+\alpha_f}
&=(1+\alpha_f)t_{n+1}-\alpha_f t_n,\\
\boldsymbol{R}_{n+1+\alpha_f}
&=(1+\alpha_f)\boldsymbol{R}_{n+1}-\alpha_f\boldsymbol{R}_n,\\
\boldsymbol{V}_{n+1+\alpha_f}
&=(1+\alpha_f)\boldsymbol{V}_{n+1}-\alpha_f\boldsymbol{V}_n.
\end{aligned}
\end{equation}
At $\alpha_f=0$, these quantities reduce to their values at time level $n+1$.
The HHT parameter $\alpha_f$ controls the numerical damping of high-frequency structural motion. The parameters of the second-order HHT scheme are related by
\begin{equation}
-\frac{1}{3}\leq\alpha_f\leq 0,\qquad
\gamma=\frac{1-2\alpha_f}{2},\qquad
\beta=\frac{(1-\alpha_f)^2}{4}.
\end{equation}
The same time step, $\Delta t=0.014\,\delta/U_\infty$, is used in the fluid and solid solvers.

\subsection{Boundary and Interface Conditions}
The fluid and solid solvers are run in parallel and coupled through the exchange of surface motion, aerodynamic loads, and thermal data at the fluid--solid interface. The interface is represented using a high-order sharp-interface immersed boundary method (IBM). Aerodynamic loads and heat fluxes are evaluated by high-order interpolation of the flow solution near the immersed surface.
The three-dimensional immersed surface is discretized into right triangles with leg lengths of $0.225\delta$ and $0.229\delta$ and a hypotenuse of approximately $0.32\delta$. The central rectangular portion of this surface represents the flexible panel. The motion of its surface nodes is obtained from the corresponding nodes on the top face of the solid mesh.

The panel is discretized on a three-dimensional structured mesh with element dimensions of $0.225\delta$, $0.1\delta$, and $0.229\delta$ in the $x$, $y$, and $z$ directions, respectively. The overall panel dimensions are given in Section~\ref{sec:Results}, and further details of the coupling procedure are given in our previous work~\cite{SHAHRIAR2024104047}.

\subsubsection{Turbulent inflow generation}
Velocity fluctuations are prescribed at the inlet using a synthetic digital-filtering (DF) approach with target statistics from a turbulent boundary-layer dataset~\cite{bernardini2021streams}. The filter is implemented as a sequence of one-dimensional convolutions.
The target Reynolds-stress profiles at the inlet are obtained from direct numerical simulation (DNS) data for a supersonic turbulent boundary layer ~\cite{pirozzoli2011DNSdataset}. The compressible mean inflow profile is constructed from an incompressible Musker profile~\cite{Musker1979} using the van Driest transformation.

The DNS dataset provides wall-normal profiles of the three velocity variances and the streamwise--wall-normal velocity covariance at friction Reynolds numbers ranging from $204$ to $1113$. The target profiles are obtained by linear extrapolation for $Re_\tau=150$ and by linear interpolation between $Re_\tau=251.85$ and $447.76$ for $Re_\tau=300$.

For each velocity fluctuation $j\in\{u',v',w'\}$, let
$\boldsymbol{\ell}_j=(L_x,L_y,L_z)_j/\delta$ denote the normalized integral length scales in the streamwise, wall-normal, and spanwise directions, respectively. The prescribed scales are
\begin{equation}
\begin{aligned}
\boldsymbol{\ell}_{u'} = (0.8,\,0.3,\,0.3),\quad
\boldsymbol{\ell}_{v'} &= 0.7\,\boldsymbol{\ell}_{w'},\quad
\boldsymbol{\ell}_{w'} = (1-\beta)\boldsymbol{\ell}_{i}
                         + \beta\boldsymbol{\ell}_{o},\\
\beta &= \frac{1}{2}\left[1+\tanh\left(\frac{y/\delta-0.2}{0.03}\right)\right].
\end{aligned}
\end{equation}
Here, the outer scales for $w'$ are $\boldsymbol{\ell}_{o}=(0.4,\,0.3,\,0.4)$, and the inner scales are $\boldsymbol{\ell}_{i}=(a,b,a)$, with
$a=\min(150/Re_\tau,0.4)$ and $b=\min(75/Re_\tau,0.3)$.
Using Taylor's frozen-turbulence hypothesis with the convection velocity set to the free-stream velocity $U_\infty$, the characteristic time scale is $(T_c)_j=(L_x)_j/U_\infty$, so that $(T_c)_j U_\infty/\delta=(L_x)_j/\delta$.

In the inflow routine, the temperature perturbation is prescribed from the streamwise velocity fluctuation according to
\begin{equation}\label{eq:T_fluc}
T'=-0.75\,\frac{\gamma-1}{\gamma}\,\widetilde{u}\,u',
\end{equation}
where $\widetilde{u}$ is the Favre mean streamwise velocity and the quantities in this relation are expressed in the solver's internal normalization. The inlet density is then obtained from the ideal-gas equation of state using the inlet temperature and the prescribed free-stream pressure.

\subsubsection{Shock generation and outflow sponge layer}
The Rankine--Hugoniot jump conditions are used to prescribe an oblique shock at the upper boundary, with its nominal impingement location at the center of the compliant panel. A sponge layer is applied near the outflow to reduce spurious reflections~\cite{bodony2006analysis}. The damping parameters are selected through numerical trials to reduce the reflected disturbances~\cite{mani2010reflectivity}.

The sponge occupies the final 20 grid nodes in the streamwise direction. Within this region, the conservative variables are relaxed toward the post-shock state using the spatially varying damping coefficient,
\begin{equation}
\sigma_{\mathrm{sp}}(x)
=0.0008\left(\frac{x-x_s}{x_e-x_s}\right)^3,
\qquad x_s\leq x\leq x_e,
\end{equation}
where $x_s$ and $x_e$ denote the start and end of the sponge, respectively. The damping coefficient is zero outside this interval.

\subsubsection{Interfacial conditions at the fluid--solid interface}

Traction continuity is imposed using a common unit normal $\mathbf{n}$ directed from the solid into the fluid and a common stress scale $\rho_\infty U_\infty^2$,
\begin{equation}
\frac{1}{C_a}\,\boldsymbol{\upsigma}_s\cdot\mathbf{n}
=\left(-p\mathbf{I}+\boldsymbol{\tau}_f\right)\cdot\mathbf{n},
\end{equation}
where $\boldsymbol{\upsigma}_s$ is the solid Cauchy stress normalized by Young's modulus $E$ and $\boldsymbol{\tau}_f$ is the viscous stress used in the fluid traction, normalized by $\rho_\infty U_\infty^2$. The factor $1/C_a$ converts the solid stress to the common traction scale. The no-slip and no-penetration conditions are imposed by matching the fluid velocity $\boldsymbol{u}_f$ to the velocity of the moving panel,
\begin{equation}
\boldsymbol{u}_f=\frac{\partial\boldsymbol{d}}{\partial t},
\end{equation}
where $\boldsymbol{d}$ is the solid displacement at the interface.

In the two-way thermally coupled simulations, the rigid portion of the wall is held at the adiabatic recovery temperature. On the flexible panel, perfect thermal contact and negligible interfacial heat storage give temperature and normal heat-flux continuity,
\begin{equation}
T_f=T_s,\qquad
\boldsymbol{q}_s^{\mathrm{dim}}\cdot\mathbf{n}_s
+\boldsymbol{q}_f^{\mathrm{dim}}\cdot\mathbf{n}_f=0,
\end{equation}
where the heat fluxes are expressed in dimensional units and $\mathbf{n}_s$ and $\mathbf{n}_f=-\mathbf{n}_s$ are the outward unit normals of the solid and fluid domains, respectively.

\subsection{Solver coupling algorithm}
The flow equations are advanced using the current wall temperature and panel kinematics at the fluid--solid interface. The aerodynamic traction and wall heat flux are evaluated from the resulting flow field using the high-order IBM formulation~\cite{seo2011high}. These loads are transferred to the solid solver to advance the panel temperature and deformation.

The solid temperature field is advanced by solving the heat-conduction problem with the transferred heat flux. The resulting temperature field is used to evaluate the thermal strain in Eq.~\eqref{eq:thermal_strain}, and the nonlinear structural equations are iterated to convergence under the applied aerodynamic loads. After convergence of the solid solve, the updated wall temperature and panel motion are returned to the flow solver. These quantities are used to update the thermal and kinematic conditions on the immersed surface for the next flow advance.

\begin{figure}[hbt!]
	\centering
		\includegraphics[trim={0cm 0cm 0cm 0cm}, width=0.6\textwidth]{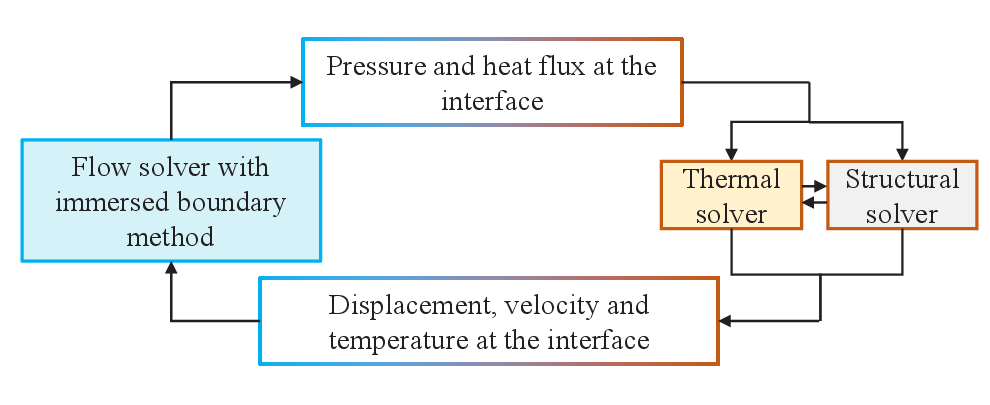}%
	\caption{Partitioned fluid--thermal--structure interaction (FTSI) algorithm for advancing the flow, panel temperature, and panel deformation.}%
	\label{FSI_algo}%
\end{figure}

The entire solution procedure is a dynamic and iterative process that integrates the thermal and mechanical responses of the solid with the fluid flow characteristics, ensuring a comprehensive and accurate simulation of the fluid-structure interaction. This process is depicted in a simplified manner in Fig.~\ref{FSI_algo}, which illustrates the sequential steps and the iterative solution algorithm.

Within the solid solver, the heat-conduction and nonlinear structural models are linked through the panel temperature field. The temperature obtained from the heat-conduction solve determines the thermal strain in Eq.~\eqref{eq:thermal_strain}, which contributes to the panel stress under the applied aerodynamic loads. Volumetric heat generation associated with mechanical deformation is neglected in the solid heat equation, and panel motion can influence the solid temperature indirectly by altering the interfacial heat flux computed by the flow solver.

\section{Results} \label{sec:Results}
Three-dimensional simulations are conducted at Mach~2 for a turbulent boundary layer with and without an impinging shock. In the STBLI cases, an oblique shock is prescribed at the upper boundary and directed toward the nominal impingement location $x_0/\delta=0$, corresponding to the streamwise midpoint of the panel. Here $\delta$ is the incoming turbulent boundary-layer thickness.
The computational domain extends from $-34\delta$ to $32\delta$ in the streamwise direction ($x$). The spanwise coordinate ($z$) ranges from $-3.5\delta$ to $3.5\delta$, and the wall-normal coordinate ($y$) ranges from the undeformed wall at $y=0$ to the upper boundary at $y=12\delta$.

The rigid-wall validation cases use an inflow friction Reynolds number of $Re_\tau=300$ (Table \ref{tab:tableV}). In the shock cases, the prescribed incident shock angle is $39^\circ$, corresponding to a pressure ratio of $1.68$ across the incident shock. Away from the wall, the free-stream and post-shock pressures are $0.1786\,\rho_\infty U_\infty^2$ and $0.300\,\rho_\infty U_\infty^2$, respectively.

The compliant-panel cases and the corresponding coarse-grid rigid-wall case use an inflow friction Reynolds number of $Re_\tau=150$ (Table~\ref{tab:tableT}). For the compliant-panel cases, the Reynolds number based on the incoming boundary-layer thickness $\delta_{99}$ is $Re_\delta=7457$, and the incident shock angle is $39^\circ$. The panel spans $-7.3\leq x/\delta\leq7.3$ and $-3.0\leq z/\delta\leq3.0$, with a thickness of $0.5\delta$.
The panel is clamped along all four edges and discretized with $65\times5\times27$ cuboidal elements in the $x$, $y$, and $z$ directions, respectively. Its initial temperature is set to the adiabatic recovery temperature, $T_r/T_\infty$ in nondimensional form. The back face is adiabatic in the adiabatic case and held at the prescribed cavity temperature $T_{bw}/T_\infty$ in the cooled and heated cases, with adiabatic conditions imposed along all side edges. Also in the cooled and heated cases, the heat flux applied to the flow-facing surface is held at zero until $t=139\,\delta/U_\infty$. From $t=139\,\delta/U_\infty$ to $144\,\delta/U_\infty$, the multiplier on the interfacial heat flux computed by the flow solver increases linearly from zero to one. The aerodynamic load is introduced using the same ramp interval.

The nondimensional Young's modulus $E/(\rho_\infty U_\infty^2)=1/C_a$, density ratio $\rho_s/\rho_\infty$, and Poisson's ratio $\nu$ of the compliant panel are $250$, $500$, and $0.45$, respectively. The cavity pressure beneath the panel is held at $P_{bw}=0.315\,\rho_\infty U_\infty^2$ in all compliant-panel cases. For comparison, a snapshot of the coarse-grid rigid-wall case, STBLI-Rc, gives a spatially averaged wall pressure of approximately $0.370\,\rho_\infty U_\infty^2$ between the onset of the interaction and reattachment.

\begin{table}[hbt!]
	\caption{Fine-grid rigid-wall validation cases at an inflow friction Reynolds number of $Re_\tau=300$. TBL-Rf denotes the zero-pressure-gradient turbulent boundary layer, and STBLI-Rf denotes the case with an impinging shock.}\label{tab:tableV}
	\centering
	\begin{tabular}{lcccccccc}
		\hline
		Case number  & Panel type & Inflow type & Flow type & $Re_\tau$ & Grid \\
		\hline
		TBL-Rf &     Rigid         & Turbulent & ZPG BL & 300 & 2041 $\times$ 256 $\times$ 225 \\
		STBLI-Rf &    Rigid         & Turbulent & SBLI   & 300 & 2041 $\times$ 256 $\times$ 225 \\
		\hline
	\end{tabular}
\end{table}

\begin{table}[hbt!]
	\caption{STBLI cases at an inflow friction Reynolds number of $Re_\tau=150$. The comparison includes a rigid-wall reference and compliant panels under adiabatic, cooled, and heated conditions. The cavity temperature $T_{bw}/T_\infty$ is imposed on the back face in the cooled and heated cases.}\label{tab:tableT}
	\centering
	\begin{tabular}{lcccccccc}
		\hline
		\makecell{Case \\ number}  & \makecell{Panel \\ type} & \makecell{Inflow \\ type}  & \makecell{Reynolds \\ number} & Grid & \makecell{Cavity \\ pressure} &  \makecell{Cavity \\ temperature \\ ($T_{bw}/T_\infty$)} \\
		\hline
        STBLI-Rc & Rigid         & Turbulent     & $Re_\tau = $ 150 & $541 \times 260 \times  53$ & - & -\\
		STBLI-FAc & \makecell{Flexible-\\Adiabatic}         & Turbulent    & $Re_\tau = $ 150 & $541 \times 260 \times  53$ & $P_{bw}$ & - \\
		STBLI-FCc & \makecell{Flexible-\\Cooling} & Turbulent   & $Re_\tau = $ 150 & $541 \times 260 \times  53$ & $P_{bw}$ & $1.0$\\ 
		STBLI-FHc & \makecell{Flexible-\\Heating} & Turbulent   & $Re_\tau = $ 150 & $541 \times 260 \times  53$ & $P_{bw}$ & $2.434$\\   
		\hline
	\end{tabular}
\end{table}

\subsection{Validation study}\label{sec:validation_study}

\subsubsection{Turbulent boundary layer over rigid wall}
\begin{figure}[hbt!]
    \centering
    \begin{subfigure}{0.8\linewidth}
        \centering
        \includegraphics[width=\linewidth]{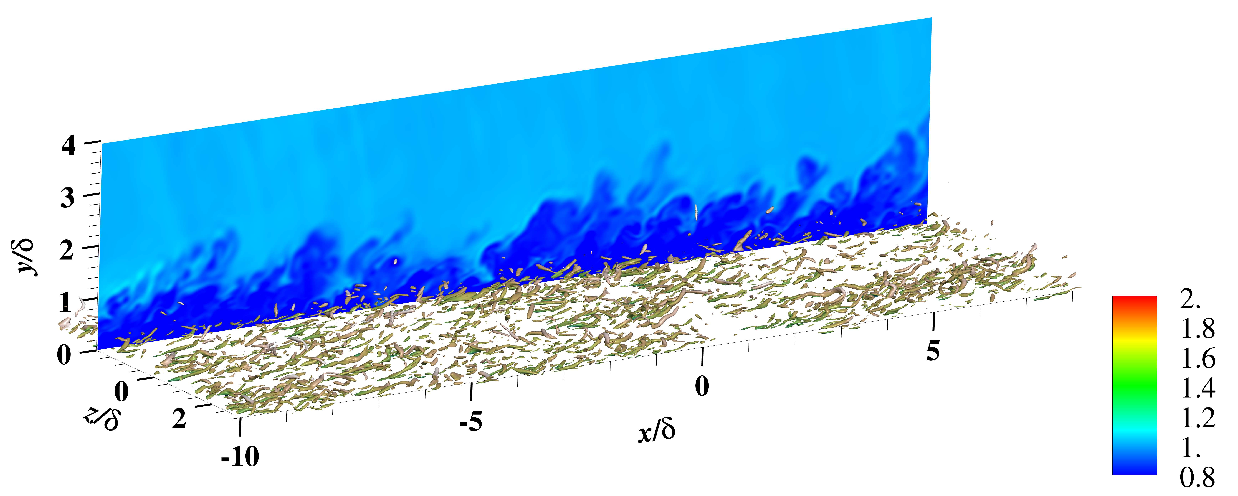}
        \caption{}
    \end{subfigure}\par\smallskip
    \begin{subfigure}{0.8\linewidth}
        \centering
        \includegraphics[width=\linewidth]{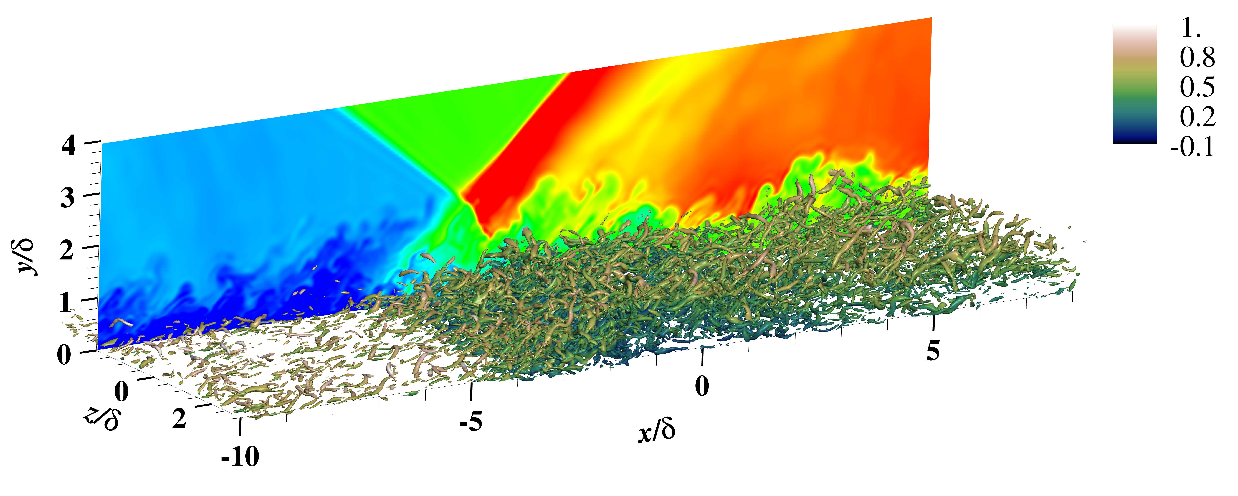}
        \caption{}
    \end{subfigure}
    \caption{Instantaneous near-wall flow structures for (a) the turbulent boundary layer
    (TBL-Rf) and (b) the impinging-shock case (STBLI-Rf). The contours show density
    normalized by $\rho_\infty$ on the streamwise--wall-normal plane at $z/\delta=-2.0$.
    The $Q=15.0$ isosurfaces are colored by velocity magnitude normalized by $U_\infty$.}%
    \label{fig:qcri}%
\end{figure}

\begin{figure}[hbt!]
    \centering
    \begin{subfigure}[b]{0.43\linewidth}
        \centering
        \includegraphics[width=\linewidth]{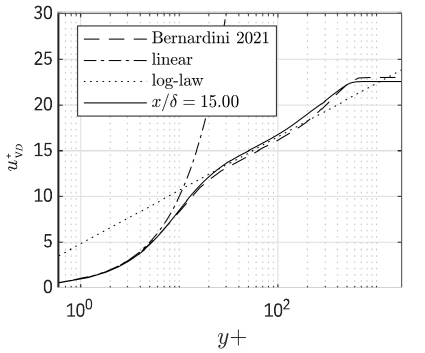}
        \caption{}
    \end{subfigure}\quad
    \begin{subfigure}[b]{0.42\linewidth}
        \centering
        \includegraphics[width=\linewidth]{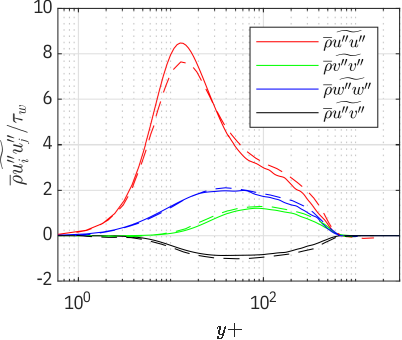}
        \caption{}
    \end{subfigure}
    \caption{(a) Van Driest-transformed mean streamwise velocity and (b) density-weighted
    Favre Reynolds stresses. Solid lines show the present profiles at $x/\delta=15.00$
    for TBL-Rf ($Re_\tau=300$ at the inflow), and dashed lines show the DNS profiles
    of Bernardini et al.~\cite{bernardini2021streams} at $Re_\tau\approx600$.
    For the present profiles, the stresses are normalized by the inflow wall shear
    stress $\tau_w$, and $y^+$ is based on the inflow viscous length.}%
    \label{fig:vandriest_reynolds_stress_rigid_BL}%
\end{figure}

We first assess the flow solver and the immersed-boundary treatment using a turbulent boundary layer over a rigid, adiabatic wall. The parameters for this case, TBL-Rf, are listed in Table~\ref{tab:tableV}. The first off-wall point of the fine grid is at $y^+\simeq0.6$. 
Figure~\ref{fig:qcri} shows the instantaneous flow structures visualized using the $Q$ criterion. At $x/\delta=15.00$, the van Driest-transformed mean velocity and Reynolds-stress profiles are compared with the DNS of Bernardini et al.~\cite{bernardini2021streams} in Fig.~\ref{fig:vandriest_reynolds_stress_rigid_BL}. The TBL-Rf statistics are averaged in time from $tU_\infty/\delta=200$ to approximately $1300$ and in the spanwise direction.
The mean-velocity profiles are close over most of the plotted range, and the Reynolds stresses follow similar trends. The most noticeable difference among the stress profiles occurs near the peak of the streamwise normal stress. The reference DNS is at $Re_\tau\approx600$, and the difference in Reynolds number may contribute to the discrepancy \citep{ostoich2013interaction}.
For the statistics reported here, the overbar denotes the time and spanwise average. For a flow quantity $f$, the Favre average, Reynolds fluctuation, and Favre fluctuation are defined as
\begin{equation}
\widetilde{f}=\frac{\overline{\rho f}}{\overline{\rho}},
\qquad
f'=f-\overline{f},
\qquad
f''=f-\widetilde{f}.
\end{equation}
The Reynolds-stress profiles in Fig.~\ref{fig:vandriest_reynolds_stress_rigid_BL} are the density-weighted Favre covariances $\overline{\rho}\,\widetilde{u_i''u_j''}$ normalized by the wall shear stress at the inflow.

\subsubsection{STBLI over a rigid wall} \label{sec:STBLI_over_rigid_wall}
\begin{figure}[!htb]
  \centering

  \begin{subfigure}{\linewidth}
    \centering
    \begin{overpic}[percent,width=.9\linewidth]{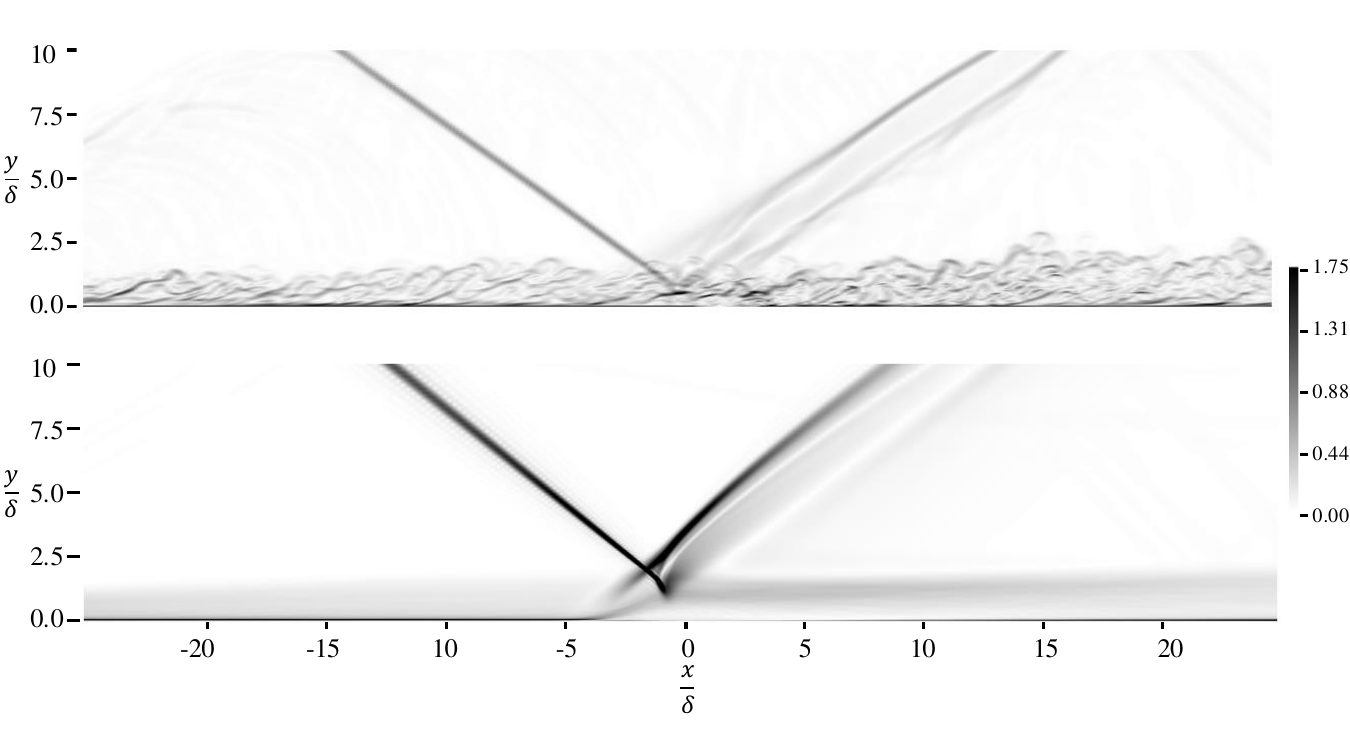}
      \put(0,5){\color{white}\rule{6.15\unitlength}{50\unitlength}}
      \put(6.15,0){\color{white}\rule{88.6\unitlength}{9.65\unitlength}}
      \SBLIaxes{6.15}{32.9}{0}
      \SBLIaxes{6.25}{9.65}{1}
    \end{overpic}
    \caption{}
  \end{subfigure}\par\smallskip

  \begin{subfigure}{0.6\linewidth}
    \centering
    \includegraphics[width=0.9\linewidth]{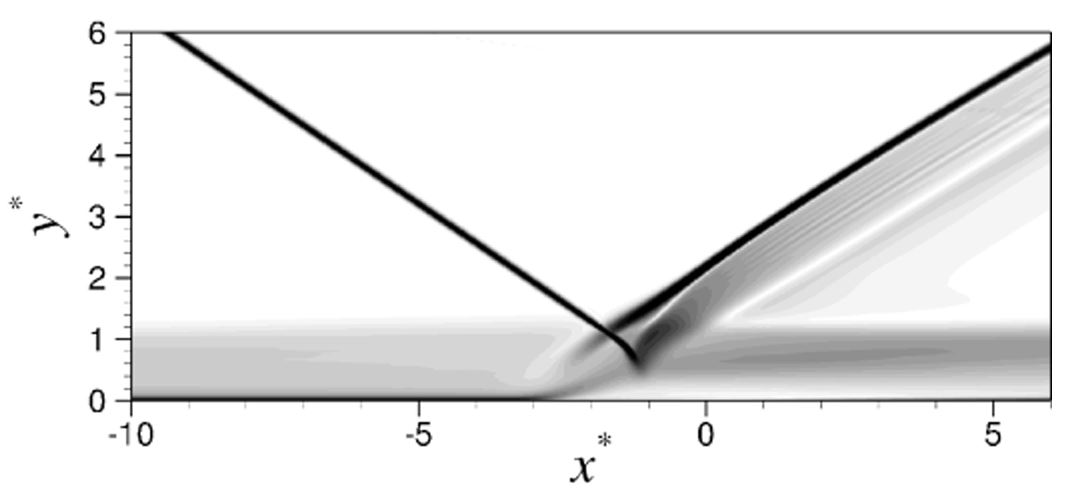}
    \caption{}
  \end{subfigure}

  \caption{Density-gradient magnitude for STBLI over an adiabatic rigid wall.
  (a) Instantaneous (top) and time-averaged (bottom) fields for STBLI-Rf,
  with inflow $Re_\tau=300$, $M_\infty=2.0$, and an incident shock angle of
  $39^\circ$. (b) Mean field from the DNS of Bernardini et al.~\cite{bernardini2016heat},
  shown as a qualitative reference for the interaction topology. The reference
  case has $M_\infty=2.28$, an incident shock angle of $32.7^\circ$, and
  $Re_\tau\approx450$ at the upstream reference station.
  In (a), coordinates are normalized by the inflow boundary-layer thickness
  $\delta$. Panel (b) retains the published coordinates $x^*$ and $y^*$,
  normalized by the undisturbed boundary-layer thickness
  $\delta_0\approx1.45\delta_{\mathrm{in}}$ at $x_0=50\delta_{\mathrm{in}}$,
  where $\delta_{\mathrm{in}}$ is the reference DNS inflow thickness.
  The streamwise origin in both panels is the nominal shock impingement location.}
  \label{fig:rigid_sbli_density_grad}
\end{figure}

The fine-grid rigid-wall case STBLI-Rf uses the grid and inflow conditions of TBL-Rf (Table~\ref{tab:tableV}), with an oblique shock impinging on the incoming turbulent boundary layer. The instantaneous and time-averaged density-gradient fields in Fig.~\ref{fig:rigid_sbli_density_grad}(a) show a slight thickening of the boundary layer across the interaction. The mean field captures compression waves upstream of separation, the principal reflected shock, and reattachment downstream of the expansion fan. These features are characteristic of the interaction documented by Bernardini et al.~\cite{bernardini2016heat}, whose adiabatic rigid-wall DNS field is shown in Fig.~\ref{fig:rigid_sbli_density_grad}(b) as a qualitative reference.

Our previous study validated the procedures used to couple the flow and solid solvers for FSI and FTSI~\cite{SHAHRIAR2024104047}.

The rigid-wall reference (STBLI-Rc) and the compliant-wall cases in Table~\ref{tab:tableT} use the same production grid, so changes associated with wall compliance and thermal boundary conditions can be compared at a common spatial resolution. The first off-wall point is at $y^+\approx1.5$, and the streamwise and spanwise spacings are $(\Delta x^+,\Delta z^+)\approx(19.44,20.19)$. To keep the coupled calculations tractable, the production grid uses about one-quarter as many points in each of these two directions as the fine grid used for rigid-wall validation (Table~\ref{tab:tableV}).

The production simulations solve the compressible Navier--Stokes equations without an explicit subgrid-scale turbulence model. The smallest dissipative scales are under-resolved, and dissipation near the grid scale is influenced by both the numerical discretization and the artificial transport terms in Eq.~\eqref{artviscoeff}.

Grid-sensitivity studies of supersonic turbulent boundary layers and STBLI have examined finer meshes with $\Delta x^+\lesssim10$, a first off-wall point at $y^+<1$, and $\Delta z^+$ of order $5$--$10$ \cite{Poggie2015grid_resolution,Ceci2026grid_resolution}. For rigid-wall STBLI, Ceci et al.~\cite{Ceci2026grid_resolution} found that a coarser mesh can capture the large-scale dynamics of the separated shear layer, with skin friction and heat transfer downstream of the interaction remaining sensitive to refinement. Separation length can also depend on resolution. Touré et al.~\cite{Toure2023grid_resolution} reported a difference of about $4.5\%$ between DNS cases with first off-wall points at $y^+<0.1$ and $0.1<y^+<1$.

Using the rigid-wall case as a reference, we examine how compliance and thermal boundary conditions affect the large-scale flow and its interaction with the panel. We use the pressure partitioning method (PPM) to identify which contributions to the wall-pressure fluctuations change across the cases. The reported separation and reattachment locations, spectral peak frequencies, and propagation speeds are the estimates at the production-grid resolution, and their sensitivity to refinement remains unquantified for the compliant-wall cases.

\begin{figure}[hbt!]
    \centering
    \begin{subfigure}{0.31\textwidth}
    \centering
     \includegraphics[ height=0.21\textheight,
        trim={0 0 0 0}, clip]{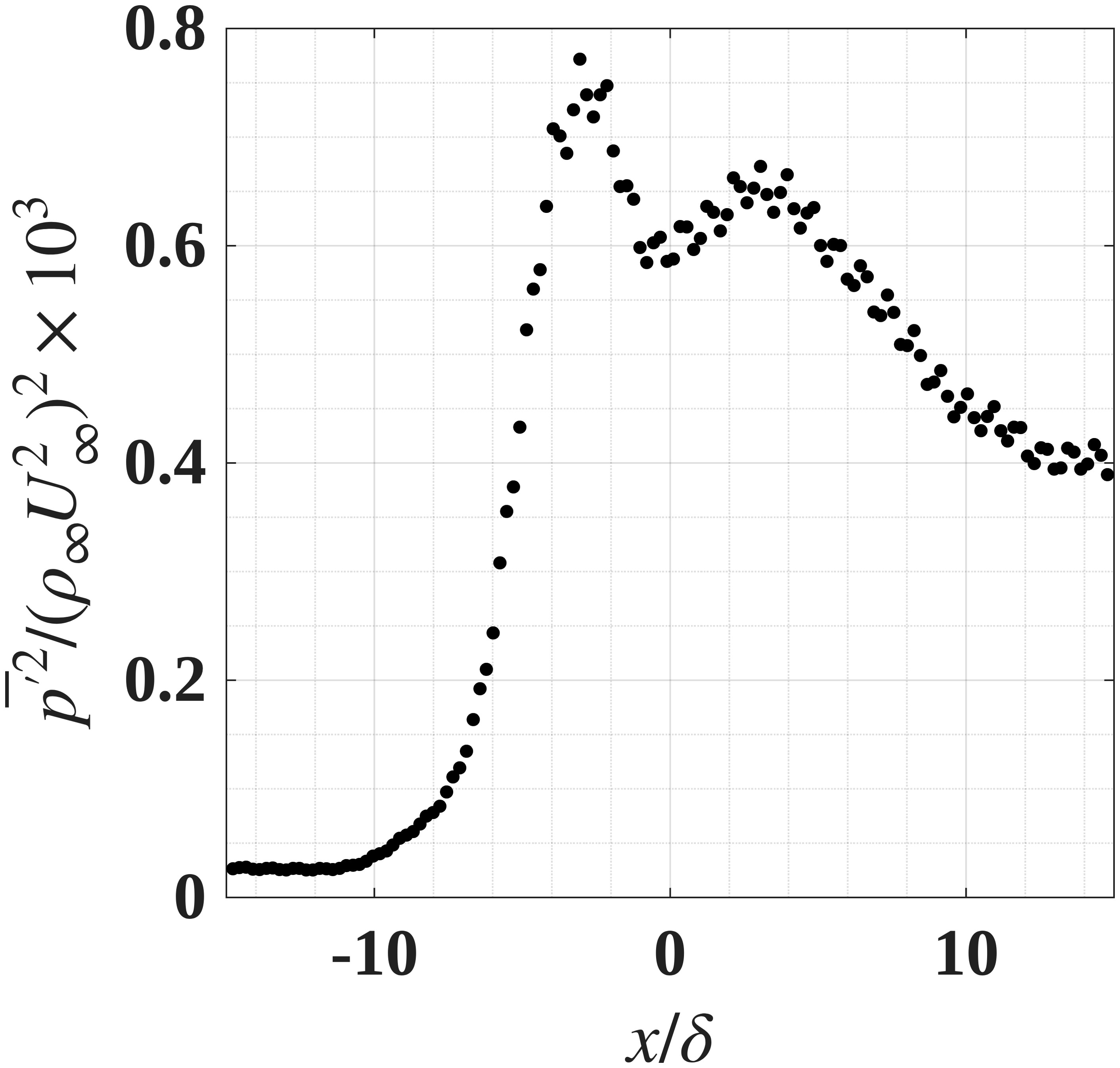} 
        \caption{}
    \end{subfigure}
    \hfill
    \begin{subfigure}{0.31\textwidth}
    \centering
    \includegraphics[ height=0.21\textheight,
        trim={0 0 0 0}, clip]{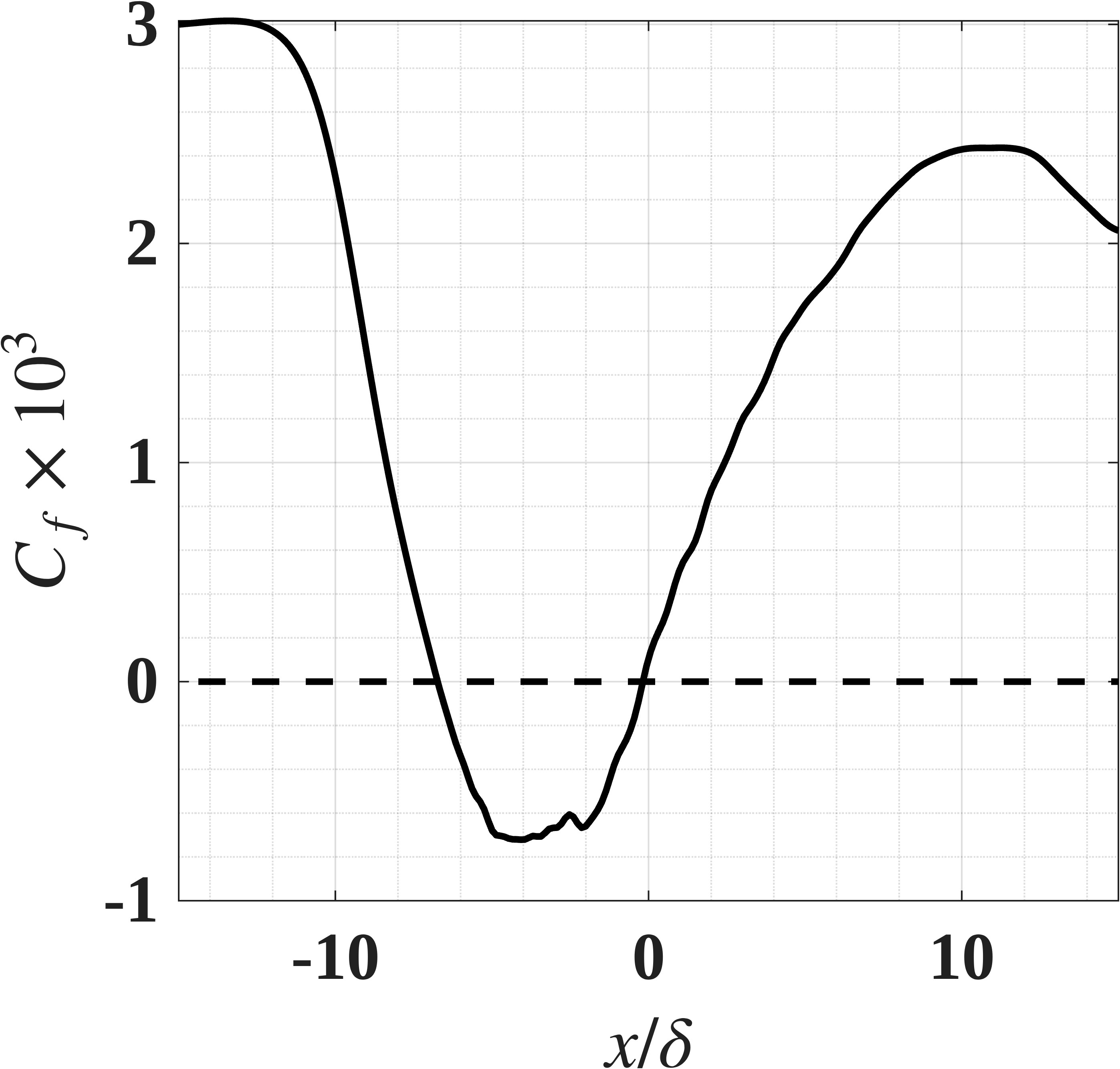} 
        \caption{}
    \end{subfigure}
    \hfill
    \begin{subfigure}{0.31\textwidth}
    \centering
     \includegraphics[ height=0.21\textheight,
        trim={0 0 0 0}, clip]{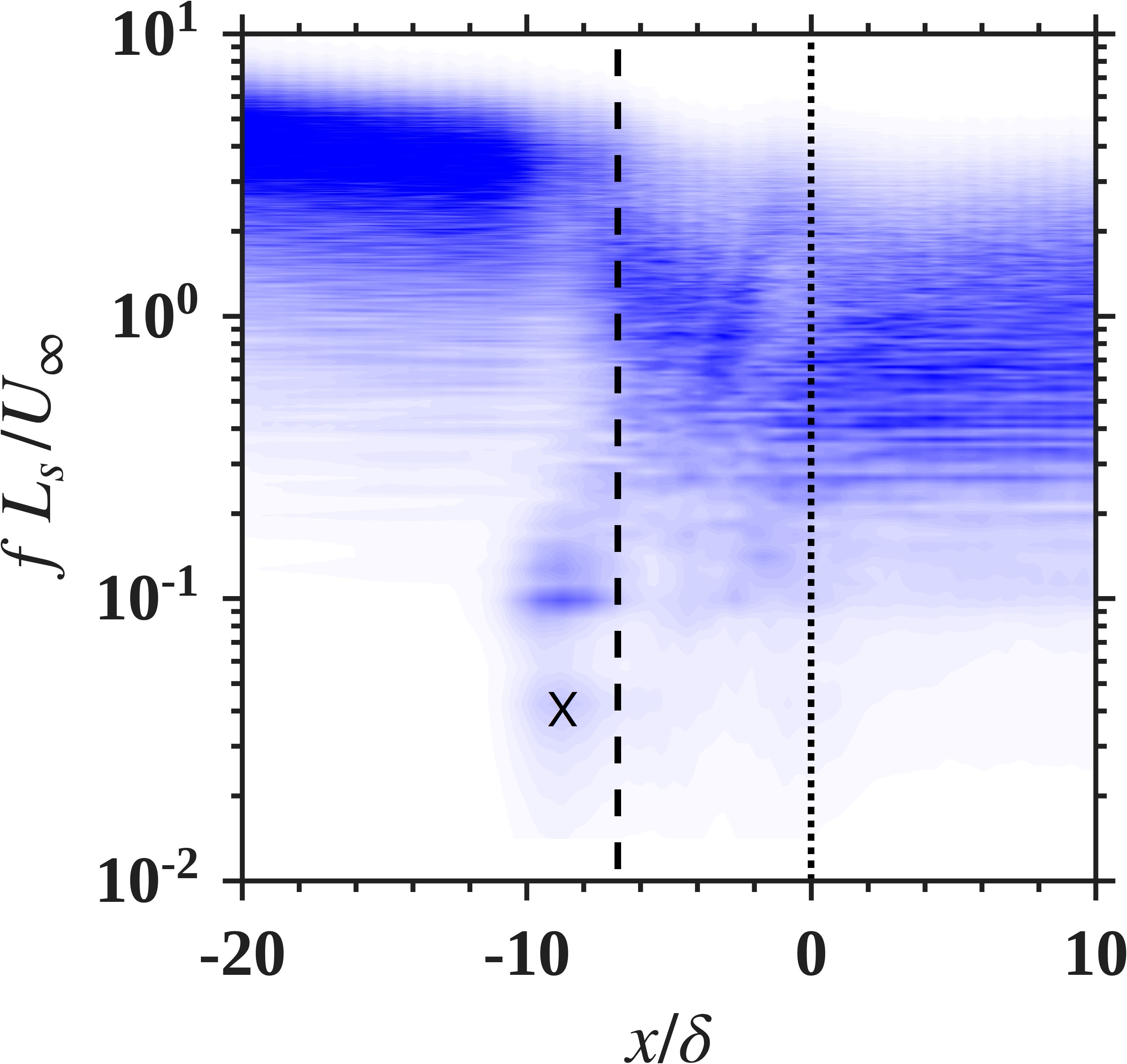} 
        \caption{}
    \end{subfigure}
    \caption{Streamwise variation of (a) the spanwise-averaged wall-pressure variance, (b) the time- and spanwise-averaged streamwise skin-friction coefficient $C_f$, and (c) the spanwise-averaged premultiplied wall-pressure spectrum normalized by the local pressure variance, for the coarse-grid adiabatic rigid-wall case STBLI-Rc. In (c), the Strouhal number is $St_{L_s}=fL_s/U_\infty$, where $L_s$ is the mean separation length. The dashed and dotted vertical lines mark mean separation and reattachment, respectively, and the cross marks the low-frequency peak.}
    \label{fig:rigid_adia_PSD}%
\end{figure}

The coarse-grid rigid-wall case STBLI-Rc (Table~\ref{tab:tableT}) provides the reference for the compliant-wall cases discussed below. Figure~\ref{fig:rigid_adia_PSD} shows the streamwise variation of the wall-pressure variance, the mean skin-friction coefficient $C_f$, and the power spectral density (PSD) of the wall-pressure fluctuations.
The spectra are premultiplied by frequency, normalized by the local pressure variance, and presented as spanwise averages. They are computed using Welch's method with three Hamming-windowed segments, each spanning half the record, with $50\%$ overlap between adjacent segments. The pressure record spans approximately $2.84\times10^3\,\delta/U_\infty$, with a sampling interval of $0.28\,\delta/U_\infty$.

The skin-friction coefficient is defined as $C_f=\tau_w/(\tfrac{1}{2}\rho_\infty U_\infty^2)$, where $\tau_w$ is the signed streamwise wall shear stress for the rigid wall. The time- and spanwise-averaged $C_f$ changes sign from positive to negative at mean separation and returns to positive at mean reattachment. These crossings give a mean separation length of $L_s/\delta\approx6.67$, and the wall-pressure spectrum near separation shows a low-frequency peak at $St_{L_s}=fL_s/U_\infty\approx0.042$.
The low-frequency peak falls within the range $10^{-2}\lesssim St_{L_s}\lesssim10^{-1}$ reported in previous studies, including Ceci et al.~\cite{Ceci_Pirozzoli2023low_frequency}. Farther downstream of reattachment, the wall-pressure variance and skin-friction coefficient differ from the reference results. The limited grid resolution may contribute to these differences.

For the compliant-wall cases discussed below, $\tau_w$ is evaluated in the local wall-tangent direction at each time along the midspan line. The tangent lies in the midspan plane and is oriented with a positive streamwise component, and the shear calculation uses the two in-plane velocity components. The sharp-interface immersed boundary method \cite{turner2024IBM,seo2011high} reconstructs the velocity gradients using a third-order, two-dimensional polynomial and up to 50 fluid nodes near each boundary intercept point.

The fit weights depend on the squared distance from the intercept, with weights of $1.01$ at the intercept and $0.01$ at the farthest point. For these cases, mean separation and reattachment are estimated from the sign changes of the time-averaged $C_f$ along the midspan line.

\subsection{STBLI over an adiabatic compliant panel}
We compare the adiabatic compliant-panel case STBLI-FAc with the rigid-wall reference STBLI-Rc (Table~\ref{tab:tableT}) to examine how the flow changes when the wall can deform. In STBLI-FAc, a zero-heat-flux condition is imposed on the back face of the panel.
The mean panel deflection is driven mainly by the pressure difference between the flow-facing surface and the cavity beneath the panel. Unsteady aerodynamic loads drive oscillations about this mean shape, with panel inertia and elastic restoring forces governing the structural response.

\begin{figure}[hbt!]
    \centering
    \centering
    \begin{subfigure}{0.26\textwidth}
        \centering
        \includegraphics[trim={0cm 1cm 0cm 0cm},clip, height=0.21\textheight]{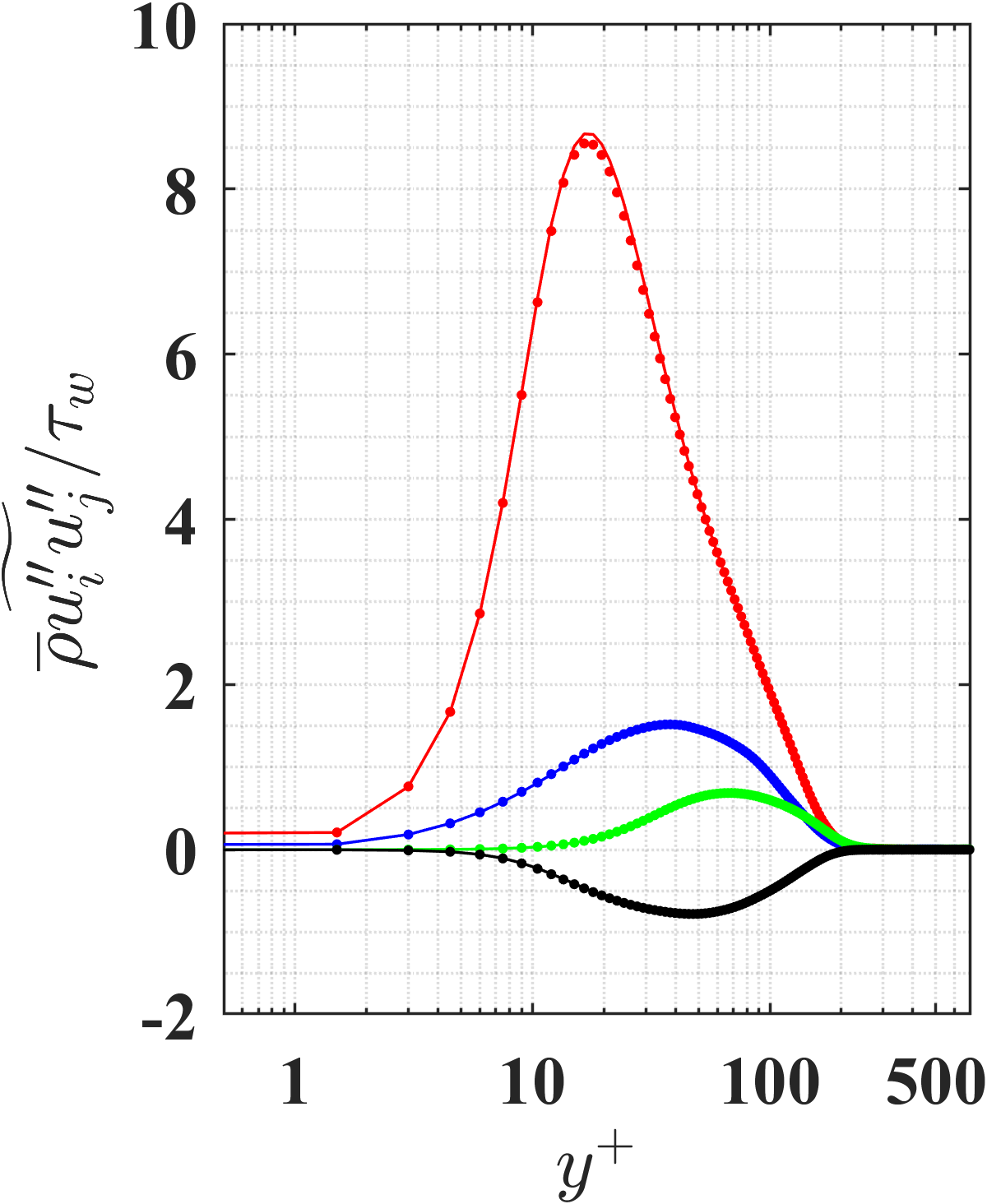}
    \end{subfigure}
    \hspace{0.025\textwidth}%
    \begin{subfigure}{0.22\textwidth}
        \centering
        \includegraphics[trim={0.8cm 1cm 0cm 0cm},clip, height=0.21\textheight]{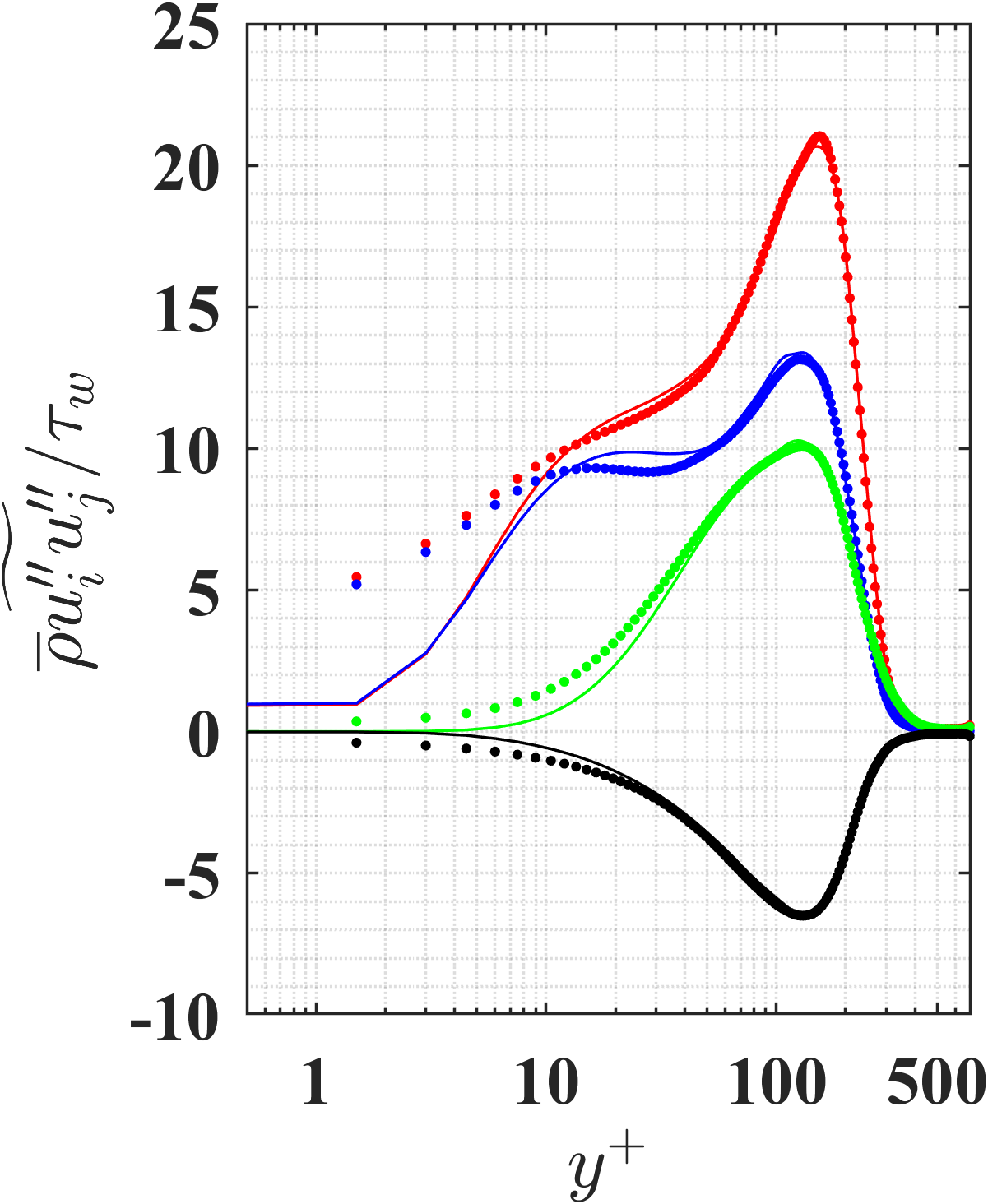}
    \end{subfigure}
    \hspace{0.025\textwidth}%
    \begin{subfigure}{0.22\textwidth}
        \centering
        \includegraphics[trim={0.8cm 1cm 0cm 0cm},clip, height=0.21\textheight]{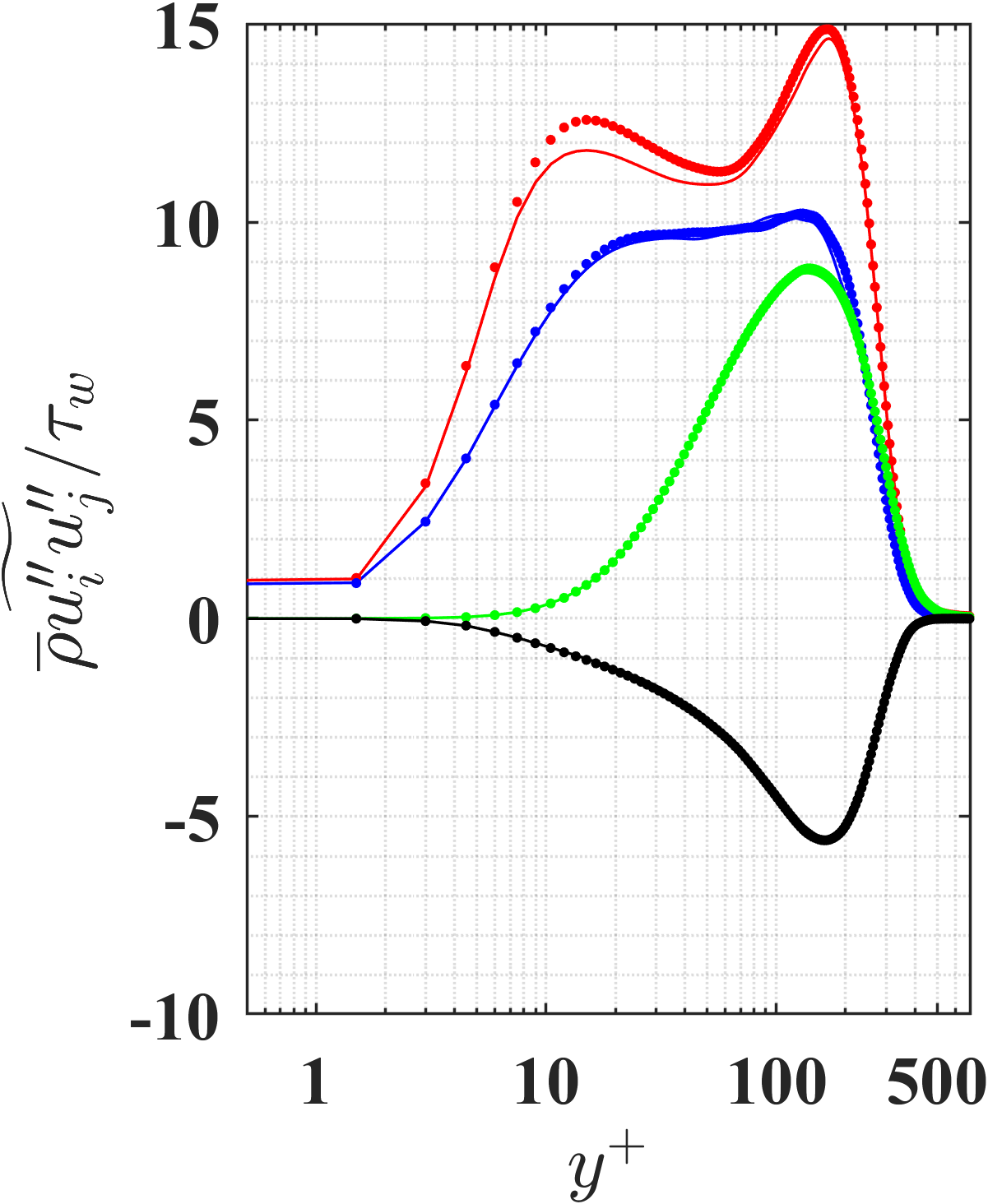}
    \end{subfigure}

    \vspace{0.5cm}
    
    \begin{subfigure}{0.26\textwidth}
        \centering
        \includegraphics[trim={0cm 1cm 0cm 0cm},clip, height=0.21\textheight]{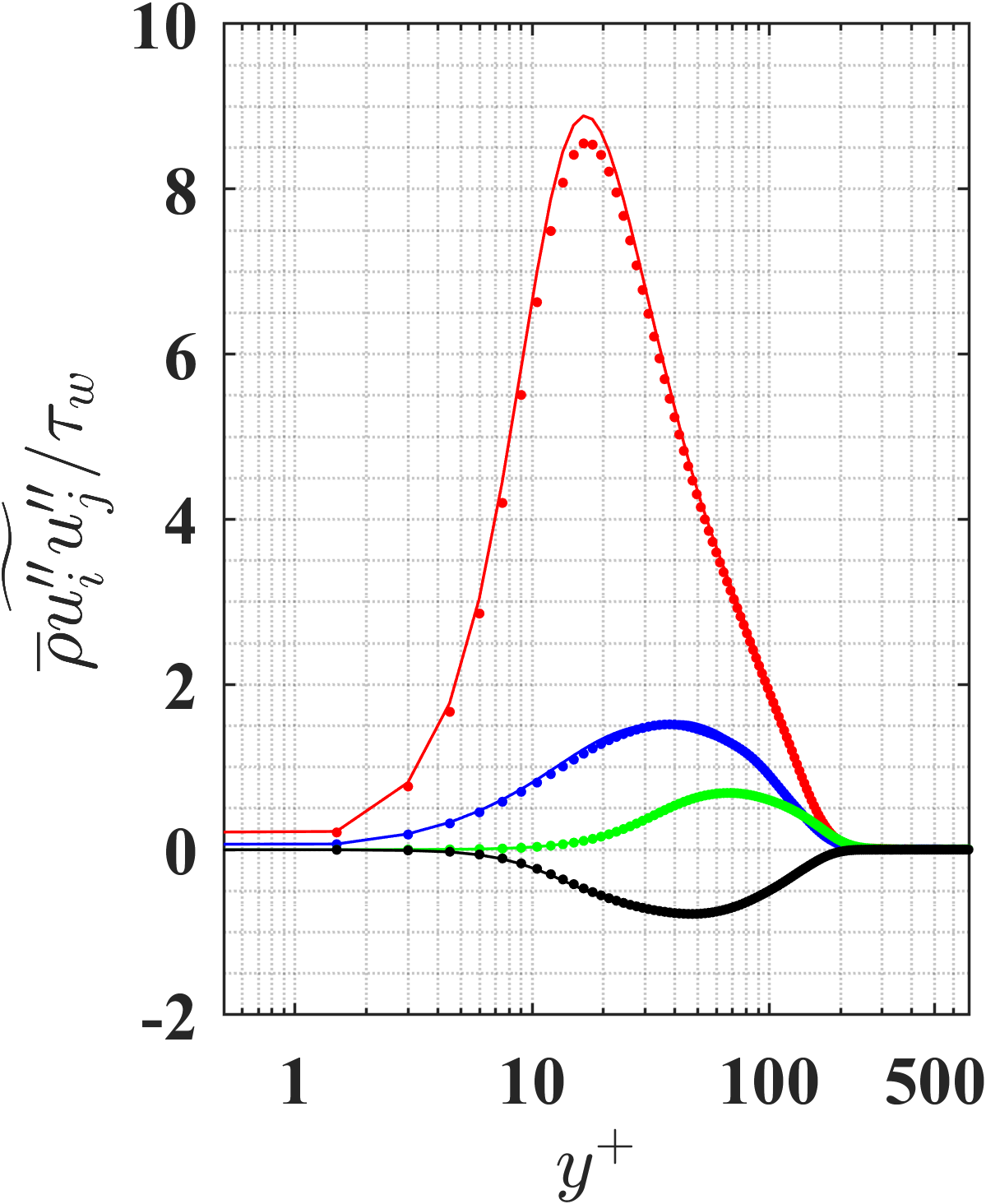}
    \end{subfigure}
    \hspace{0.025\textwidth}%
    \begin{subfigure}{0.22\textwidth}
        \centering
        \includegraphics[trim={0.8cm 1cm 0cm 0cm},clip, height=0.21\textheight]{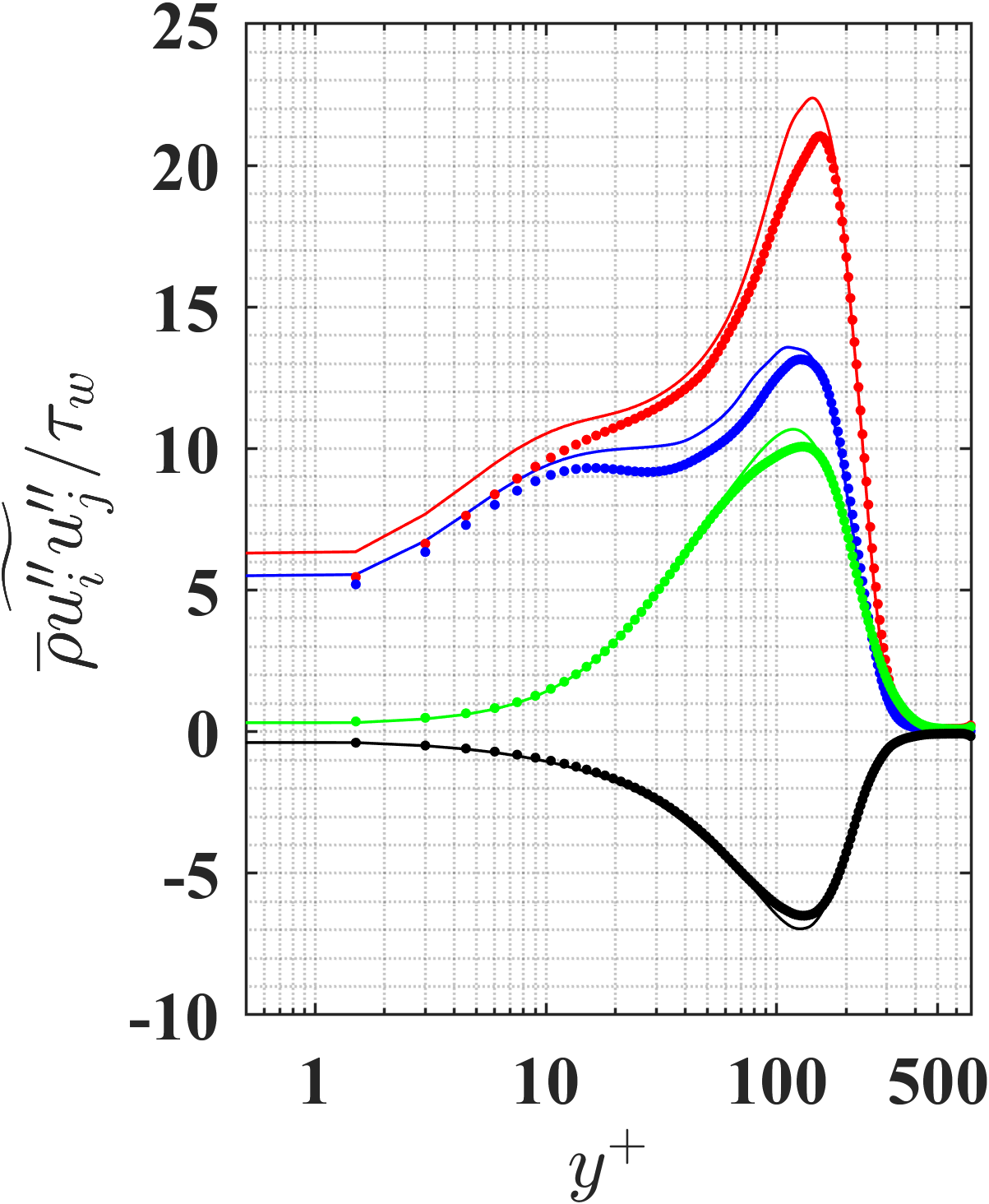}
    \end{subfigure}
    \hspace{0.025\textwidth}%
    \begin{subfigure}{0.22\textwidth}
        \centering
        \includegraphics[trim={0.8cm 1cm 0cm 0cm},clip, height=0.21\textheight]{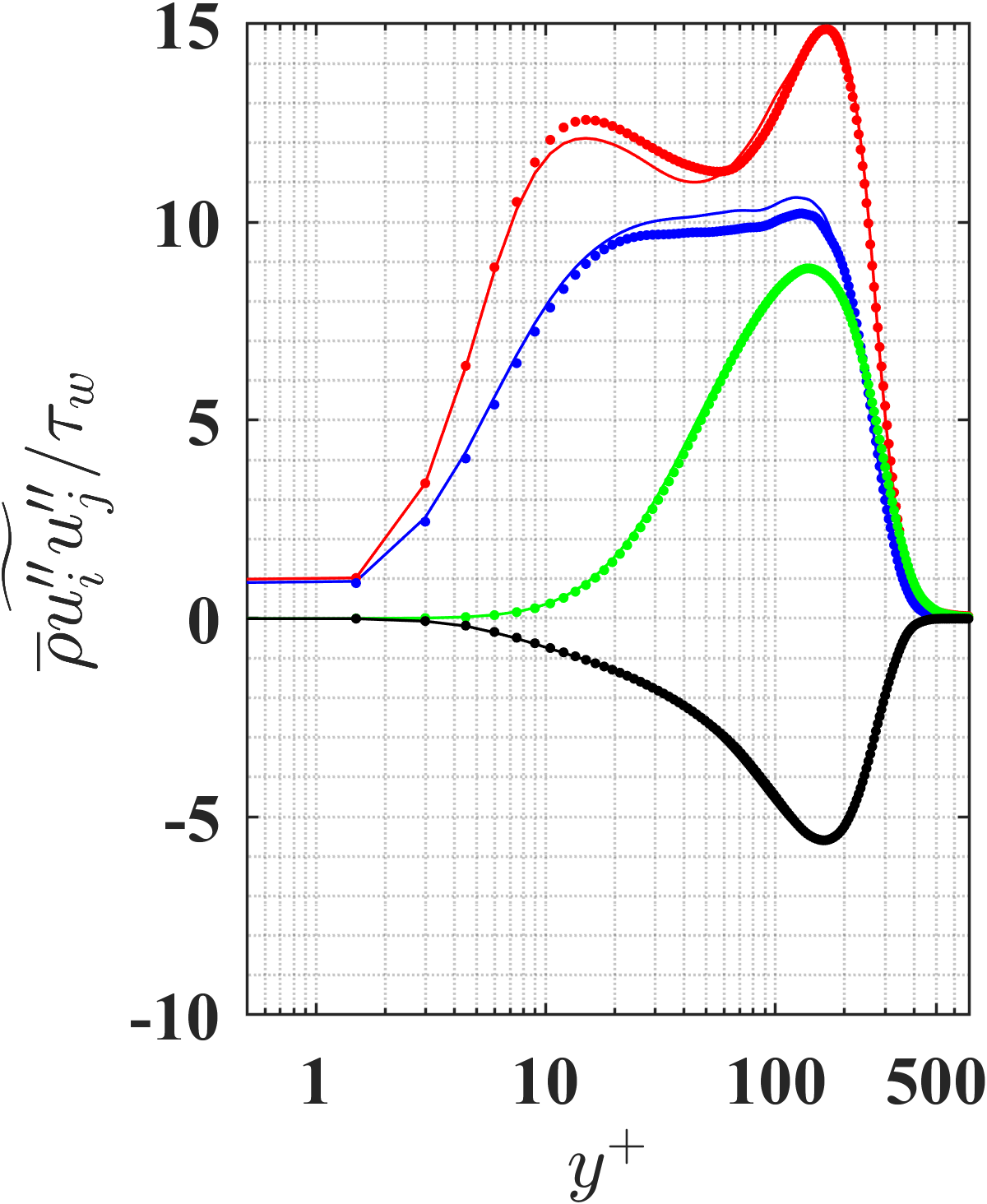}
    \end{subfigure}

    \vspace{0.5cm}

    \begin{subfigure}{0.26\textwidth}
        \centering
        \includegraphics[trim={0cm 0cm 0cm 0cm},clip, height=0.24\textheight]{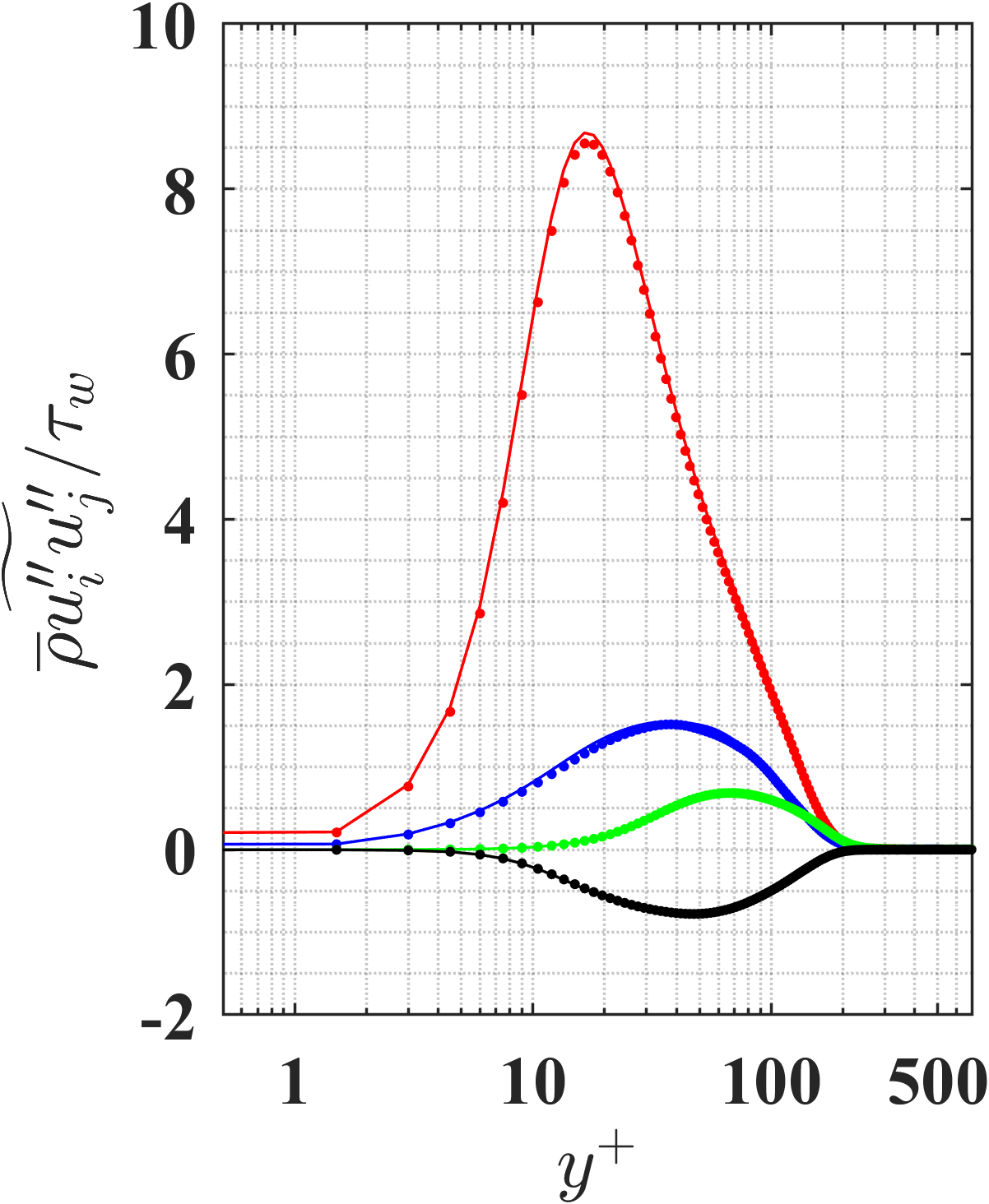}
    \end{subfigure}
    \hspace{0.025\textwidth}%
    \begin{subfigure}{0.22\textwidth}
        \centering
        \includegraphics[trim={0.8cm 0cm 0cm 0cm},clip, height=0.24\textheight]{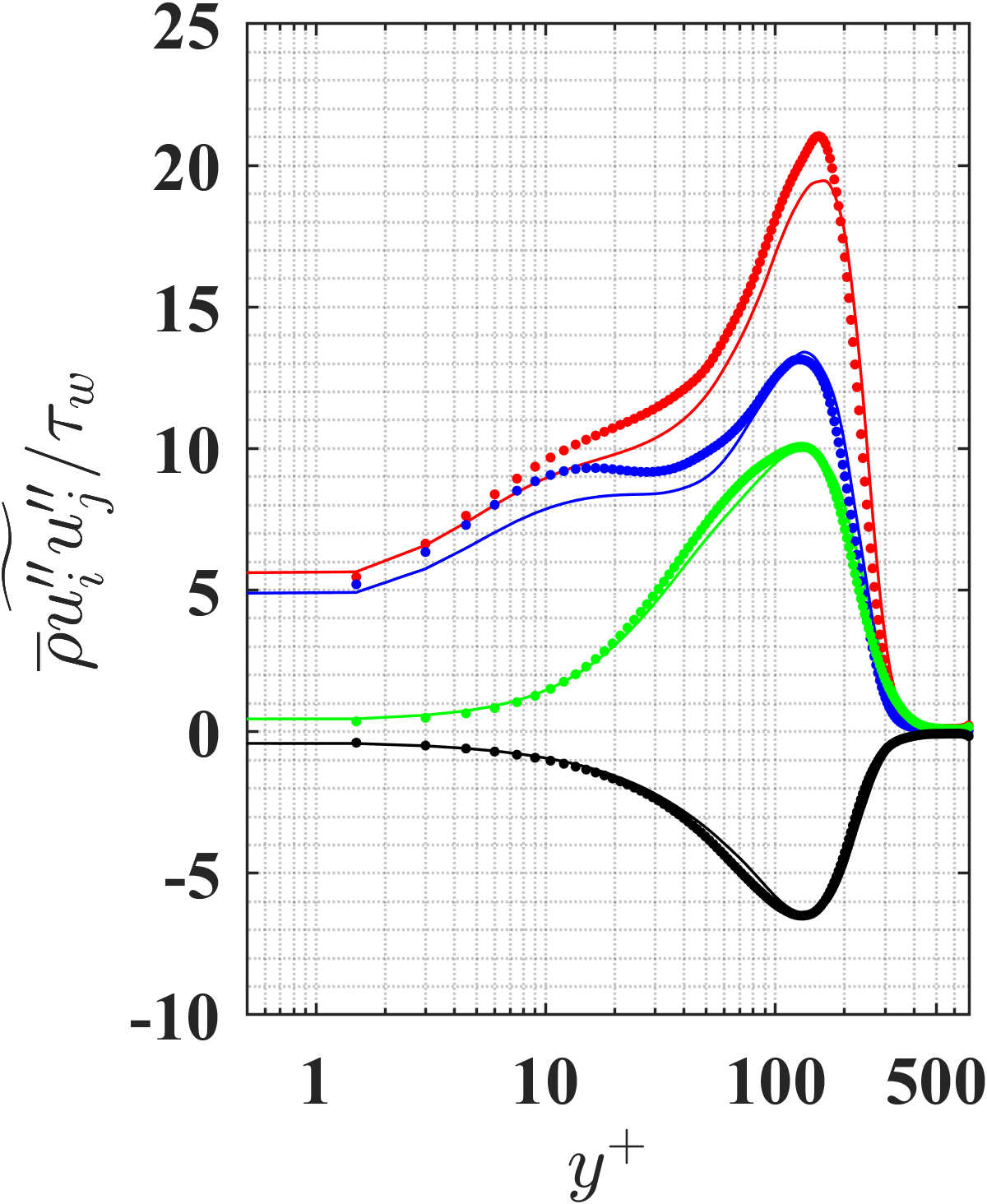}
    \end{subfigure}
    \hspace{0.025\textwidth}%
    \begin{subfigure}{0.22\textwidth}
        \centering
        \includegraphics[trim={0.8cm 0cm 0cm 0cm},clip, height=0.24\textheight]{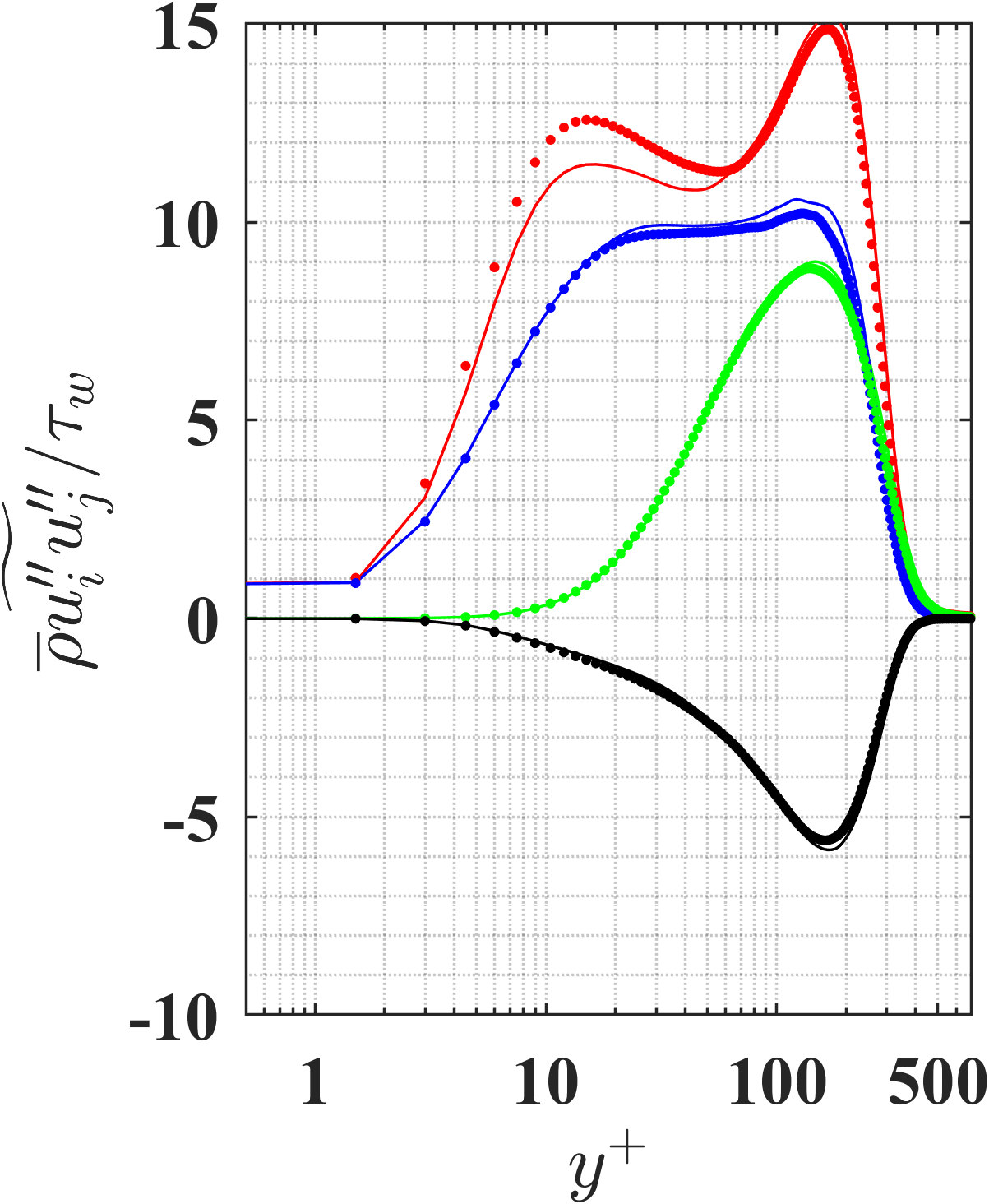}
    \end{subfigure}
    \caption{Reynolds stress profiles for the adiabatic compliant panel STBLI-FAc (dotted curves), compared with the rigid-wall case STBLI-Rc (top row), the cooled panel STBLI-FCc (middle row), and the heated panel STBLI-FHc (bottom row). The columns show the upstream ($x/\delta=-20$), around recirculation ($x/\delta=0$), and downstream ($x/\delta=10$) stations. The streamwise, wall-normal, and spanwise normal stresses are shown in red, green, and blue, respectively, and the signed shear covariance is shown in black. All components are plotted as $\overline{\rho}\,\widetilde{u_i''u_j''}/\tau_{w,\mathrm{in}}$, with $(u_1,u_2,u_3)=(u,v,w)$. The normalization uses the inflow wall shear stress $\tau_{w,\mathrm{in}}$ and the inflow viscous length $\delta_v$ for $y^+=y/\delta_v$, with $y=0$ at the rigid-wall elevation.}%
    \label{fig:reynolds_stress_comparison}%
\end{figure}

\begin{figure}[hbt!]
    \centering
    \begin{subfigure}{0.3\textwidth}
        \centering
        \includegraphics[trim={0cm 0cm 0cm 0cm},clip, height=0.22\textheight]{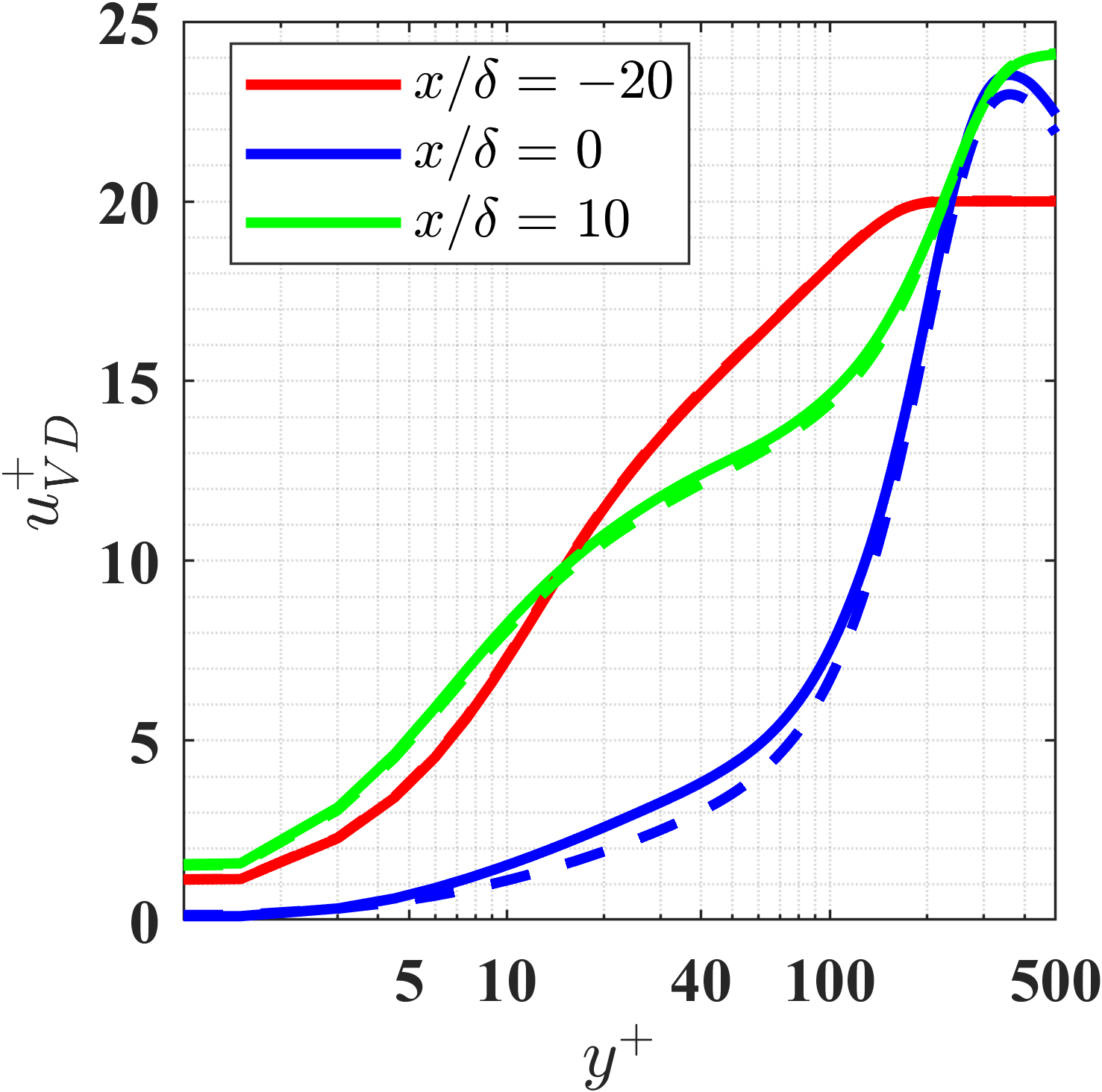}
        \caption{}
    \end{subfigure}
    \hspace{0.025\textwidth}%
    \begin{subfigure}{0.25\textwidth}
        \centering
        \includegraphics[trim={1.2cm 0cm 0cm 0cm},clip, height=0.22\textheight]{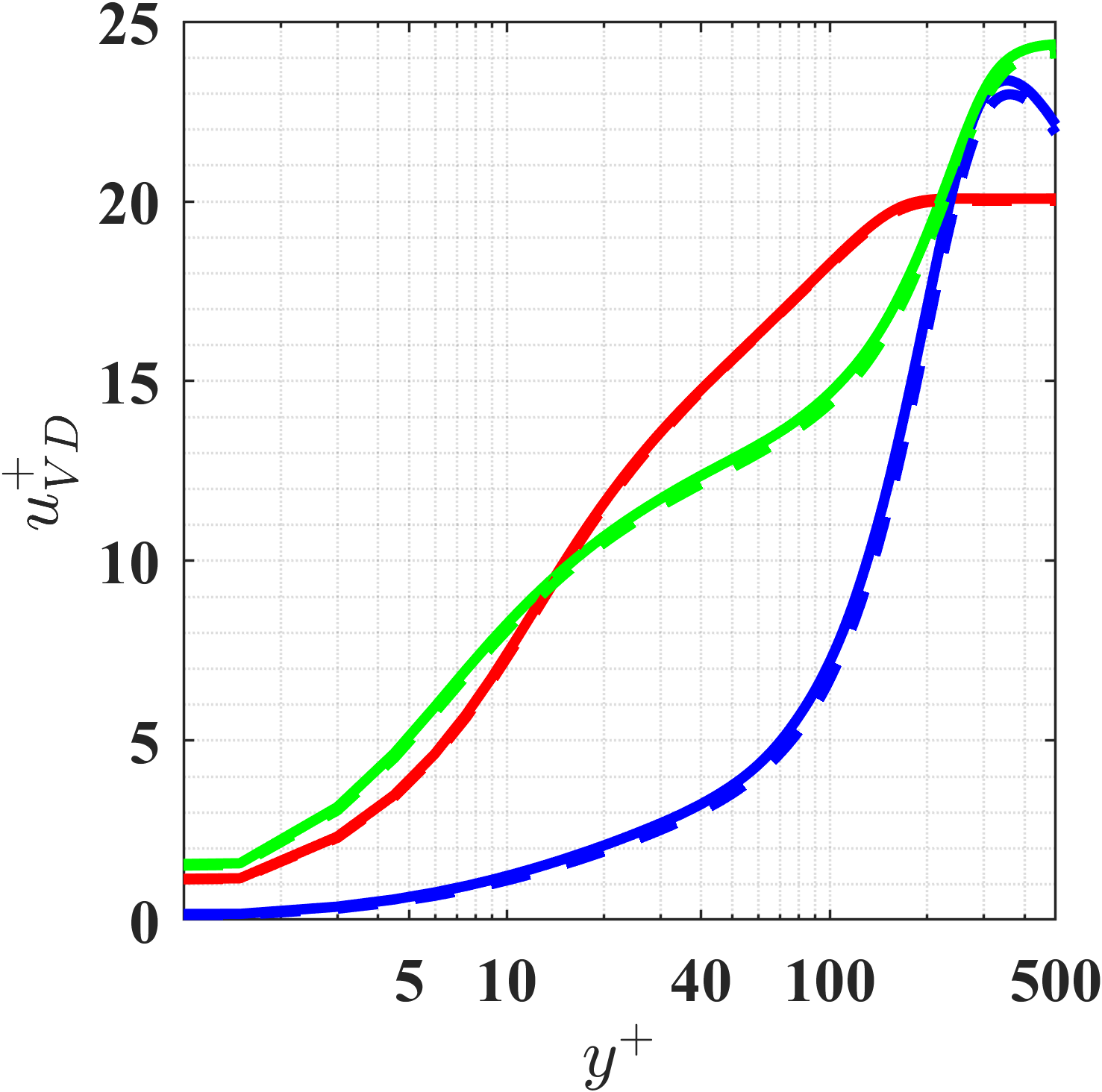}
        \caption{}
    \end{subfigure}
    \hspace{0.025\textwidth}%
    \begin{subfigure}{0.25\textwidth}
        \centering
        \includegraphics[trim={1.2cm 0cm 0cm 0cm},clip, height=0.22\textheight]{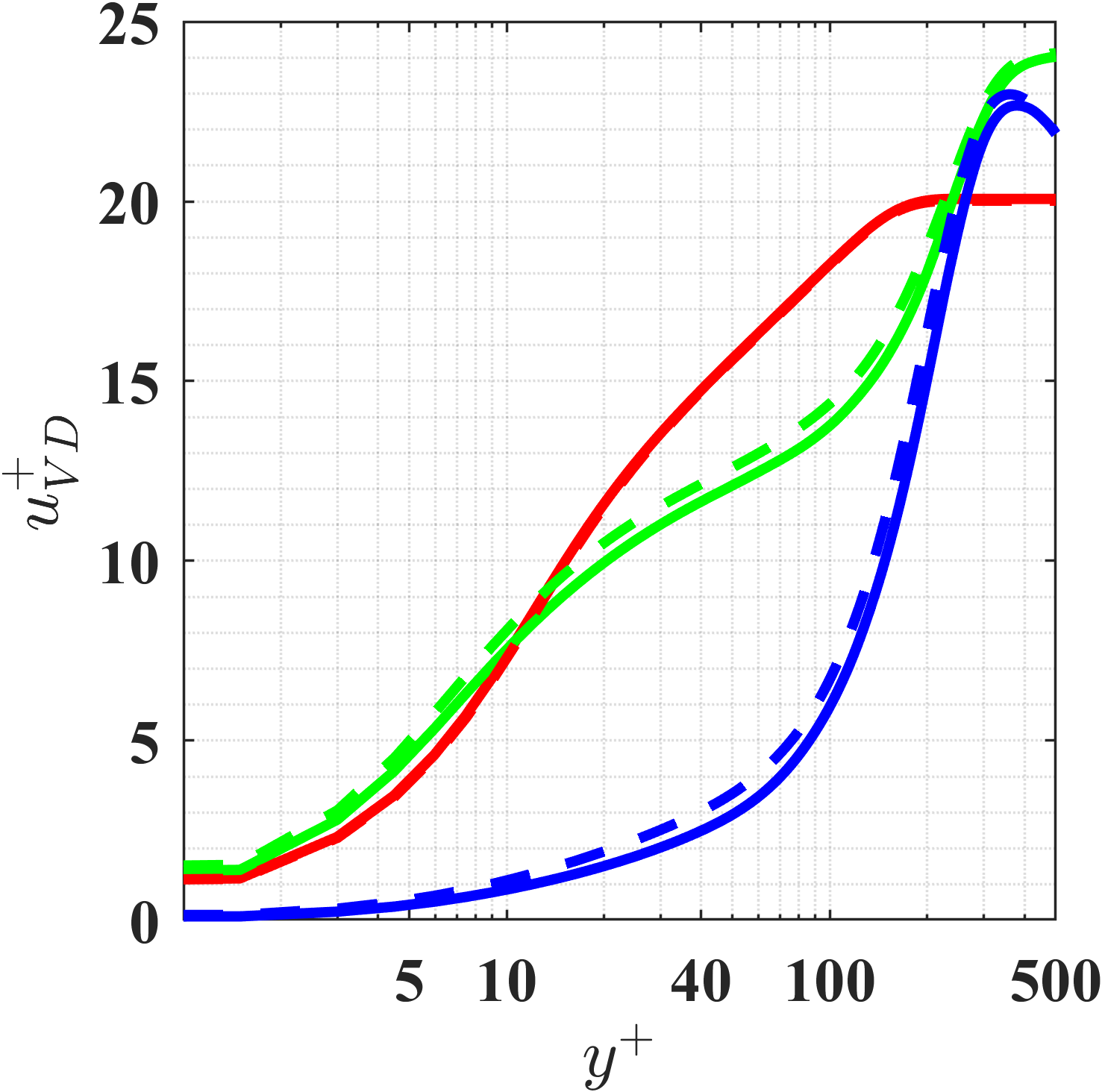}
        \caption{}
    \end{subfigure}
    \caption{Van Driest-transformed mean streamwise velocity profiles for the (a) rigid-wall case STBLI-Rc, (b) cooled-panel case STBLI-FCc, and (c) heated-panel case STBLI-FHc (solid curves), compared with the adiabatic compliant-panel case STBLI-FAc (dashed curves). The red, blue, and green curves correspond to the upstream ($x/\delta=-20$), recirculation ($x/\delta=0$), and downstream ($x/\delta=10$) stations, respectively.}
    \label{fig:uvdp}
\end{figure}

The top row of Fig.~\ref{fig:reynolds_stress_comparison} compares the Reynolds stresses at three streamwise stations, upstream of the interaction ($x/\delta=-20$), around the recirculation region ($x/\delta=0$), and downstream of the panel over the rigid wall ($x/\delta=10$). The corresponding van Driest-transformed mean streamwise velocity profiles are shown in Fig.~\ref{fig:uvdp}(a).

At each streamwise station, the van Driest transformation of the Favre-averaged streamwise velocity $\tilde{u}$ is given by
\begin{equation}
    u_{VD}^+(y) = \frac{1}{u_\tau}\int_0^y
    \sqrt{\frac{\overline{\rho}(\eta)}{\rho_w}}\,
    \frac{\mathrm{d}\tilde{u}}{\mathrm{d}\eta}\,\mathrm{d}\eta,
\end{equation}
where $\overline{\rho}$ is the mean density profile and $\rho_w$ is the mean wall density at the station of interest. The friction velocity $u_\tau=\sqrt{\tau_{w,\mathrm{in}}/\rho_{w,\mathrm{in}}}$ and viscous length $\delta_v=\nu_{w,\mathrm{in}}/u_\tau$ are based on the wall shear stress, density, and kinematic viscosity at the inflow. These inflow quantities provide the reference scales at all three stations, including within the separated region.

The profiles are plotted against $y^+=y/\delta_v$, with $y=0$ fixed at the rigid-wall elevation for both cases. The vertical direction is used as an approximation to the local wall-normal direction because the panel deflection is small. Thus, the Reynolds stresses in Fig.~\ref{fig:reynolds_stress_comparison} are compared at the same elevations, where the distance to the local wall can differ over the panel.

The upstream Reynolds stress profiles nearly coincide in the two cases (top left of Fig.~\ref{fig:reynolds_stress_comparison}). Around the recirculation station, where the panel is predominantly deflected downward, the compliant case exhibits stronger velocity fluctuations and a larger magnitude of the Reynolds shear stress for $y^+\lesssim40$. Above this range, the profiles are similar, indicating that the differences at this station are concentrated near the wall.

At $x/\delta=10$, where the wall is rigid in both cases, most of the Reynolds stress profiles are close to the rigid-wall reference. The streamwise normal stress still differs over $6\lesssim y^+\lesssim100$, indicating that changes in the streamwise fluctuations persist beyond the downstream edge of the panel.

The transformed mean velocity profiles in Fig.~\ref{fig:uvdp}(a) nearly coincide upstream and are again close at the downstream station. Around the recirculation station, the compliant case has a lower transformed mean velocity over much of the profile above $y^+\approx6$. At the downstream station, the closer agreement in mean velocity than in streamwise normal stress shows that the two statistics retain different signatures of the interaction with the panel.

\subsection{STBLI over a thermally coupled compliant panel}

We next compare the cooled and heated panels with the adiabatic compliant-panel case to examine how the thermal boundary condition changes the separated flow and the panel response. In the cooled and heated cases, the back face is held at the prescribed cavity temperature and the side faces are insulated. The temperature and normal heat flux are continuous across the flow-facing surface, allowing heat exchange to evolve with the coupled response.
The panel's thermal properties follow our earlier study of laminar shock-wave/boundary-layer interaction, in which thermal loading changed the dominant deformation pattern~\cite{SHAHRIAR2024104047}. The specific heat in Eq.~\eqref{eq:solid_heat_conduction} and the coefficient of linear thermal expansion in Eq.~\eqref{eq:thermal_strain} are specified by $c_V T_\infty/U_\infty^2=5.25\times10^{-4}$ and $\alpha T_\infty=3.7\times10^{-3}$, respectively. The remaining case parameters are given in Table~\ref{tab:tableT} for STBLI-FCc and STBLI-FHc.

\begin{figure}[hbt!]
    \centering
    \begin{subfigure}{0.85\textwidth}
        \centering
        \includegraphics[trim={0cm 0cm 0cm 0cm}, width=0.9\textwidth]{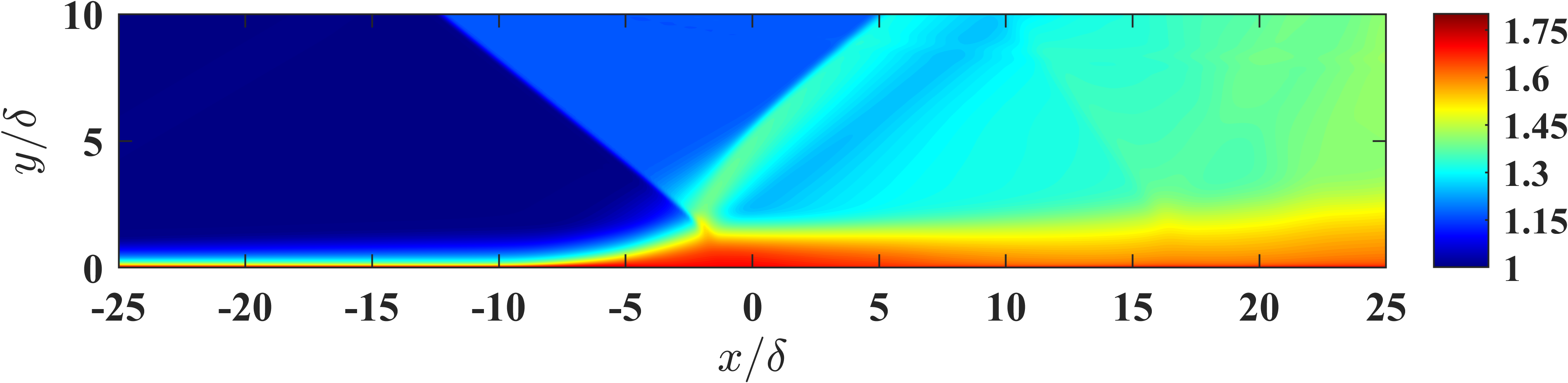}
        \caption{}
    \end{subfigure}
    
    \begin{subfigure}{0.85\textwidth}
        \centering
        \includegraphics[trim={0cm 0cm 0cm 0cm}, width=0.9\textwidth]{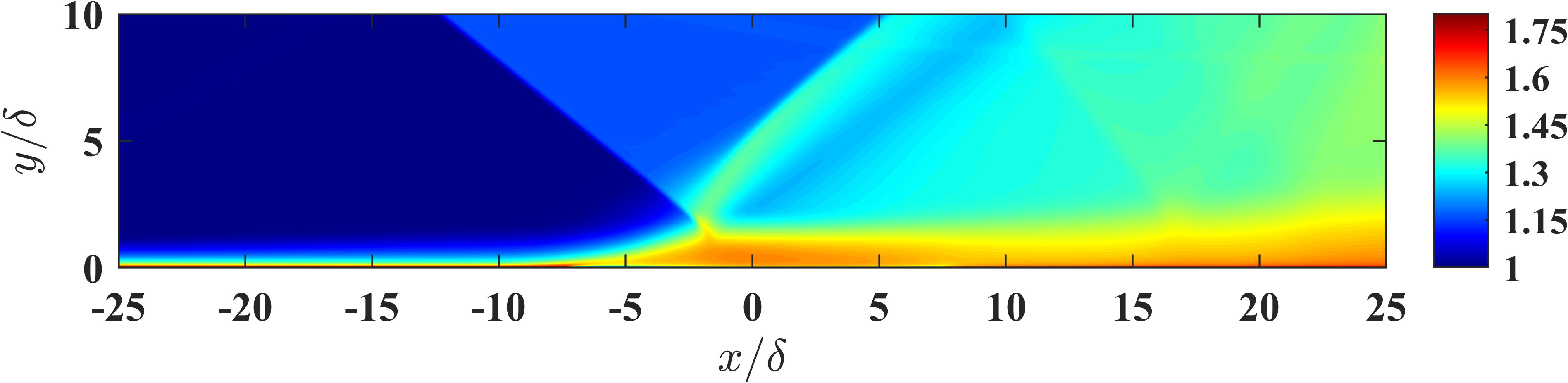}
        \caption{}
    \end{subfigure}

    \begin{subfigure}{0.85\textwidth}
        \centering
        \includegraphics[trim={0cm 0cm 0cm 0cm}, width=0.9\textwidth]{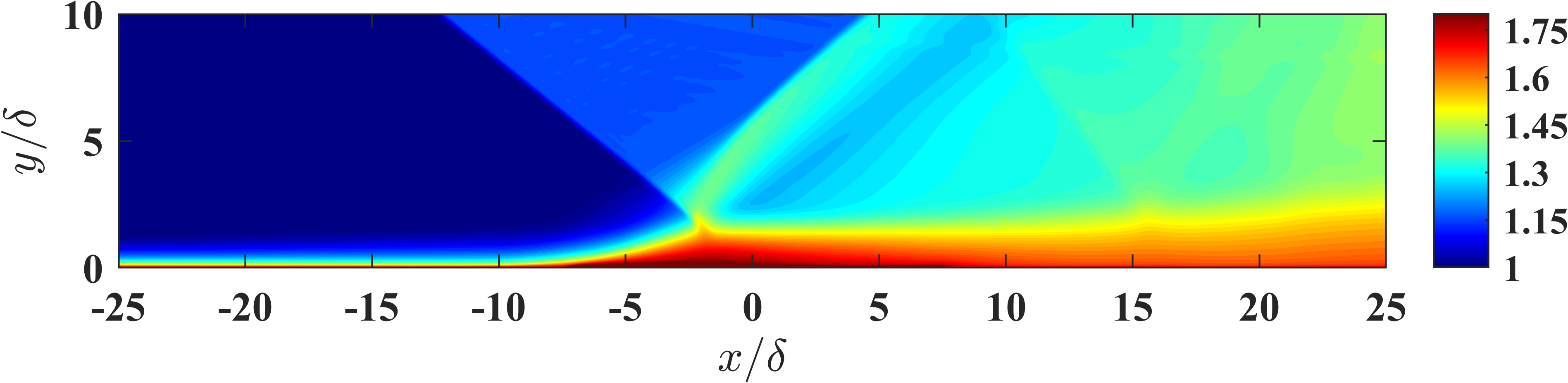}
        \caption{}
    \end{subfigure}
    
    \caption{Time-averaged fluid temperature $T/T_\infty$ on the midspan plane for the (a) adiabatic (STBLI-FAc), (b) cooled (STBLI-FCc), and (c) heated (STBLI-FHc) compliant panels.}%
    \label{fig:time_average_temp_coolvsheat}%
\end{figure}

Figure~\ref{fig:time_average_temp_coolvsheat} compares the time-averaged midspan temperature fields for the adiabatic, cooled, and heated panels. This comparison extends our earlier study of thermal effects in a laminar shock-wave/boundary-layer interaction~\cite{SHAHRIAR2024104047} to the turbulent cases considered here. The largest temperature differences are concentrated near the panel, particularly near the recirculating flow around the nominal shock impingement location. Relative to the adiabatic reference in Fig.~\ref{fig:time_average_temp_coolvsheat}(a), the cooled panel lowers the mean fluid temperature in this region in panel~(b), and the heated panel raises it in panel~(c). The mean velocity and Reynolds stress profiles discussed next show how the flow response persists downstream and how it varies with distance from the wall.

\subsubsection{Interaction over the cooled panel}
In STBLI-FCc, the back face of the panel is held at $T_{bw}/T_\infty=1.0$, below the turbulent recovery temperature $T_r/T_\infty=1.717$, so that heat can be removed through the back face. We use the adiabatic compliant case STBLI-FAc as the reference for assessing the response to cooling. The middle row of Fig.~\ref{fig:reynolds_stress_comparison} compares the two cases at the same upstream, around recirculation, and downstream stations used in the rigid-wall comparison.

The cooled and adiabatic cases have nearly identical Reynolds shear stress profiles at the upstream station, indicating little difference in the turbulent momentum flux of the incoming boundary layer. Over the panel at $x/\delta=0$, the differences extend away from the wall, with the cooled case exhibiting a higher density-weighted streamwise normal stress near $y^+\approx150$. This increase occurs in the same wall-normal region where the shear covariance reaches its most negative values.

The streamwise normal stress $\overline{\rho}\,\widetilde{u''u''}$ measures the density-weighted variance of the streamwise velocity, while $\overline{\rho}\,\widetilde{u''v''}$ represents the turbulent wall-normal flux of streamwise momentum. Low-speed ejections ($u''<0$, $v''>0$) and high-speed sweeps ($u''>0$, $v''<0$) both contribute negatively to the covariance. A negative mean covariance corresponds to a net turbulent flux of streamwise momentum toward the wall and gives a positive shear stress under the convention $-\overline{\rho}\,\widetilde{u''v''}$.
One contribution to the production of streamwise fluctuation energy is the wall-normal shear term $-\overline{\rho}\,\widetilde{u''v''}\,\partial\tilde{u}/\partial y$. Where the mean velocity increases with $y$, a negative shear covariance gives positive production through this term. Pressure--strain interactions can then redistribute fluctuation energy among the velocity components.

This energy balance helps interpret the higher streamwise normal stress over the cooled panel. Cooling changes the thermal field and the panel response, while the turbulent momentum flux also enters the mean momentum balance and can alter the shear that drives production. The profiles locate the changes in stress, and the relative contributions of production and redistribution would need to be evaluated from the corresponding transport budgets.

At the downstream station ($x/\delta=10$), the cooled and adiabatic Reynolds stress profiles are close for $y^+<10$, with more noticeable differences farther from the wall. The near-wall stresses therefore approach the adiabatic reference over the downstream rigid section, while a residual difference persists farther into the boundary layer. Cooling can increase the density of the fluid near the wall, altering the near-wall momentum balance and slowing boundary-layer growth~\cite{volpiani2018effects}.

In the present configuration, the cooled back-face condition is confined to the compliant panel. The differences at $x/\delta=10$ thus reflect how the boundary layer adjusts over the rigid surface after passing over the cooled, moving panel.

The van Driest-transformed mean velocity profiles for the cooled and adiabatic panels nearly coincide upstream, consistent with the close agreement in Reynolds shear stress at that station. Small differences appear around the recirculation and downstream stations in Fig.~\ref{fig:uvdp}(b), although the mean profiles remain close even where the Reynolds stress profiles differ. The velocity profiles use the same inflow scaling and fixed wall-normal datum as in the rigid-wall comparison.

\begin{figure}[hbt!]
    \centering
     \begin{subfigure}{0.21\textwidth}
        \centering
        \includegraphics[trim={0cm 0cm 12.5cm 0cm},clip, height=0.26\textheight]{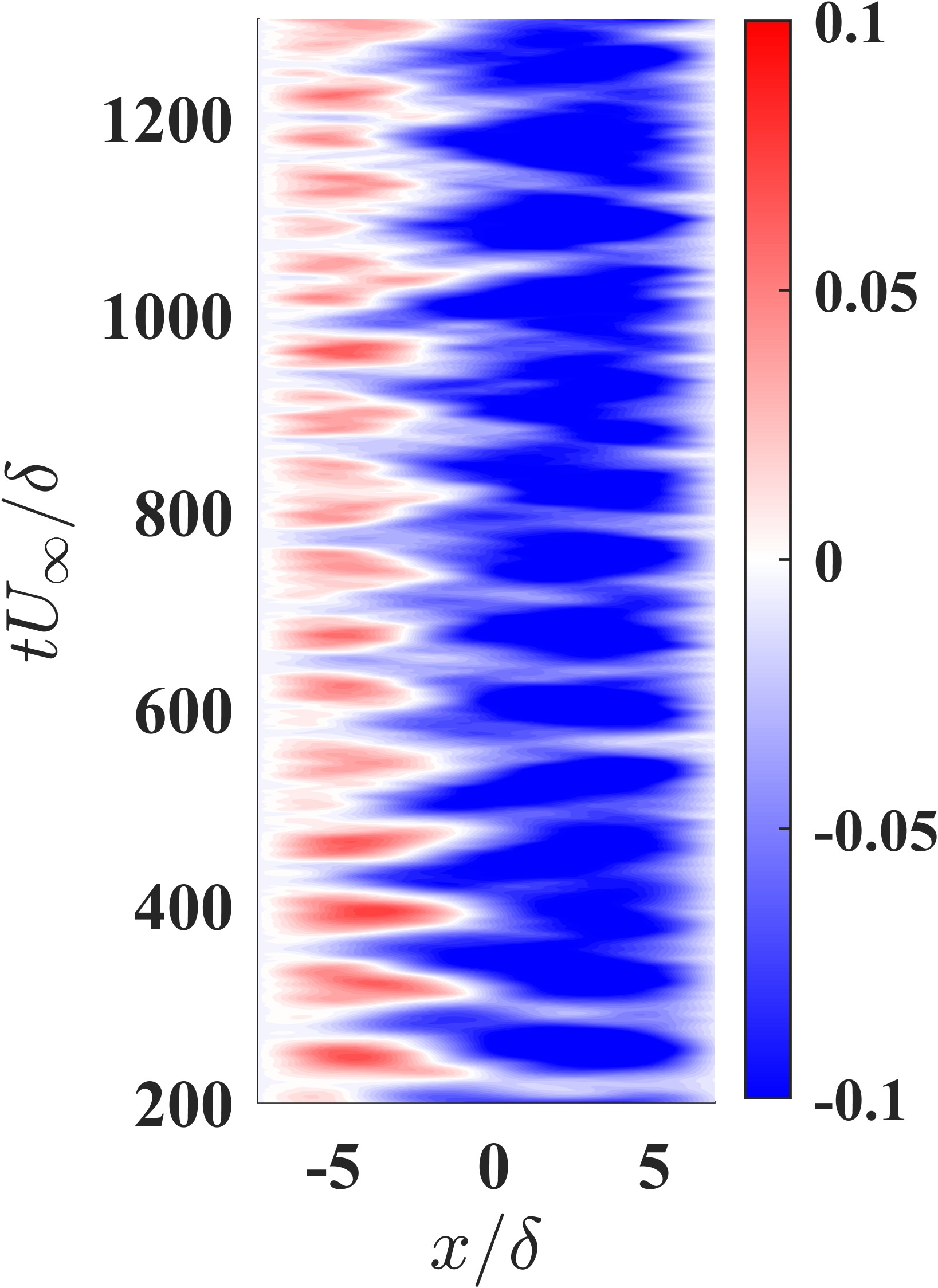}
        \caption{}
    \end{subfigure}
    \hspace{0.025\textwidth}%
    \begin{subfigure}{0.15\textwidth}
        \centering
        \includegraphics[trim={15cm 0cm 12.5cm 0cm},clip, height=0.26\textheight]{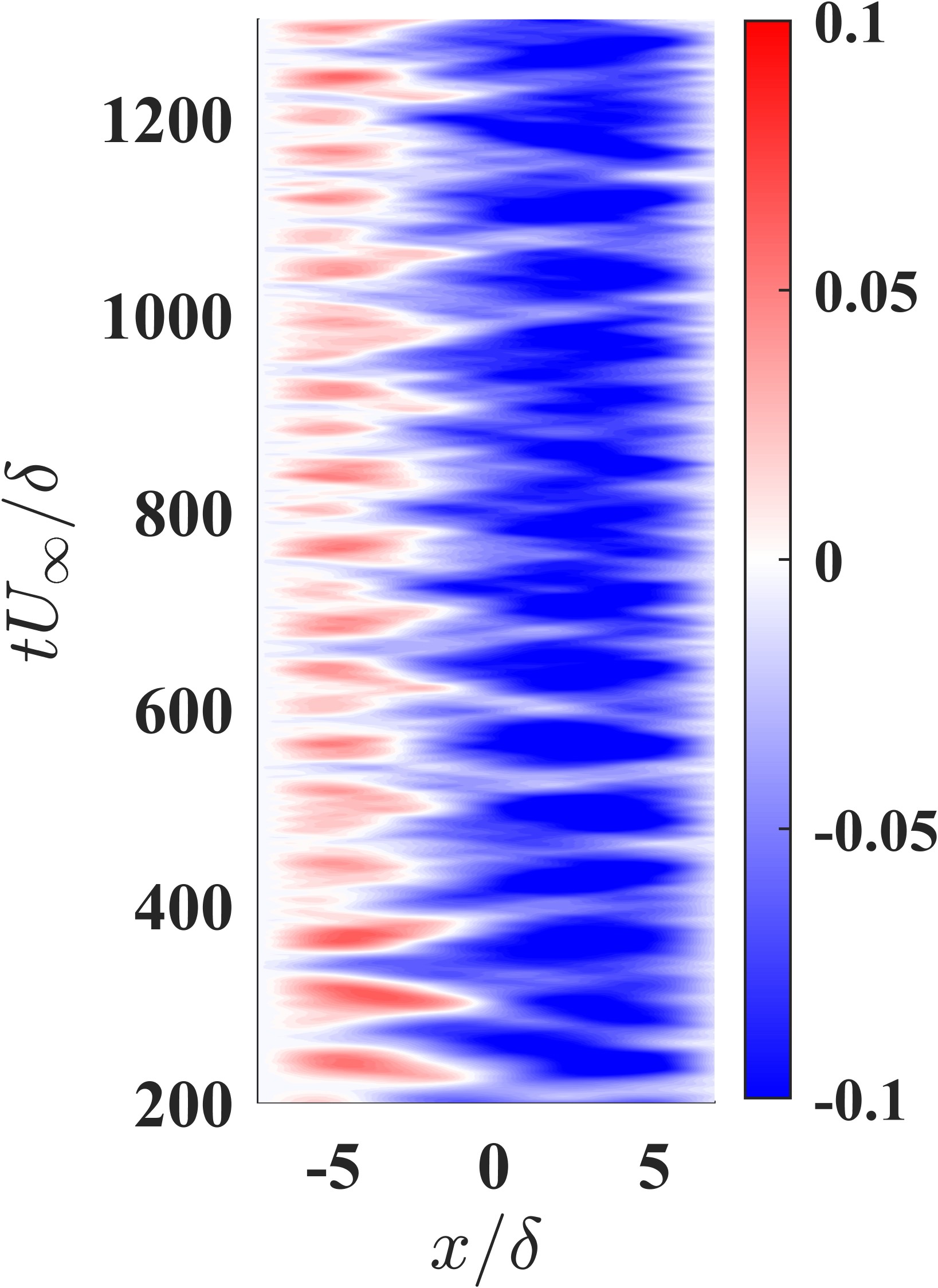}
        \caption{}
    \end{subfigure}
    \hspace{0.025\textwidth}%
    \begin{subfigure}{0.15\textwidth}
        \centering
        \includegraphics[trim={15cm 0cm 0cm 0cm},clip, height=0.26\textheight]{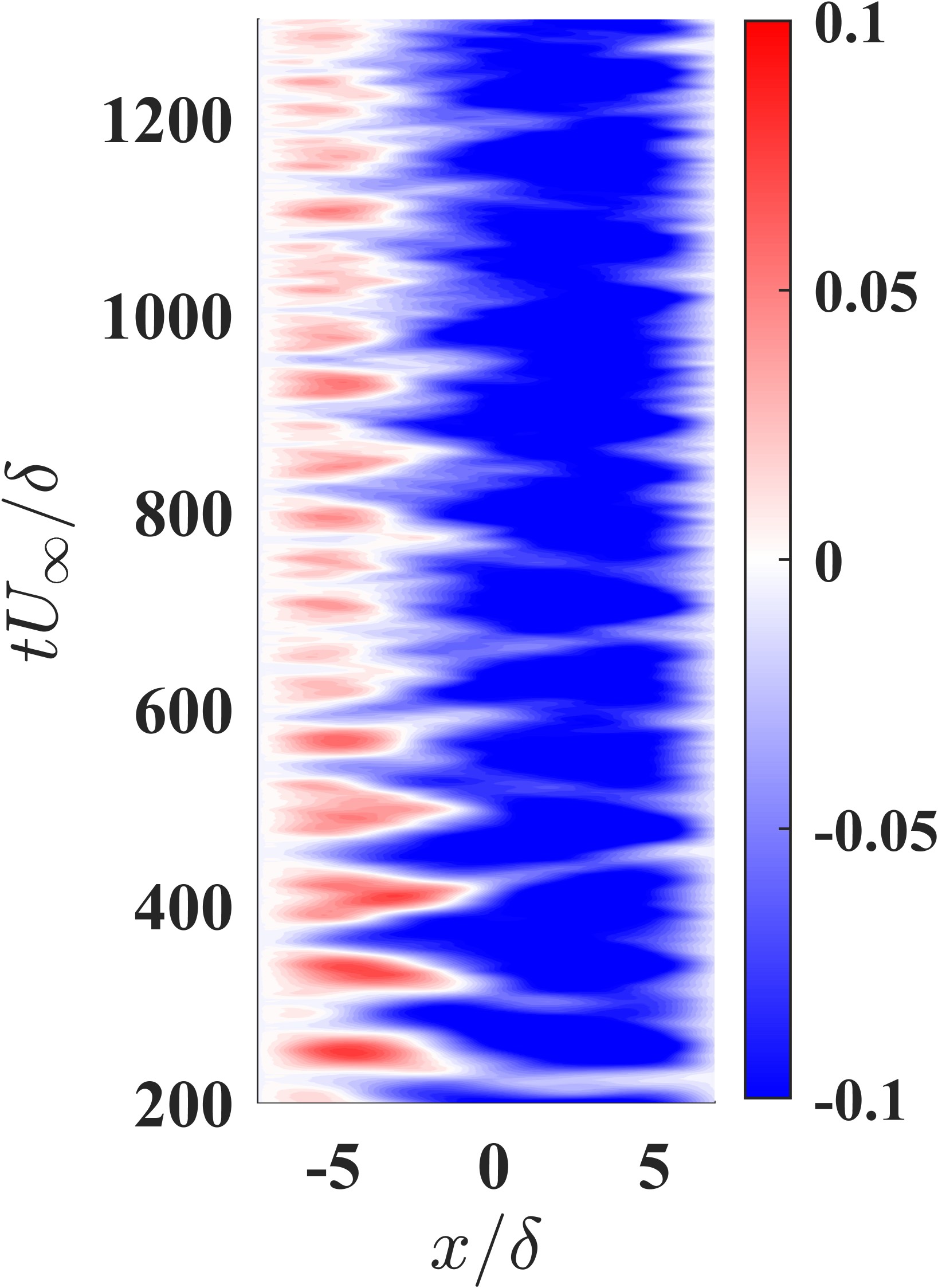}
        \caption{}
    \end{subfigure}
    \caption{Space--time maps of wall-normal panel displacement along the streamwise midspan line ($z/\delta=0$) for the (a) adiabatic (STBLI-FAc), (b) cooled (STBLI-FCc), and (c) heated (STBLI-FHc) cases. Displacement is scaled by $\delta$.}%
    \label{fig:panel_deformations}%
\end{figure}

Figure~\ref{fig:panel_deformations} compares the wall-normal displacement in the adiabatic, cooled, and heated cases along the streamwise midspan line of the flow-facing surface ($z/\delta=0$). The displacement data are sampled every 20 simulation time steps, corresponding to a sampling frequency of $3.57\,U_\infty/\delta$.

In each case, the flow is first advanced over a rigid surface until $tU_\infty/\delta=139$, when the panel is released and the flow and solid solvers are coupled. The multiplier on the aerodynamic load increases linearly from zero to one over $139\leq tU_\infty/\delta\leq144$, and the same ramp is applied to the interfacial heat flux in the cooled and heated cases, as described in Sec.~\ref{sec:Results}. After the initial adjustment, the panel oscillates about a mean shape with a pronounced downward deflection downstream of the nominal shock impingement location.

To compare the spatial structure of the panel response across the three thermal conditions, we apply proper orthogonal decomposition (POD) to snapshots of the wall-normal displacement over $-7.3<x/\delta<6.9$ and $-2.9<z/\delta<2.9$. The mean displacement is retained, so the decomposition includes both the mean deflected shape and the fluctuations about it. The spatial modes have unit Euclidean norm, and their time coefficients have the same displacement scaling as the snapshots.

\begin{figure}[hbt!]
    \centering
    \begin{subfigure}{0.26\textwidth}
        \centering
        \includegraphics[trim={0cm 0cm 0cm 0cm},clip, height=0.3\textheight]{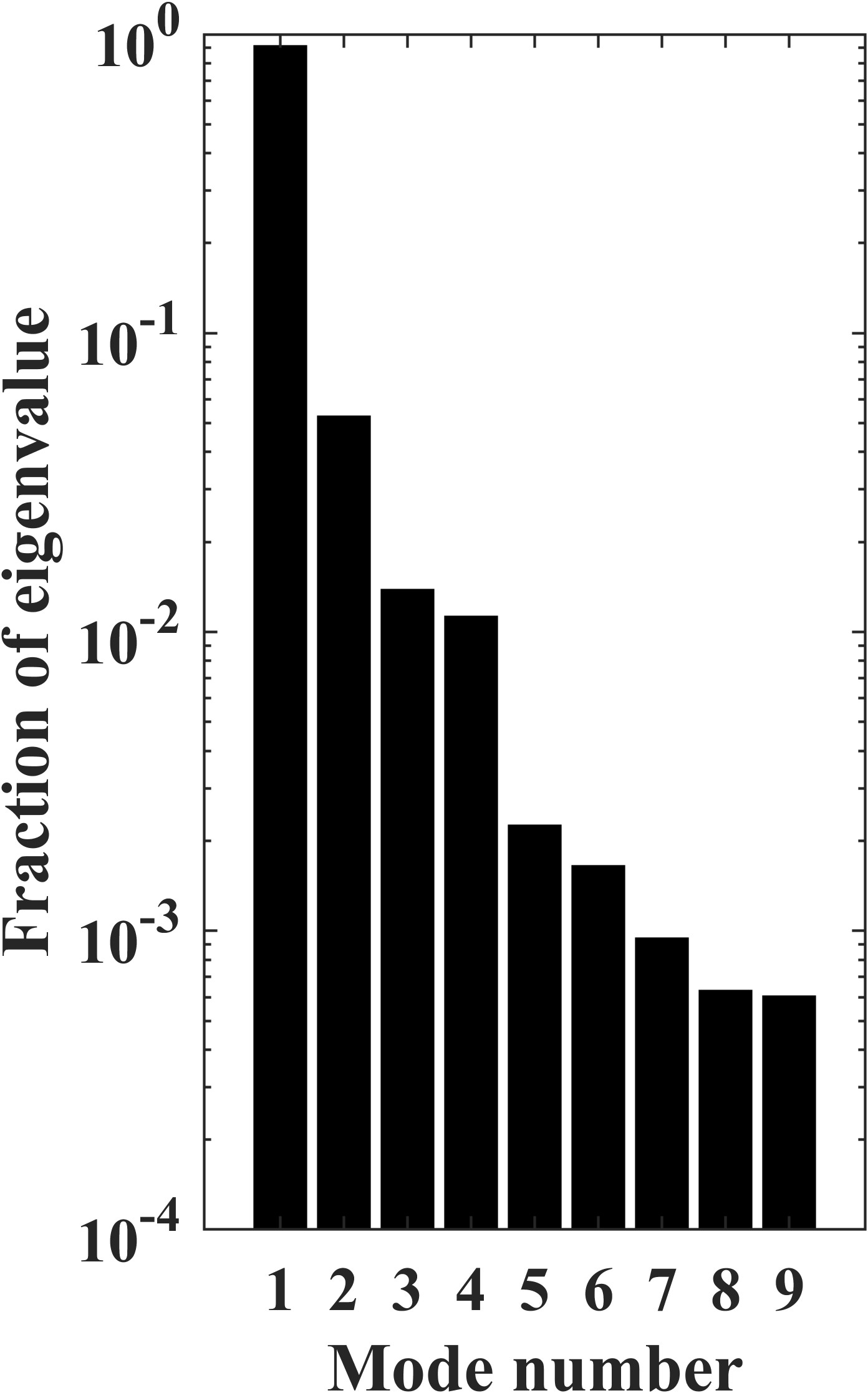}
        \caption{}
    \end{subfigure}
    \hspace{0.025\textwidth}%
    \begin{subfigure}{0.2\textwidth}
        \centering
        \includegraphics[trim={10.3cm 0cm 0cm 0cm},clip, height=0.3\textheight]{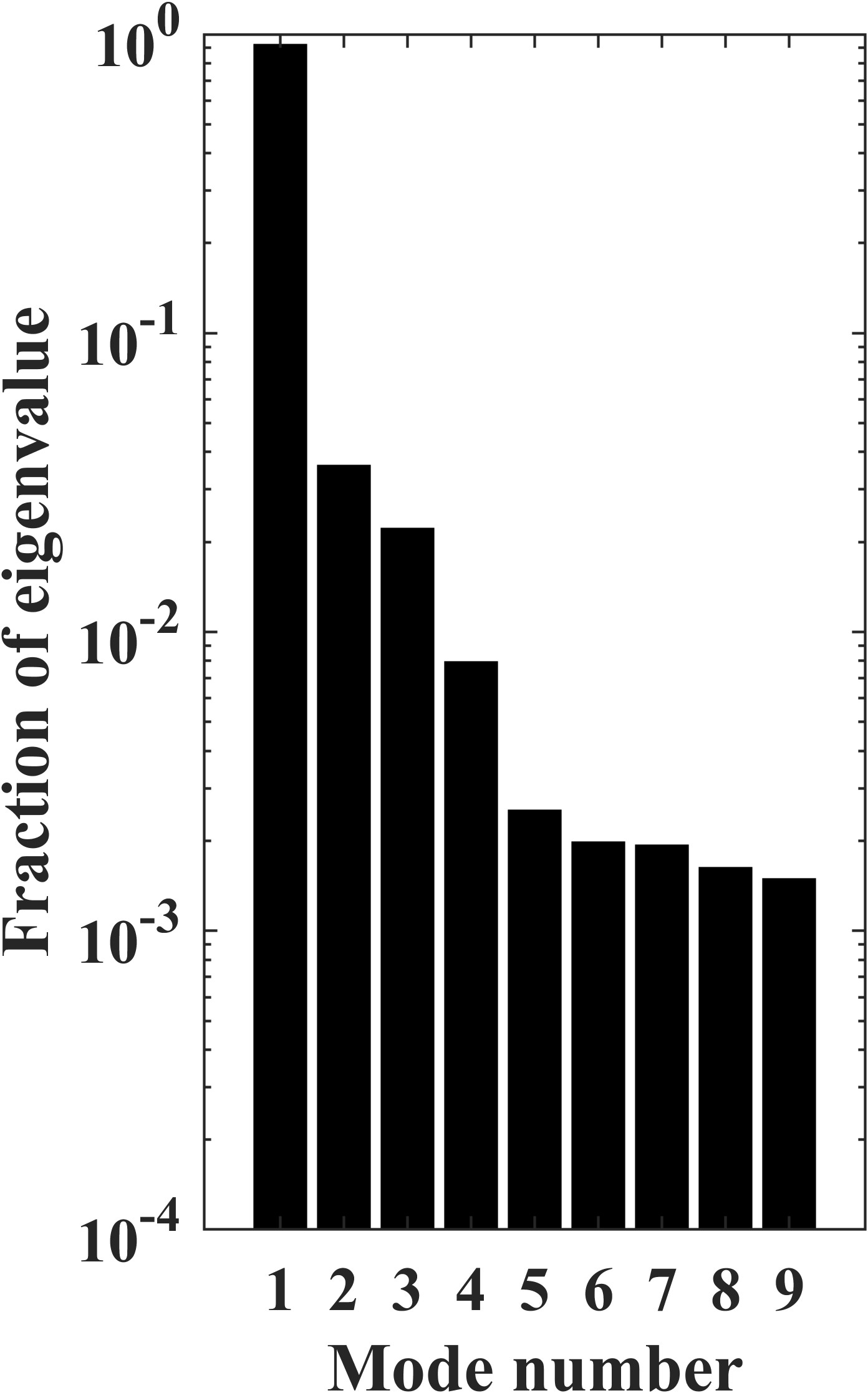}
        \caption{}
    \end{subfigure}
    \hspace{0.025\textwidth}%
    \begin{subfigure}{0.2\textwidth}
        \centering
        \includegraphics[trim={10.3cm 0cm 0cm 0cm},clip, height=0.3\textheight]{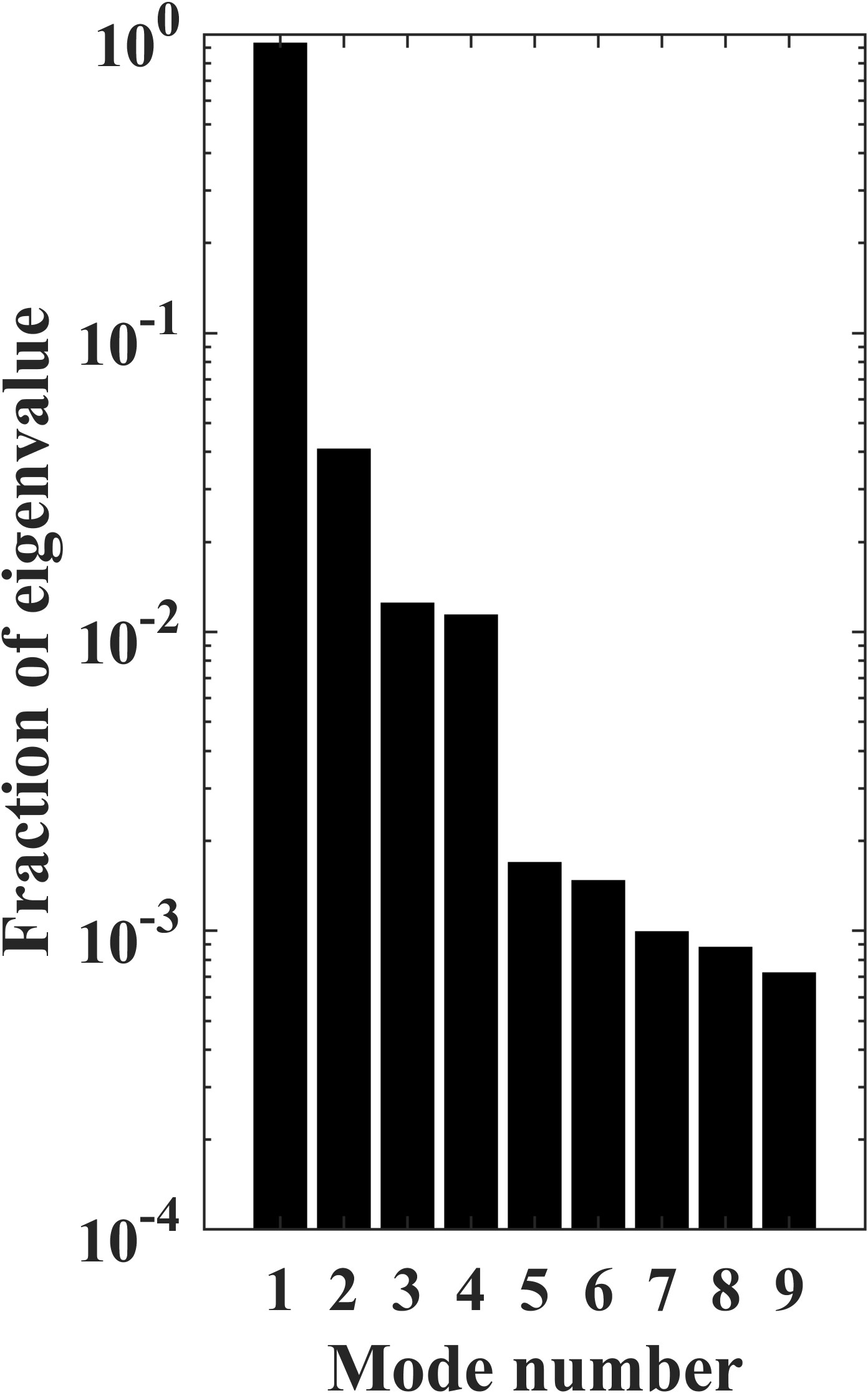}
        \caption{}
    \end{subfigure}
    \caption{Relative POD eigenvalue weights of the first nine wall-normal panel-displacement modes for the (a) adiabatic, (b) cooled, and (c) heated cases. The mean displacement is retained in the decomposition.}%
    \label{fig:pod_energy}%
\end{figure}

\begin{figure}[h!]
	\centering
    \includegraphics[trim={0cm 0cm 0cm 0cm}, width=0.6\textwidth]{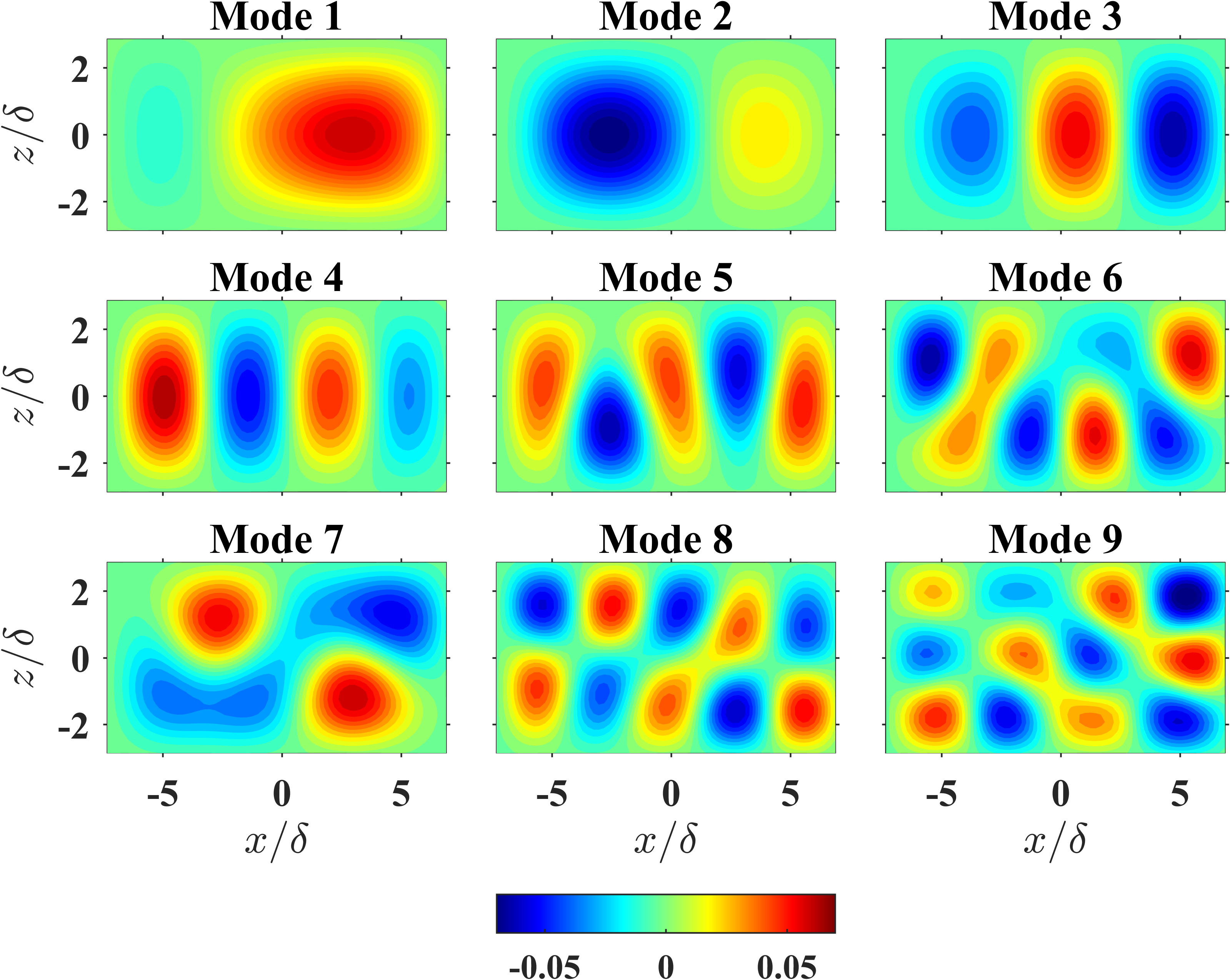}
	\caption{ Mode shapes of the surface deformation for adiabatic (Case STBLI-FAc)}%
	\label{fig:POD_Mod_Shape_Adiabatic}%
\end{figure}

\begin{figure}[hbt!]
	\centering
    \includegraphics[trim={0cm 0cm 0cm 0cm}, width=0.6\textwidth]{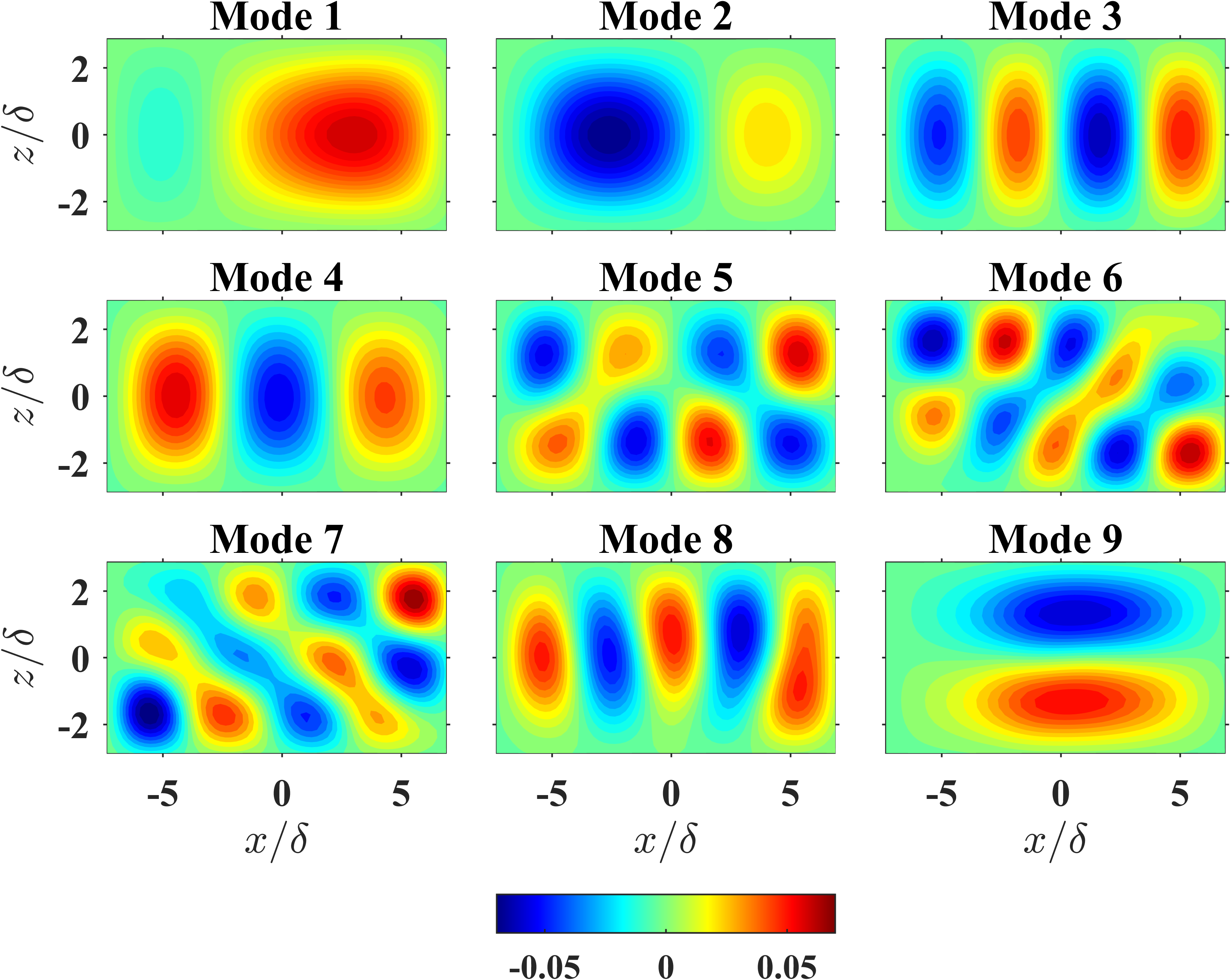}
	\caption{ Mode shapes of the surface deformation for cooling (Case STBLI-FCc)}%
	\label{fig:POD_Mod_Shape_Cooling}%
\end{figure}

\begin{figure}[hbt!]
	\centering
    \includegraphics[trim={0cm 0cm 0cm 0cm}, width=0.6\textwidth]{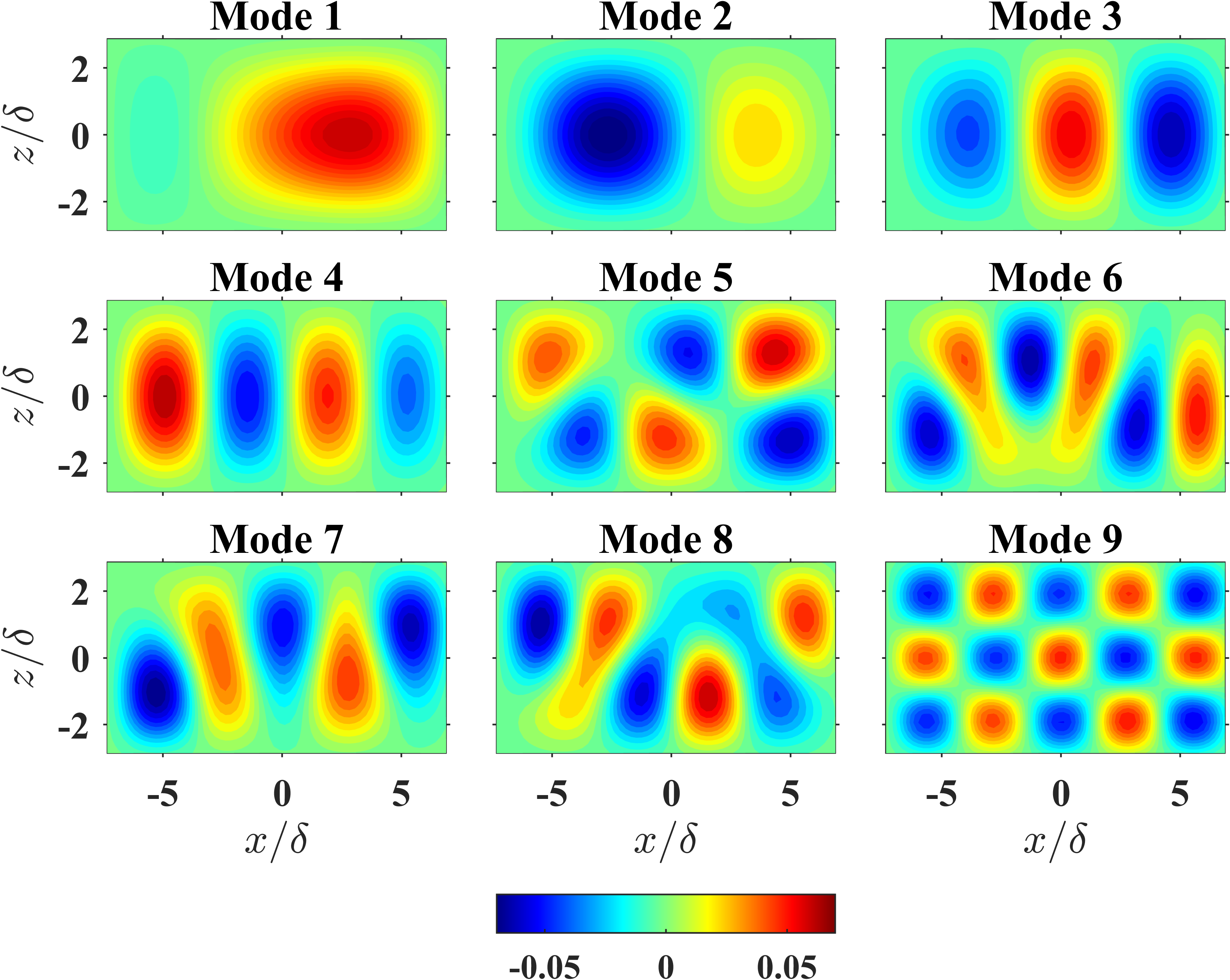}
	\caption{ Mode shapes of the surface deformation for heating (Case STBLI-FHc)}%
	\label{fig:POD_Mod_Shape_Heating}%
\end{figure}

\begin{figure}[hbt!]
    \centering
     \includegraphics[trim={0cm 0cm 0cm 0cm}, width=1\textwidth]{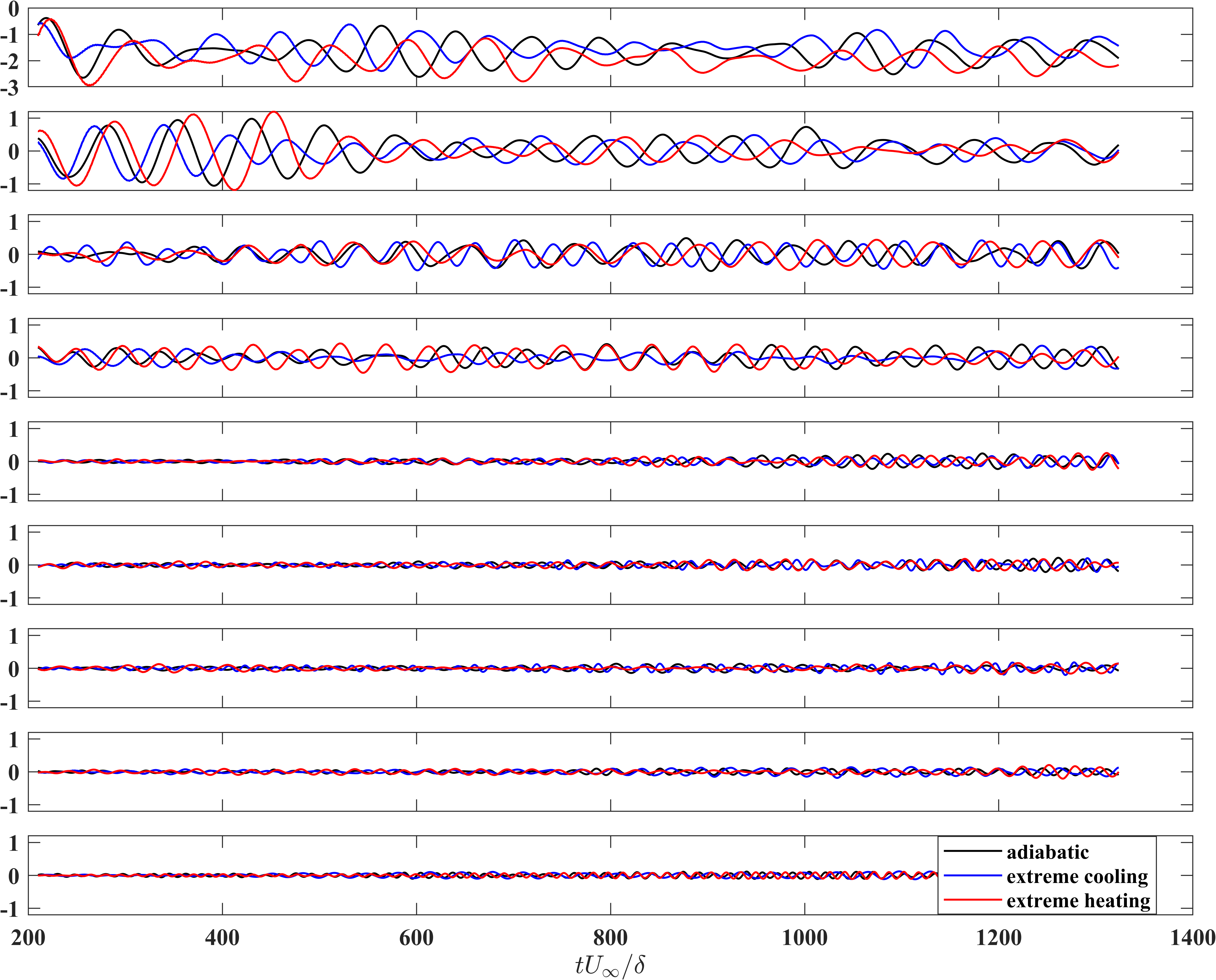}
    \caption{Time coefficients of the first nine POD modes of wall-normal panel displacement for the adiabatic, cooled, and heated cases.}%
    \label{fig:time_series_compare}%
\end{figure}

Figure~\ref{fig:pod_energy} compares the relative eigenvalue weights of the first nine modes. Their spatial patterns are shown in Figs.~\ref{fig:POD_Mod_Shape_Adiabatic}, \ref{fig:POD_Mod_Shape_Cooling}, and \ref{fig:POD_Mod_Shape_Heating} for the adiabatic, cooled, and heated cases, respectively. The time coefficients in Fig.~\ref{fig:time_series_compare} show how the amplitude of each pattern varies over the record.

The first mode has the largest eigenvalue weight in all three cases (Fig.~\ref{fig:pod_energy}) and primarily represents the mean deflected shape. Its largest displacement magnitude occurs downstream of the nominal shock impingement location, consistent with the larger pressure difference across the panel in that region. Its time coefficient varies about a nonzero value, showing that the amplitude of this large-scale deformation changes during the record.

Several modes of order five and above exhibit stronger spanwise variation than the leading modes. Their eigenvalue weights are smaller, although some of their time coefficients show more pronounced fluctuations during the later part of the record (Fig.~\ref{fig:time_series_compare}).

Modes 5--9 have larger relative eigenvalue weights in the cooled case than in the adiabatic case (Fig.~\ref{fig:pod_energy}a,b), indicating a greater contribution from spatially varying deformation patterns. The shapes also suggest a change in their ordering. In Figs.~\ref{fig:POD_Mod_Shape_Adiabatic} and \ref{fig:POD_Mod_Shape_Cooling}, the third and fourth adiabatic patterns visually resemble the fourth and third cooled patterns, respectively, and the fifth adiabatic pattern resembles the eighth cooled pattern.

\subsubsection{Interaction over the heated panel}

In STBLI-FHc, the back-face temperature is held at $T_{bw}/T_\infty=2.434$, above the turbulent recovery temperature $T_r/T_\infty=1.717$ (Table~\ref{tab:tableT}). As in the cooled case, the upstream Reynolds stress profiles remain close to those of the adiabatic compliant panel (bottom row of Fig.~\ref{fig:reynolds_stress_comparison}).

Around the recirculation station ($x/\delta=0$), the heated case exhibits lower streamwise and spanwise normal stresses over parts of the profiles than the adiabatic case. The clearest change is in the streamwise normal stress, whose peak is lower with heating and higher with cooling. The two thermal conditions therefore produce opposite changes in the peak of this stress over the panel, even though the upstream profiles are similar.

The displacement histories in Fig.~\ref{fig:panel_deformations} show differences in the midspan response of the heated and adiabatic panels. The structural model uses a fixed Young's modulus, with temperature entering through the thermal strain in Eq.~\eqref{eq:thermal_strain}. In a clamped panel, thermal expansion can alter the in-plane stress and the mean deflected shape, both of which can influence the effective stiffness governing the oscillatory response.
This is consistent with experiments by Daub et al.~\cite{daub2022experiments} that documented changes in stiffness and deflection under thermal loading of a prestressed panel.

The van Driest-transformed mean velocity profiles depart more from the adiabatic reference for the heated panel than for the cooled panel, both around the recirculation station and downstream (Fig.~\ref{fig:uvdp}(b,c)). The difference at $x/\delta=10$ shows that the mean flow continues to adjust over the rigid section after leaving the heated panel. Because wall temperature and panel motion evolve together in the simulation, these profile differences reflect the coupled response to heating.

The first four POD shapes for the heated panel closely resemble those of the adiabatic panel, with more visible differences in the spatial patterns of modes 5--9 (Figs.~\ref{fig:POD_Mod_Shape_Adiabatic} and \ref{fig:POD_Mod_Shape_Heating}). The relative eigenvalue weights also remain closer to the adiabatic distribution for the heated panel than for the cooled panel (Fig.~\ref{fig:pod_energy}). Thus, heating produces the larger departure in the mean velocity profiles, while cooling produces the clearer change in the relative contributions of the higher-order deformation patterns.

The surface-pressure partitioning analysis that follows examines how the pressure contributions vary across the same three thermal conditions.

\section{Surface pressure partitioning}

The velocity profiles and panel displacements show how cooling and heating affect the separated flow and the structural response. The pressure on the flow-facing surface links these observations to the aerodynamic loading because it contributes directly to the normal traction on the panel. Decompositions based on the momentum equation provide a way to relate the aerodynamic loading to quantities in the flow and on the boundaries~\citep{Wu1981aerodynamics1,Wu2018aerodynamics2,Chang1998aerodynamics}.

For a two-dimensional shock-wave/laminar-boundary-layer interaction over a compliant panel, Tavanashad and Shoele \cite{Vahid2021PPM} used pressure partitioning to compare the contributions of density gradients, vorticity, and far-field boundaries to the surface pressure under different thermal loads. They also used the method to examine the pressure contributions associated with the dominant panel-deformation modes.

Here, we apply the pressure partitioning method (PPM) to the three-dimensional turbulent interaction and compare the contributions to wall pressure for the adiabatic, cooled, and heated panels. The method projects the instantaneous momentum equation onto the gradient of an auxiliary potential, whose wall boundary condition determines the pressure quantity recovered by the projection. We formulate the pressure identity on the instantaneous fluid domain and use a flat-wall reference solution with an approximate wall mapping to evaluate the auxiliary field for the deforming panel.

\subsection{Pressure partitioning formulation}

Using mass conservation in Eq.~\eqref{fgoverning1}, we write the instantaneous nondimensional momentum Eq.\eqref{fgoverning2} in advective form,
\begin{equation}
    \rho\left[
    \frac{\partial\boldsymbol{u}}{\partial t}
    +(\boldsymbol{u}\cdot\boldsymbol{\nabla})\boldsymbol{u}
    \right]
    =-\boldsymbol{\nabla}p
    +\frac{1}{\mathrm{Re}}\boldsymbol{\nabla}\cdot\boldsymbol{\upsigma}_f,
    \label{eq:momentum}
\end{equation}
where $\boldsymbol{\upsigma}_f$ is the viscous stress defined in Eq.~\eqref{heatflux}, including the artificial shear and bulk viscosity contributions. The time derivative is taken at each fixed spatial position.

At a given instant, $\Omega$ denotes the fluid volume used in the partitioning, $w$ is its wall boundary, and $\Sigma$ comprises the remaining control surfaces. The auxiliary potential $\phi$ is harmonic in $\Omega$,
\begin{equation}
    \nabla^2\phi=0
    \qquad \text{in } \Omega.
    \label{eq:Laplace}
\end{equation}
With $\partial_n\phi=\boldsymbol{n}\cdot\boldsymbol{\nabla}\phi$ and $\boldsymbol{n}$ the outward unit normal to the fluid volume, the divergence theorem gives the compatibility condition
\begin{equation}
    \int_{\partial\Omega}\partial_n\phi\,\mathrm{d}S=0,
    \qquad \partial\Omega=w\cup\Sigma.
    \label{eq:compatibility}
\end{equation}

We take the inner product of Eq.~\eqref{eq:momentum} with $\boldsymbol{\nabla}\phi$ and integrate over $\Omega$. Applying the divergence theorem to the pressure term gives a boundary integral and a volume term proportional to $p\nabla^2\phi$, which vanishes by Eq.~\eqref{eq:Laplace}. Separating the wall integral from the contribution on $\Sigma$ gives
\begin{equation}
\begin{aligned}
    \int_w p\,\partial_n\phi\,\mathrm{d}S
    ={}&-\int_\Omega \rho\left[
        \frac{\partial\boldsymbol{u}}{\partial t}
        +(\boldsymbol{u}\cdot\boldsymbol{\nabla})\boldsymbol{u}
    \right]\cdot\boldsymbol{\nabla}\phi\,\mathrm{d}\mathcal{V}\\
    &+\frac{1}{\mathrm{Re}}\int_\Omega
    (\boldsymbol{\nabla}\cdot\boldsymbol{\upsigma}_f)
    \cdot\boldsymbol{\nabla}\phi\,\mathrm{d}\mathcal{V}
    -\int_\Sigma p\,\partial_n\phi\,\mathrm{d}S .
\end{aligned}
\label{eq:integral_form_momentum}
\end{equation}

To recover the pressure at a point $\boldsymbol{x}_0$ on the wall, we prescribe
\begin{equation}
    \left.\partial_n\phi\right|_w
    =\delta_w(\boldsymbol{x},\boldsymbol{x}_0),
    \label{eq:bc}
\end{equation}
where $\delta_w$ is the Dirac delta on $w$, normalized to unit integral with respect to the physical wall area element $\mathrm{d}S$. The wall integral in Eq.~\eqref{eq:integral_form_momentum} then gives $p(\boldsymbol{x}_0)$. Compatibility requires $\int_\Sigma\partial_n\phi\,\mathrm{d}S=-1$, so the pressure entering the boundary contribution on $\Sigma$ is evaluated using the same reference as the wall pressure.

Following Tavanashad and Shoele~\cite{Vahid2021PPM}, we express the right-hand side of Eq.~\eqref{eq:integral_form_momentum} as seven contributions,
\begin{equation}
    p(\boldsymbol{x}_0)
    =\text{I}+\text{II}+\text{III}+\text{IV}+\text{V}+\text{VI}+\text{VII}.
    \label{eq:ppm}
\end{equation}
Let $K=\boldsymbol{u}\cdot\boldsymbol{u}/2$ be the kinetic energy per unit mass and $\boldsymbol{\omega}=\boldsymbol{\nabla}\times\boldsymbol{u}$ the vorticity. Writing $(\boldsymbol{u}\cdot\boldsymbol{\nabla})\boldsymbol{u}=\boldsymbol{\nabla}K+\boldsymbol{\omega}\times\boldsymbol{u}$ and using $\rho\boldsymbol{\nabla}K=\boldsymbol{\nabla}(\rho K)-K\boldsymbol{\nabla}\rho$ separates the density-gradient and vorticity terms from the boundary contributions. Terms I--III represent local acceleration, density gradients, and vorticity, respectively, and term IV collects the pressure and kinetic-energy contributions on $\Sigma$ and the kinetic-energy contribution on $w$.

The physical viscous stress gives the boundary term V and the viscosity-gradient term VI. Term VII collects the corresponding boundary and volume contributions from the artificial shear viscosity $\mu^*$ and bulk viscosity $\beta^*$ in Eq.~\eqref{heatflux}. With $\theta=\boldsymbol{\nabla}\cdot\boldsymbol{u}$, $\lambda=-2\mu/3$, and $\delta_{ij}$ the Kronecker delta, the tensor used in the viscosity-gradient terms is
\begin{equation}
    G_{ij}=2\left(\theta\delta_{ij}-\frac{\partial u_j}{\partial x_i}\right),
    \qquad
    (\mathbf{G}\boldsymbol{\nabla}m)_i
    =G_{ij}\frac{\partial m}{\partial x_j},
\end{equation}
where repeated indices are summed and $m=\mu$ or $\mu^*$ as appropriate. The seven terms in Eq.~\eqref{eq:ppm} are then
\begin{subequations}\label{eq:partitions}
\begin{align}
    \text{I}
    &= -\int_\Omega \rho\frac{\partial\boldsymbol{u}}{\partial t}
       \cdot\boldsymbol{\nabla}\phi\,\mathrm{d}\mathcal{V},\\
    \text{II}
    &= \,\,\,\,\int_\Omega K\,\boldsymbol{\nabla}\rho
       \cdot\boldsymbol{\nabla}\phi\,\mathrm{d}\mathcal{V},\\
    \text{III}
    &= -\int_\Omega \rho(\boldsymbol{\omega}\times\boldsymbol{u})
       \cdot\boldsymbol{\nabla}\phi\,\mathrm{d}\mathcal{V},\\
    \text{IV}
    &= -\int_\Sigma (p+\rho K)\,\partial_n\phi\,\mathrm{d}S
       -\int_w \rho K\,\partial_n\phi\,\mathrm{d}S,\\
    \text{V}
    &= \,\,\,\,\frac{1}{\mathrm{Re}}\int_{\partial\Omega}
       \left[(\lambda+2\mu)\theta\,\partial_n\phi
       -\mu(\boldsymbol{n}\times\boldsymbol{\omega})
       \cdot\boldsymbol{\nabla}\phi\right]\,\mathrm{d}S,\\
    \text{VI}
    &= -\frac{1}{\mathrm{Re}}\int_\Omega
       (\mathbf{G}\boldsymbol{\nabla}\mu)
       \cdot\boldsymbol{\nabla}\phi\,\mathrm{d}\mathcal{V},\\
    \text{VII}
    &= \begin{aligned}[t]
       &\,\,\,\,\,\,\frac{1}{\mathrm{Re}}\int_{\partial\Omega}
       \left[(\beta^*+2\mu^*)\theta\,\partial_n\phi
       -\mu^*(\boldsymbol{n}\times\boldsymbol{\omega})
       \cdot\boldsymbol{\nabla}\phi\right]\,\mathrm{d}S\\
       &-\frac{1}{\mathrm{Re}}\int_\Omega
       (\mathbf{G}\boldsymbol{\nabla}\mu^*)
       \cdot\boldsymbol{\nabla}\phi\,\mathrm{d}\mathcal{V}.
       \end{aligned}
\end{align}
\end{subequations}
The wall integral in term IV vanishes for a stationary no-slip wall. On the compliant panel, the no-slip condition gives the fluid velocity at the wall as the instantaneous panel velocity, so the wall kinetic-energy contribution is retained. For each pressure evaluation point, the volume and boundary quadratures require the corresponding auxiliary field throughout the integration domain.

We construct the reference potential in the half-space $y>0$, with the undeformed wall at $y=0$, and use the resulting kernel in the finite integration domain. In the numerical reconstruction, a normalized disk source replaces the surface delta in Eq.~\eqref{eq:bc}, giving a disk-averaged pressure for the ideal flat-wall kernel. For the deforming panel, the reference kernel is evaluated with an approximate wall mapping, and the exact pressure identity provides the basis for assessing the reconstruction residual.

\subsection{Solution for the auxiliary potential $\phi$}
The wall boundary condition in Eq.~\eqref{eq:bc} is imposed on the instantaneous panel surface, whose position changes as the panel deforms. In the simulations, the largest downward displacement is approximately $0.2\delta$, and the panel extends approximately $15\delta$ in the streamwise direction and $6\delta$ in the spanwise direction. The corresponding displacement-to-length ratios are approximately $0.0133$ and $0.033$, respectively. These ratios, together with the smooth deformation observed in the simulations, motivate a perturbation about the undeformed wall, with the local surface slopes governing the change in the wall normal.
A displacement of $0.2\delta$ can still affect the near-wall flow, including shock motion and the onset of separation. The expansion below describes how the displaced surface changes the boundary condition for the auxiliary potential. In the numerical partitioning, we retain the zeroth-order kernel and evaluate it using the approximate wall mapping described in Fig.~\ref{fig:phi0_mapping}, with the flow fields taken from the coupled simulation.

At a given instant, we write the wall elevation as $y_w=\epsilon\eta(x,z)$, where $\epsilon$ is the maximum absolute wall displacement scaled by $\delta$ and $\eta$ is the signed displacement shape normalized by that amplitude. The auxiliary potential then admits the formal expansion~\cite{vandyke1964perturbation_methods,Prosperetti2011Perturbation}
\begin{equation}
    \phi=\phi_0+\epsilon\phi_1+\epsilon^2\phi_2+O(\epsilon^3).
    \label{eq:phi_expansion}
\end{equation}
Here, $\phi_0$ is the solution on the undeformed wall at $y=0$, and $\phi_1$ and $\phi_2$ represent the first- and second-order corrections associated with the displaced boundary.

For the surface $y=y_w(x,z)$, the unit normal points outward from the fluid and has a negative $y$ component. The normal and the physical wall area element are
\begin{equation}
    \left.\boldsymbol{n}\right|_w
    =\frac{(\epsilon\partial_x\eta,-1,\epsilon\partial_z\eta)}{J_w},
    \qquad
    \mathrm{d}S=J_w\,\mathrm{d}x\,\mathrm{d}z,
    \qquad
    J_w=\sqrt{1+\epsilon^2|\boldsymbol{\nabla}_{\parallel}\eta|^2},
\end{equation}
where $\boldsymbol{\nabla}_{\parallel}=(\partial_x,\partial_z)$ denotes differentiation in the horizontal coordinate directions. The area factor has the expansion $J_w=1+\tfrac12\epsilon^2|\boldsymbol{\nabla}_{\parallel}\eta|^2+O(\epsilon^4)$, so the difference between the physical and projected area elements enters at second order.

Let $\delta_{\parallel}$ denote the point delta at $(x_0,z_0)$ normalized with respect to $\mathrm{d}x\,\mathrm{d}z$. Since $\mathrm{d}S=J_w\,\mathrm{d}x\,\mathrm{d}z$, the surface delta in Eq.~\eqref{eq:bc} is $\delta_w=\delta_{\parallel}/J_w$. Substituting the wall normal into Eq.~\eqref{eq:bc} and multiplying by $J_w$ gives
\begin{equation}
    -\left.\frac{\partial\phi}{\partial y}\right|_w
    +\epsilon\,\boldsymbol{\nabla}_{\parallel}\eta
    \cdot\left.\boldsymbol{\nabla}_{\parallel}\phi\right|_w
    =\delta_{\parallel}.
    \label{eq:bc_with_normal}
\end{equation}
The effect of evaluating the normal derivative at the displaced wall can be seen by expanding the vertical derivative about $y=0$. Away from the point-source singularity, this gives
\begin{equation}
    \left.\frac{\partial\phi}{\partial y}\right|_w
    =\left.\frac{\partial\phi}{\partial y}\right|_{y=0}
    +\epsilon\eta\left.\frac{\partial^2\phi}{\partial y^2}\right|_{y=0}
    +\frac{\epsilon^2\eta^2}{2}
      \left.\frac{\partial^3\phi}{\partial y^3}\right|_{y=0}
    +O(\epsilon^3).
    \label{eq:dphidy_wall}
\end{equation}
Combining Eqs.~\eqref{eq:phi_expansion}, \eqref{eq:bc_with_normal}, and \eqref{eq:dphidy_wall}, the zeroth-order boundary condition is
\begin{equation}
    -\left.\frac{\partial\phi_0}{\partial y}\right|_{y=0}
    =\delta_{\parallel}.
    \label{eq:bc_full}
\end{equation}

At this order, the reference wall has normal $(0,-1,0)$ and lies at $y=0$. The higher-order terms describe the effects of evaluating the derivatives at the displaced wall and of tilting the local normal. The numerical procedure uses the flat-wall solution to Eq.~\eqref{eq:bc_full} and accounts for the wall displacement approximately through the coordinate mapping.

The point-source solution to Eq.~\eqref{eq:bc_full} is the half-space Neumann Green's function. For a field point $\boldsymbol{x}=(x,y,z)$ and a source point $\boldsymbol{x}_0=(x_0,y_0,z_0)$ on the reference wall, it is
\begin{equation}
    {\phi_0}_{N}(\boldsymbol{x};\boldsymbol{x}_0)
    =\frac{1}{2\pi\sqrt{(x-x_0)^2+(y-y_0)^2+(z-z_0)^2}},
    \qquad y\geq y_0.
    \label{eq:phi_0_solution}
\end{equation}
Here, $y_0=0$, and $(x_0,z_0)$ gives the in-plane position at which the wall pressure is evaluated in Eq.~\eqref{eq:ppm}.

For the numerical reconstruction, we distribute the unit wall source uniformly over a circular disk of radius $a$ centered at $(x_0,z_0)$. In cylindrical coordinates centered on the probe, $r=\sqrt{(x-x_0)^2+(z-z_0)^2}$, and the outward normal derivative on the flat reference wall is
\begin{equation}
    -\left.\frac{\partial {\phi_0}_{D}}{\partial y}\right|_{y=0}
    =
    \begin{cases}
        1/(\pi a^2), & r<a,\\
        0, & r>a.
    \end{cases}
\end{equation}
The normal derivative integrates to one over the wall, and the corresponding axisymmetric potential is given by the disk-source solution of Cole et al.~\cite{cole2010heatconduction},
\begin{equation}\label{eq:disk_source_phi}
     {\phi_0}_{D}(r,\theta,y) = \frac{1}{\pi a }\int_0^{\infty} J_0(\beta \frac{r}{a}) J_1(\beta) \frac{e^{-\beta \frac{y}{a}}}{\beta} d\beta,
\end{equation}
and the derivatives with respect to $y$ and $r$ are,
\begin{subequations}\label{eq:der_disk_source_phi}
    \begin{align}
    \frac{{\partial \phi_0}_{D}}{\partial y} &= -\frac{1}{\pi a^2 }\int_0^{\infty} J_0(\beta \frac{r}{a}) J_1(\beta) e^{-\beta \frac{y}{a}} d\beta \\
    \frac{{\partial \phi_0}_{D}}{\partial r} &= -\frac{1}{\pi a^2 }\int_0^{\infty} J_1(\beta \frac{r}{a}) J_1(\beta) e^{-\beta \frac{y}{a}} d\beta,
    \end{align}
\end{subequations}
Here, $J_i$ is the Bessel function of the first kind of order $i$, and $a$ is the probe radius. Distributing the source over a finite disk removes the point singularity at the probe center and represents the spatial averaging of an idealized circular pressure probe. Substituting the normalized disk source into the wall integral in Eq.~\eqref{eq:integral_form_momentum} gives the pressure recovered by the ideal flat-wall kernel,
\begin{equation}
    p_a(\boldsymbol{x}_0)
    =\frac{1}{\pi a^2}\int_{r<a}p(x,0,z)\,\mathrm{d}x\,\mathrm{d}z.
\end{equation}

\begin{figure}[hbt!]
    \centering
    \begin{overpic}[width=1\linewidth]{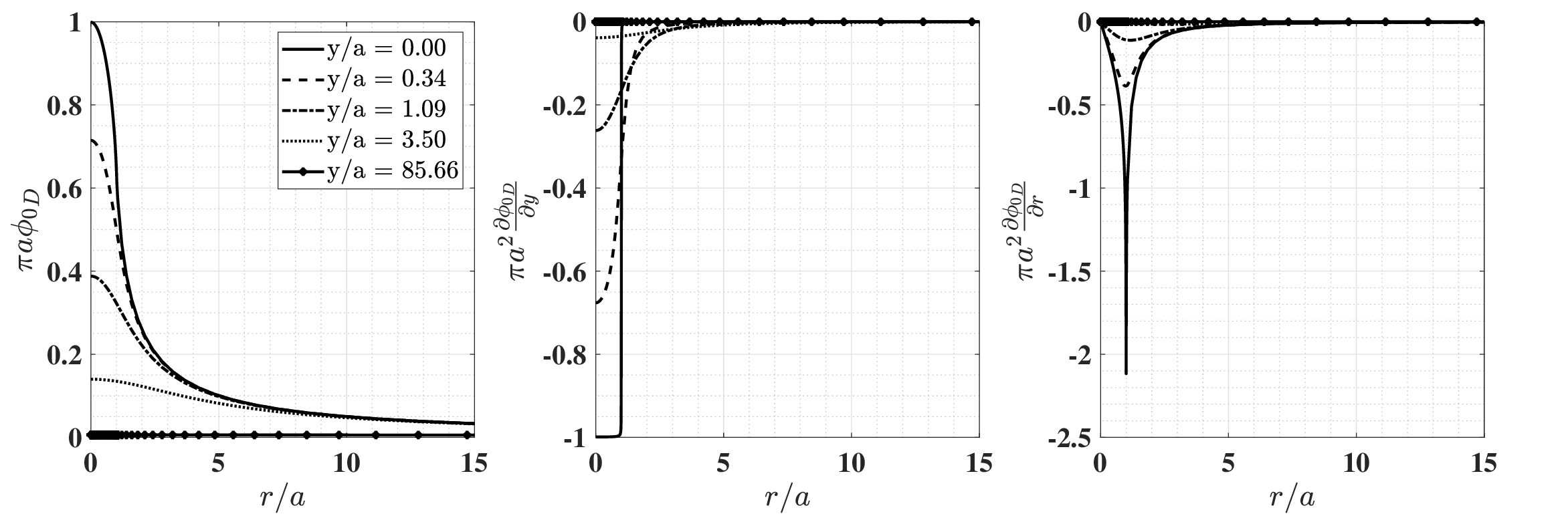} 
        \put(39.1,3.3){\color{black}\fontsize{8pt}{10pt}\selectfont $1$}
        \put(39.5,4.8){\color{black}\rule{0.1pt}{5pt}}
        \put(71.2,3.3){\color{black}\fontsize{8pt}{10pt}\selectfont $1$}
        \put(71.63,4.8){\color{black}\rule{0.1pt}{5pt}}
    \end{overpic}
    \caption{Auxiliary potential ${\phi_0}_{D}$ and its vertical and radial derivatives for a circular source on the flat reference wall at $y=0$. The outward normal derivative integrated over the wall is unity. Profiles are shown against $r/a$ at the indicated heights $y/a$, where $a$ is the disk radius.}
    \label{fig:phi0_D}%
\end{figure}

Figure~\ref{fig:phi0_D} shows the disk potential and its radial and vertical derivatives at several heights above the reference wall. The potential and derivatives from Eqs.~\eqref{eq:disk_source_phi} and \eqref{eq:der_disk_source_phi} are tabulated on a grid with points clustered near the source and where the derivatives vary rapidly. The numerical evaluation uses a minimum height of $y/a=10^{-4}$.

For $r>0$, the horizontal Cartesian derivatives follow from the radial derivative through
\begin{equation}
    \left(
        \frac{\partial {\phi_0}_{D}}{\partial x},
        \frac{\partial {\phi_0}_{D}}{\partial z}
    \right)
    =
    \frac{1}{r}\frac{\partial {\phi_0}_{D}}{\partial r}
    (x-x_0,z-z_0).
\end{equation}
At $r=0$, axisymmetry gives zero for both horizontal Cartesian derivatives.

At distances large compared with the disk radius $a$, the unit-flux disk and point sources have the same leading-order potential and gradient. We therefore use the disk solution near the probe and the simpler point-source solution farther away, reducing the cost of evaluating the quadrature weights. The two solutions are blended in the transition region defined below.

\begin{equation}
\mathcal{S}
= \left\{ (r,\theta,y): r\leq r_s \land\ y\leq y_s \right\},
\end{equation}

\begin{equation}
\mathcal{M}
=\left\{(r,\theta,y):r<r_e\ \land\ y<y_e\right\},
\end{equation}

\begin{equation}
\mathcal{B} =\mathcal{M} \setminus \mathcal{S}, \quad \mathcal{F} = \mathcal{M}^{c},
\end{equation}

\begin{equation}
\phi_0(r,\theta,y) =
\begin{cases}
{\phi_0}_{D}(r,\theta,y),
& (r,\theta,y)\in\mathcal{S},
\\[6pt]
\left(1-w\right){\phi_0}_{D}(r,\theta,y)
+
w{\phi_0}_{N}(r,\theta,y),
& (r,\theta,y)\in\mathcal{B},
\\[6pt]
{\phi_0}_{N}(r,\theta,y),
& (r,\theta,y)\in\mathcal{F},
\end{cases}
\end{equation}

\begin{equation}
s_r
=
\frac{r-r_s}{r_e-r_s},
\qquad
s_y
=
\frac{y-y_s}{y_e-y_s},
\end{equation}

\begin{equation}\label{eq:blend_weight}
w(r,y)
=
\frac{1}{2} \left[ 1+
\tanh \left(
\frac{\max(s_r,s_y)-1/2}
{\delta_{\mathrm{blend}}}
\right) \right],
\end{equation}
The coordinate pairs $(r_s,y_s)$ and $(r_e,y_e)$ define the inner and outer limits of the transition, respectively. The regions $\mathcal{S}$, $\mathcal{B}$, and $\mathcal{F}$ correspond to the disk solution, the blend, and the point-source solution, with $\theta\in[0,2\pi)$. The parameter $\delta_{\mathrm{blend}}$ controls how rapidly the weight $w(r,y)$ varies across the transition.

\begin{figure}[hbt!]
    \centering
    \begin{overpic}[width=0.75\linewidth]{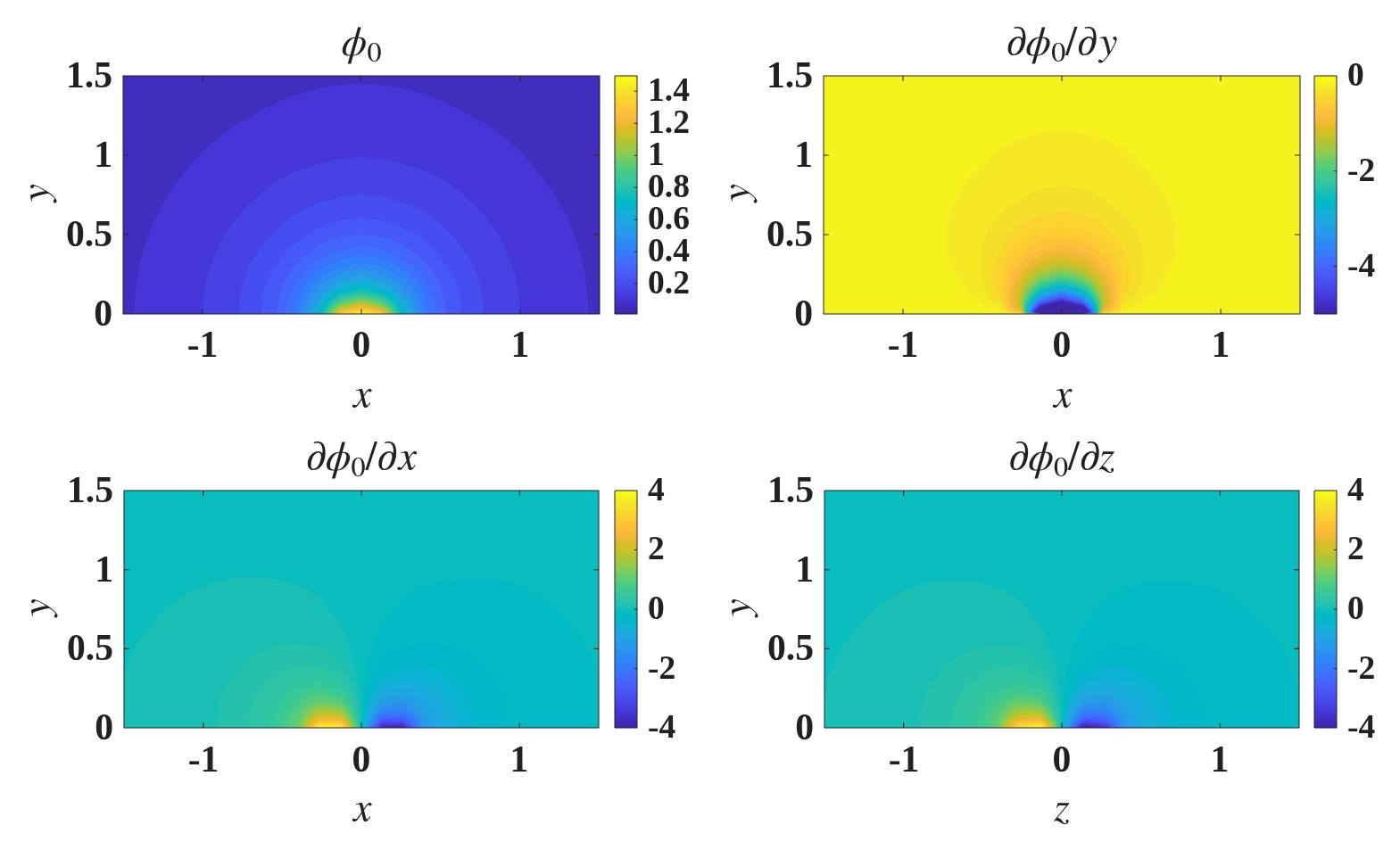} 
    \end{overpic}
    \caption{Blended auxiliary potential and Cartesian derivative weights in the $x$--$y$ and $z$--$y$ planes through the source at $(x_0,y_0,z_0)=(0,0,0)$. The probe radius is $a=0.2$, and the blending parameters are $(r_s,y_s,r_e,y_e,\delta_{\mathrm{blend}})=(0.8,13.0,1.2,13.5,0.1)$. Coordinates and lengths are scaled by the inflow boundary-layer thickness $\delta$.}
    \label{fig:phi0_deri_mid_span}%
\end{figure}

For the quadrature, we blend the Cartesian derivative components of the disk and point-source solutions using the same weight. Differentiating the blended scalar potential would also produce a term proportional to $\boldsymbol{\nabla}w$, so the stored vector weights can have nonzero divergence within the transition region. Figure~\ref{fig:phi0_deri_mid_span} shows representative sections of the blended potential and weights. The change of branch in $\max(s_r,s_y)$ gives a change in slope along $s_r=s_y$, and the resulting blending effects can contribute to the pressure reconstruction residual.

\subsection{Computation of PPM terms}
The surface and volume integrals in Eq.~\eqref{eq:partitions} are evaluated component by component in the form
\begin{equation}
    \int_\Gamma f\,g\,\mathrm{d}S
    \qquad\text{or}\qquad
    \int_\Omega f\,g\,\mathrm{d}\mathcal{V},
    \label{eq:quadrature}
\end{equation}
where $f$ is the corresponding flow factor, $g$ is a component of the auxiliary derivative weights, and $\Gamma$ denotes the portion of $\partial\Omega$ being integrated. For the wall surface integrals, the weights and area elements are evaluated using the wall's projection onto the $x$--$z$ plane. For the volume integrals, the instantaneous wall position is used to determine the fluid portion of cells intersected by the panel.

The flow-related quantity $f$ is obtained from the simulation grid, and the auxiliary weight $g$ can be evaluated at the quadrature points. In the surface quadrature, $f$ is treated as constant on each face, while $g$ is averaged over that face. Thus,
\begin{equation}
    \int_\Gamma f\,g\,\mathrm{d}S
    \approx \sum_{i,j} f_{ij}\,\overline{g}_{ij}\,\Delta S_{ij},
    \label{eq:num_quadrature}
\end{equation}
where $f_{ij}$ is the flow factor assigned to face $\Gamma_{ij}$ and $\Delta S_{ij}$ is the face area.
Where Gauss--Legendre quadrature is used, the face average is approximated by a two-dimensional tensor-product rule~\cite{Beer2008BEM},
\begin{equation}
    \overline{g}_{ij}
    =\frac{1}{\Delta S_{ij}}\int_{\Gamma_{ij}}g\,\mathrm{d}S
    \approx \frac{1}{4}\sum_{k,\ell=1}^{4}w_k w_\ell\,g_{ij;k\ell}.
    \label{Gauss_quadrature}
\end{equation}
Here, $g_{ij;k\ell}$ is evaluated at the corresponding Gauss point and $w_k$ and $w_\ell$ are the one-dimensional weights on $[-1,1]$. The volume rule uses the same approach with three Gauss points per coordinate. The surface and volume rules therefore use $4\times4$ and $3\times3\times3$ points and have polynomial exactness of degrees seven and five in each coordinate, respectively.

We use Gauss--Legendre quadrature near the source, where the auxiliary weights vary most rapidly. This region extends over the full domain height within $|x-x_0|\leq30\Delta x$ and $|z-z_0|\leq30\Delta z$. The probe radius is $a=0.2\delta$, corresponding to approximately $1.54\Delta x$. Outside the near-source region, the weights vary more gradually, and we use a single quadrature point at the face or cell center. For a volume cell intersected by the panel, we estimate the fluid fraction from the intersection of the cell's vertical centerline with the instantaneous wall. The cell is trimmed at that height, and its fluid portion supplies the volume used in the PPM integral. This treatment retains near-wall fluid cells when the panel deflects below the undeformed wall elevation.

The flow fields are periodic in the spanwise direction, so we extend the PPM integration domain by repeating the simulation data on both sides of the original span. For a spanwise period $L_z$, adding $n$ copies on each side gives an integration width of $(2n+1)L_z$. This moves the outer side boundaries farther from the pressure evaluation points, where the auxiliary derivative weights are smaller.

\begin{figure}[hbt!]
    \centering
    \begin{subfigure}{1.0\textwidth}
        \centering
        \includegraphics[height=0.2\textheight,
        trim={0 0 0 0}, clip]{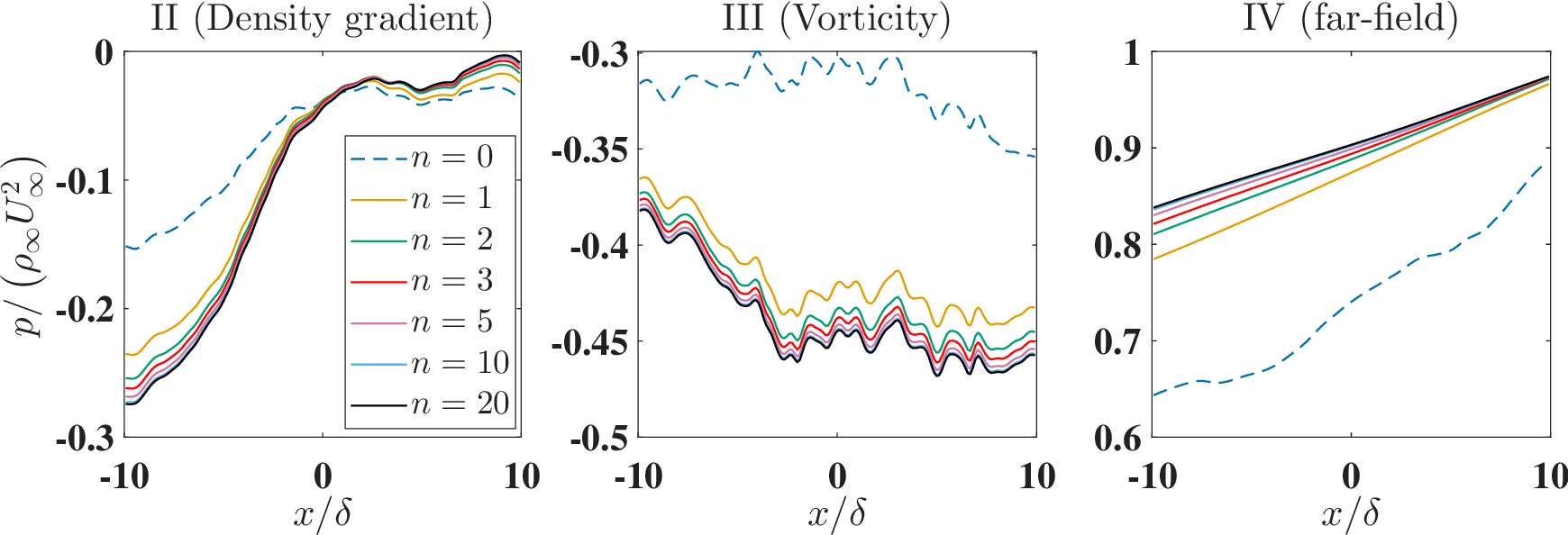}
        \caption{}
    \end{subfigure}
    
    \vspace{0.5cm}
    \begin{subfigure}{1.0\textwidth}
        \centering
        \includegraphics[ height=0.2\textheight,
        trim={0 0 0 0}, clip]{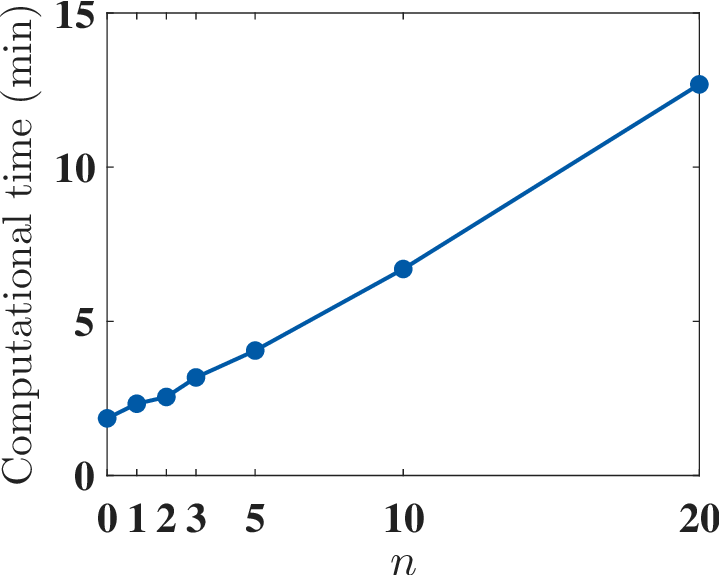}
        \caption{}
    \end{subfigure}
    \caption{Sensitivity of the PPM calculation to the spanwise integration width for one STBLI-Rc snapshot. The original span is extended by $n$ periodic copies on each side. (a) Streamwise profiles of terms II, III, and IV, averaged over the spanwise pressure evaluation points. (b) Computation time per snapshot as a function of $n$.}
    \label{fig:n_periodic_conv}%
\end{figure}

Figure~\ref{fig:n_periodic_conv} compares terms II, III, and IV and the corresponding computation time for a single STBLI-Rc snapshot evaluated at $154\times44$ pressure locations. The profiles change most when the first copies are added and become more closely spaced as the extension increases, although some sensitivity remains at $n=3$. The postprocessing was performed on an AMD Ryzen Threadripper 7970X workstation with 32 physical cores using 32 OpenMP threads. The figure shows a computation time of roughly 3 minutes at $n=3$ and 13 minutes at $n=20$, and we use $n=3$ for the subsequent analysis as a compromise between profile sensitivity and cost.

On the flat reference domain, the auxiliary weights depend on position relative to the source and are independent of the flow snapshot. Because the grid spacing is uniform in $x$ and $z$, we tabulate the reference weights around one source and translate the table to each pressure evaluation point. Outside the tabulated region, the weights are evaluated directly from the analytical point-source solution in Eq.~\eqref{eq:phi_0_solution}.

The flow derivatives used in the PPM integrands are evaluated with the sixth-order compact finite-difference scheme used in the flow solver, including periodic differentiation in the spanwise direction. One-sided stencils are used near the nonperiodic simulation boundaries. The exclusion of the outer grid layers limits the influence of these boundary stencils on the retained integrals.
Among the surface terms, the explicit flow derivatives enter the physical and artificial viscous contributions. The viscous contributions from the non-wall boundaries are small in the cases examined, while term IV is evaluated directly from pressure, density, and velocity. Near the panel, the volume integrals use the fluid fraction of each cut cell as described above.

When the panel deflects downward, some fluid cells lie below the undeformed wall elevation $y=0$, outside the half-space in which the reference kernel is defined. Omitting these cells increases the reconstruction residual because the auxiliary weights are largest near the pressure evaluation point. To retain this part of the fluid volume, we map the physical wall-normal coordinate $y$ to a reference coordinate $Y$ while keeping $x$ and $z$ fixed.

Using $y_w(x,z)$ for the instantaneous wall elevation, the mapping is
\begin{equation}
    Y(x,y,z)=
    \begin{cases}
        y_{\mathrm{eq}}\dfrac{y-y_w(x,z)}{y_{\mathrm{eq}}-y_w(x,z)},
        & y_w(x,z)\leq y\leq y_{\mathrm{eq}},\\[6pt]
        y, & y\geq y_{\mathrm{eq}}.
    \end{cases}
    \label{eq:eta}
\end{equation}
The reference coordinate satisfies $Y=0$ at the deformed wall and $Y=y$ at and above the matching height $y_{\mathrm{eq}}$. The mapping height is chosen above the wall so that $Y$ increases monotonically with $y$ throughout the mapped region.

\begin{figure}[hbt!]
    \centering
    \begin{overpic}[width=0.8\linewidth]{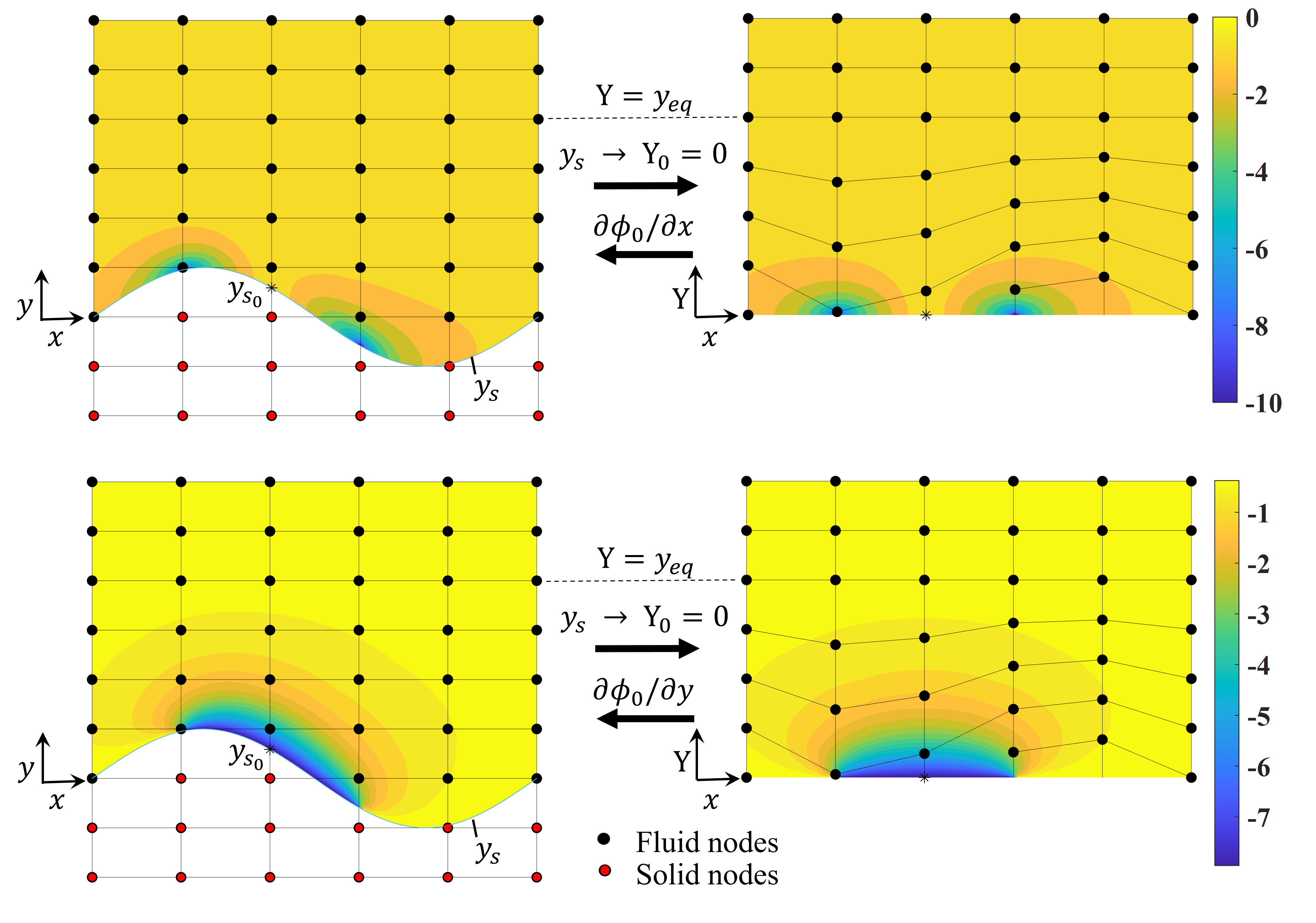} 
    \end{overpic}
    \caption{Evaluation of the auxiliary derivative weights on the deformed wall using the flat reference coordinates in Eq.~\eqref{eq:eta}. The reference weights are evaluated at $(x,Y,z)$ (right) and assigned to the corresponding physical locations $(x,y,z)$ (left), with the streamwise and vertical components shown in the top and bottom rows, respectively. The wall $y=y_w$ maps to $Y=0$, and $(x_0,y_{s_0})$ marks the pressure evaluation point in the physical plane. The illustration uses $(\Delta x,\Delta y)=(0.2,0.2)$, a probe radius of $0.2$, a sinusoidal wall-displacement amplitude of $0.2$, and $y_{\mathrm{eq}}=0.8$.}    \label{fig:phi0_mapping}%
\end{figure}

Figure~\ref{fig:phi0_mapping} illustrates how the reference weights are evaluated at mapped locations and assigned to the corresponding points in the physical domain. If $\boldsymbol{g}_0$ denotes the reference derivative weights, the quadrature uses
\begin{equation}
    \boldsymbol{g}(x,y,z)
    =\boldsymbol{g}_0\bigl(x,Y(x,y,z),z\bigr).
\end{equation}
This procedure evaluates each reference component at the mapped position and uses the resulting vector directly in the surface and volume integrals.

For comparison, the physical gradient of a composed scalar $\Phi(x,y,z)=\phi_0(x,Y(x,y,z),z)$ would be
\begin{equation}
    \boldsymbol{\nabla}\Phi
    =
    \left(
        \partial_x\phi_0+\partial_Y\phi_0\,\partial_xY,\,
        \partial_Y\phi_0\,\partial_yY,\,
        \partial_z\phi_0+\partial_Y\phi_0\,\partial_zY
    \right),
\end{equation}
with the derivatives of $\phi_0$ evaluated at $(x,Y,z)$. The quadrature uses the reference components directly, so the chain-rule factors in this expression are absent from $\boldsymbol{g}$. Consequently, the mapped weights can depart from the divergence-free gradient field and the normalized wall-source distribution used in the exact pressure identity.

We assess reconstruction closure by comparing the sum of the seven terms in Eq.~\eqref{eq:ppm} with the surface pressure obtained directly from the same simulation. The independent blending of the derivative components and their evaluation on the mapped domain can introduce departures from the exact auxiliary field. These departures can vary with the local wall displacement and slope, and the use of the projected wall area can change the effective weighting of the pressure probe.

The residual can also reflect differences between the pressure sampled from the simulation and the ideal disk average, the placement and treatment of the truncated boundaries, and errors in quadrature or finite-difference derivatives. In addition, the stresses reconstructed for postprocessing may differ from the discrete stresses used in advancing the flow solution. The time-averaged residual is examined in Sec.~\ref{sec:PPM_STBLI}.

\subsection{Pressure partitioning of the STBLI simulations}\label{sec:PPM_STBLI}

We apply the PPM to the adiabatic, cooled, and heated compliant-panel simulations. We first assess how closely the sum of the partitions reproduces the mean surface pressure and examine which terms change with the thermal boundary condition. We then use space--time correlations and wavenumber--frequency spectra to compare the propagation of fluctuations along the panel midspan, and use local pressure spectra to examine the low-frequency response near the onset of the interaction.

\begin{figure}[hbt!]
    \centering
    \includegraphics[height=0.18\textheight,
        trim={0 0 48 0}, clip]{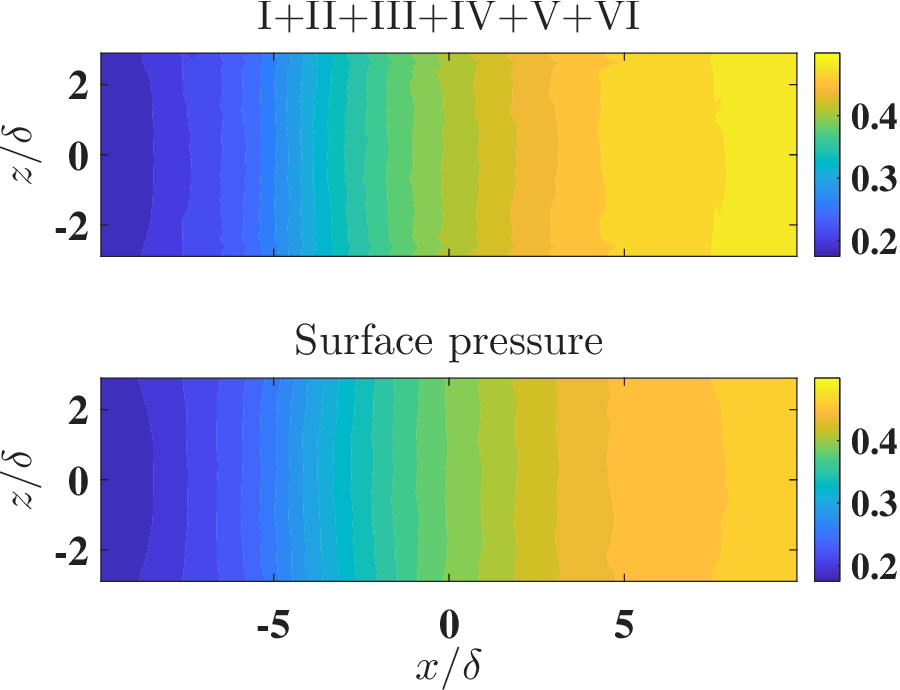}
    \hspace{5mm}
    \includegraphics[ height=0.18\textheight,
        trim={50 0 0 0}, clip]{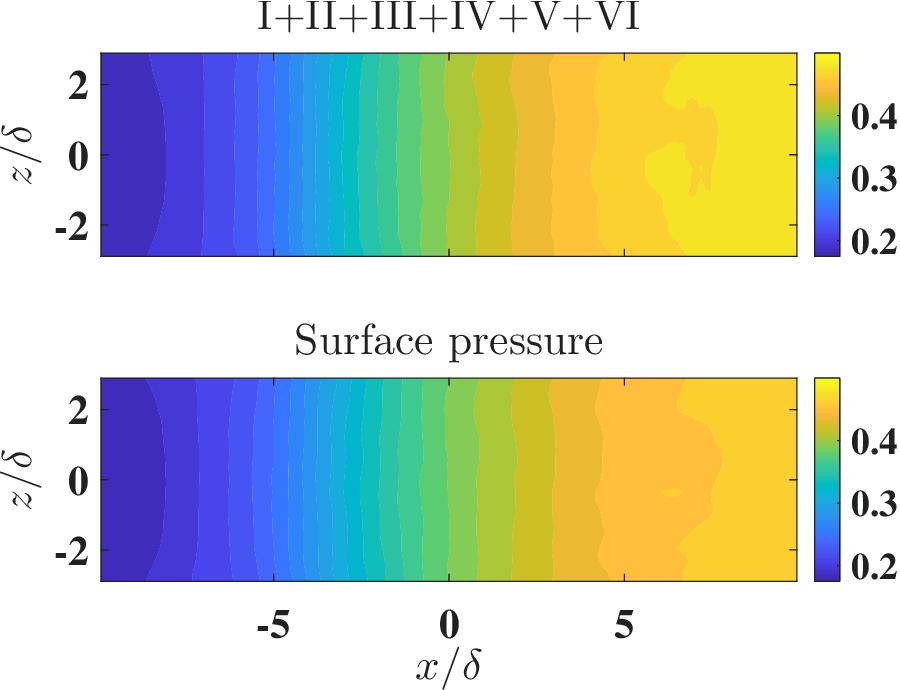}
        \hspace{5mm}
    \includegraphics[ height=0.18\textheight,
        trim={50 0 48 0}, clip]{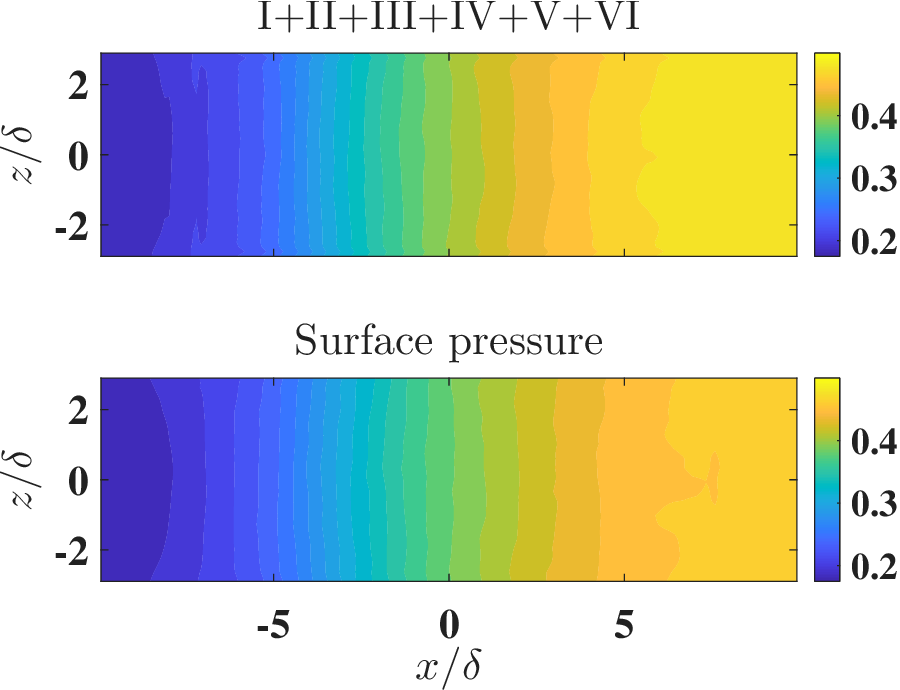}
    \caption{Time-averaged surface pressure reconstructed from the PPM terms (top) and sampled directly from the simulations (bottom). From left to right, the cases are heated (STBLI-FHc, $T_{bw}/T_r=1.418$), adiabatic (STBLI-FAc, zero back-face heat flux), and cooled (STBLI-FCc, $T_{bw}/T_r=0.582$).}
    \label{fig:PPM_p_contours}%
\end{figure}

Figure~\ref{fig:PPM_p_contours} compares the time-averaged pressure reconstructed by summing the seven terms in Eq.~\eqref{eq:partitions} with the surface pressure sampled directly from the simulations. The evaluation points span $-10<x/\delta<10$ and $-3<z/\delta<3$. The reconstruction follows the mean pressure rise through the interaction for all three thermal conditions.
The magnitude of the mean pressure discrepancy increases from nearly zero upstream to about $0.026$ in units of $\rho_\infty U_\infty^2$ near $x/\delta\approx7.3$, in the downstream part of the panel where the deflection is predominantly downward. This location is consistent with a greater sensitivity to how the reference kernel is evaluated over the deformed surface. The discrepancy also includes the numerical and pressure-sampling effects discussed in the preceding subsection.

\begin{figure}[hbt!]
    \centering
    \begin{subfigure}{1.0\textwidth}
        \centering
        \includegraphics[ width=0.7\textwidth,
        trim={0 40 0 22}, clip]{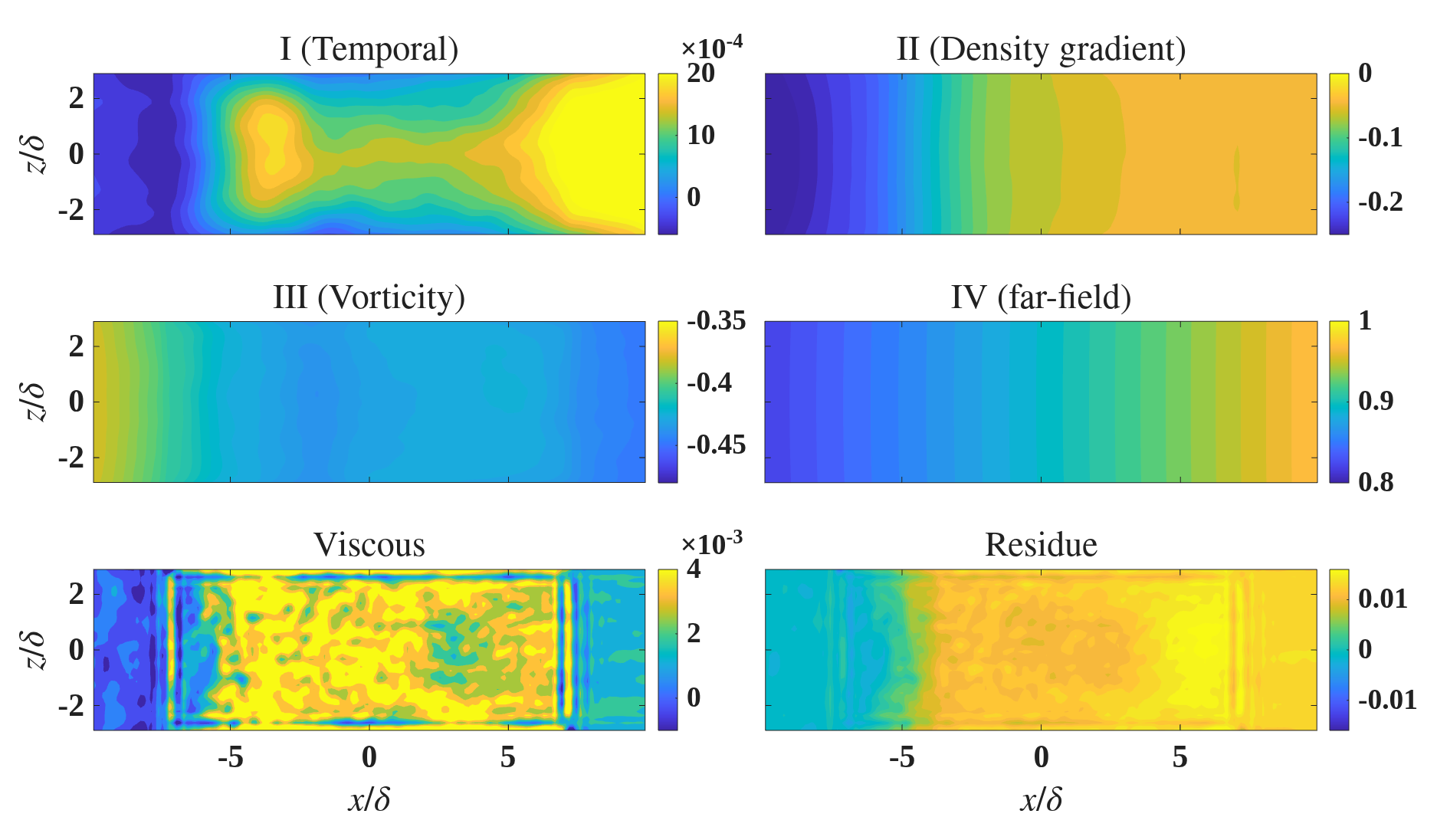}
        \caption{}
    \end{subfigure}
    \begin{subfigure}{1.0\textwidth}
        \centering
        \includegraphics[width=0.7\textwidth,
        trim={0 40 0 0}, clip]{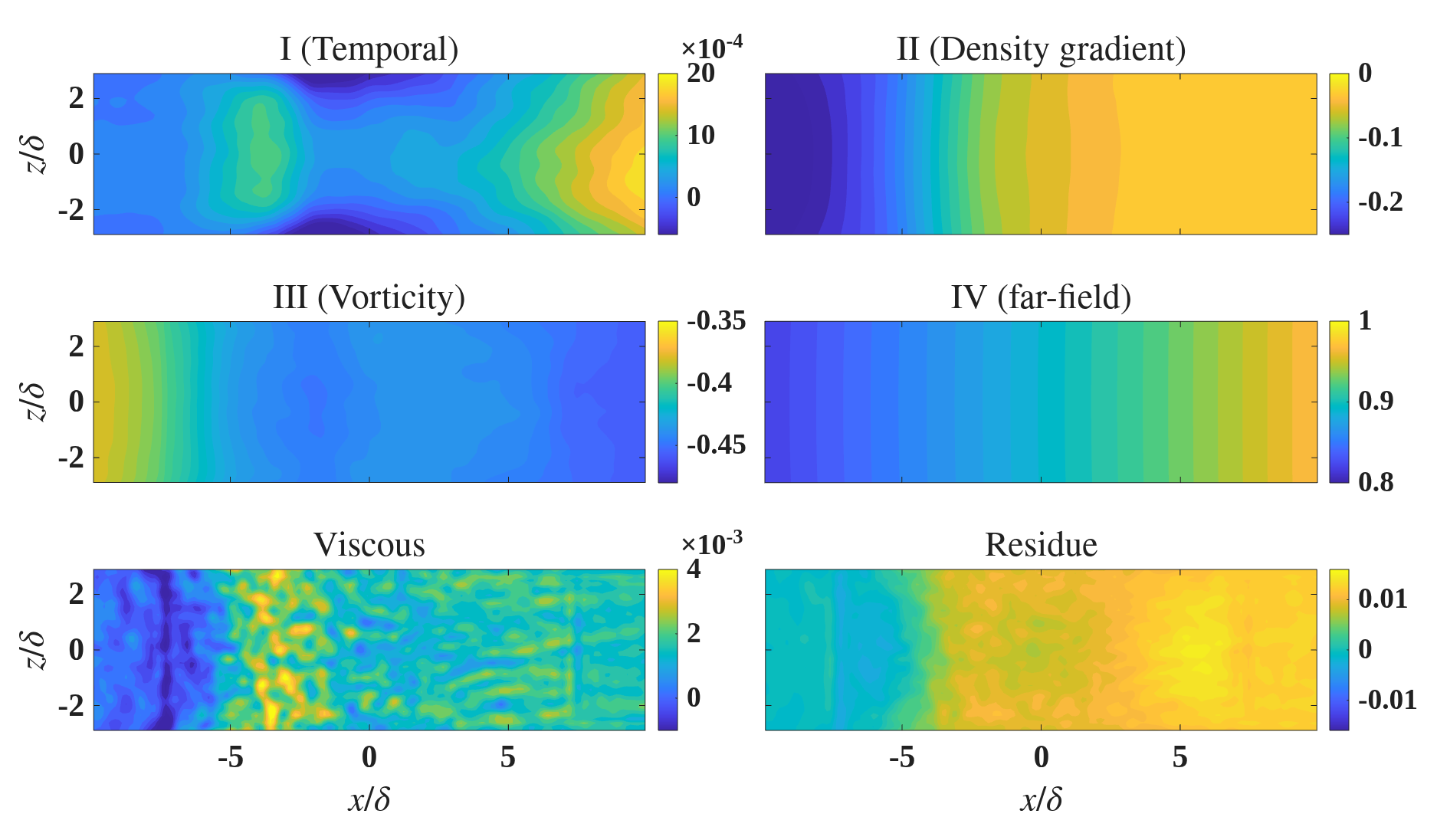}
        \caption{}
    \end{subfigure}
    \begin{subfigure}{1.0\textwidth}
        \centering
        \includegraphics[width=0.7\textwidth,
        trim={0 18 0 0}, clip]{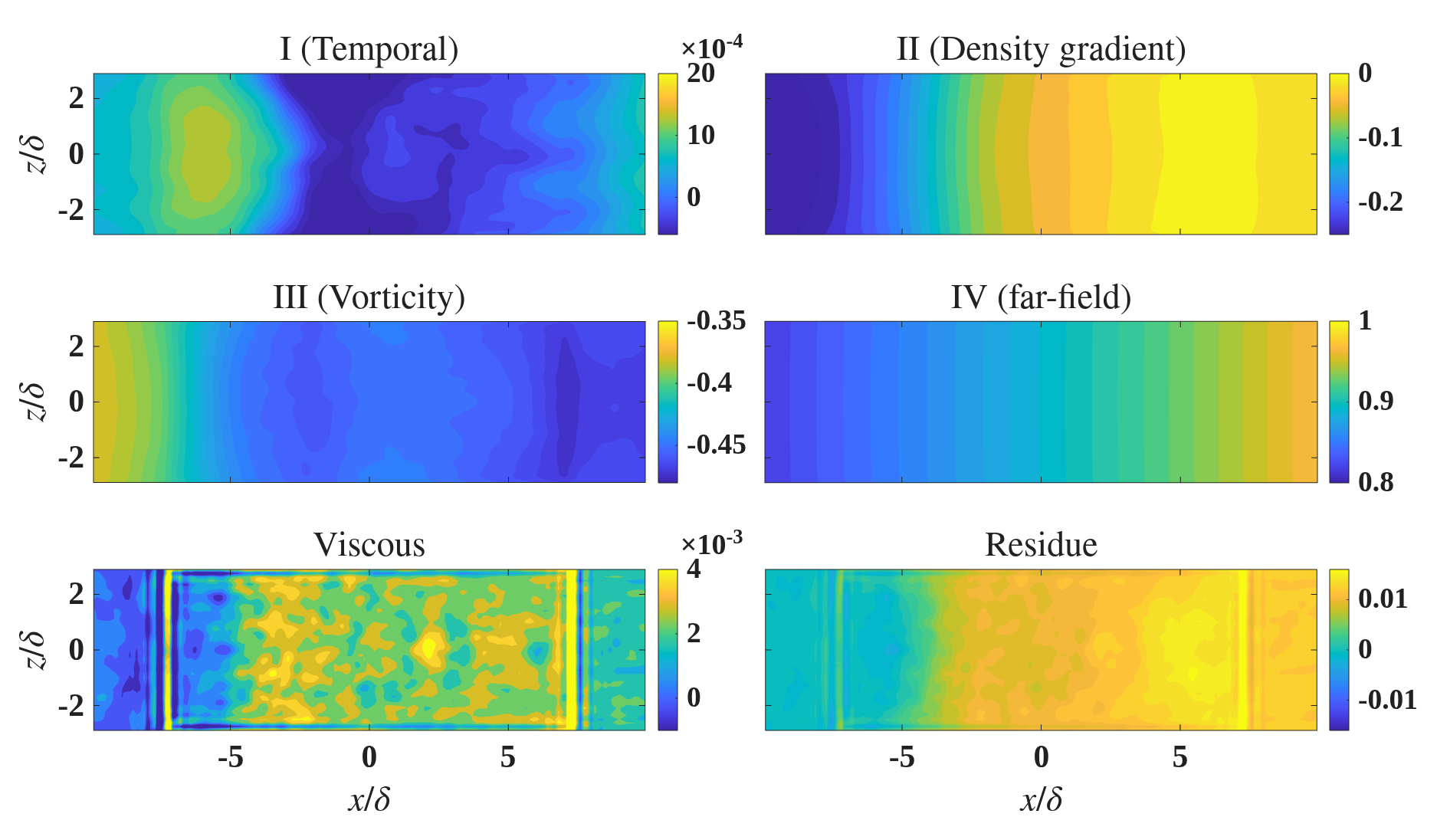}
        \caption{}
    \end{subfigure}
    \caption{Time-averaged PPM contributions and pressure reconstruction residual on the surface for the heated (top, STBLI-FHc, $T_{bw}/T_r=1.418$), adiabatic (middle, STBLI-FAc), and cooled (bottom, STBLI-FCc, $T_{bw}/T_r=0.582$) cases.}
    \label{fig:PPM_contours}%
\end{figure}

Figure~\ref{fig:PPM_contours} compares the time-averaged partitions and reconstruction residual for the three thermal conditions. The largest mean contributions come from the density-gradient (II), vorticity (III), and boundary (IV) terms, while the temporal term (I) and the physical viscous contribution (V+VI) have magnitudes of order $10^{-3}$ in the plotted pressure normalization. The artificial-viscosity contribution (VII) is small in the mean reconstruction. Term IV, labeled far field in the figures, contains the pressure and kinetic-energy contributions on the non-wall boundaries and the kinetic-energy contribution at the moving wall. 

The temporal term is more pronounced downstream in the heated case. Within the physical viscous contribution, the wall integral in term V is the principal contribution, with smaller contributions from term VI and from the non-wall portions of term V. The viscous contours for the cooled and heated cases also show the outline of the compliant panel. This pattern is consistent with changes in wall temperature and fluid viscosity across the panel edges, which affect the viscosity-weighted velocity gradients in the wall integral of term V.

\begin{figure}[hbt!]
    \centering
     \raisebox{0.1\textheight}{%
        \includegraphics[height=0.2\textheight]{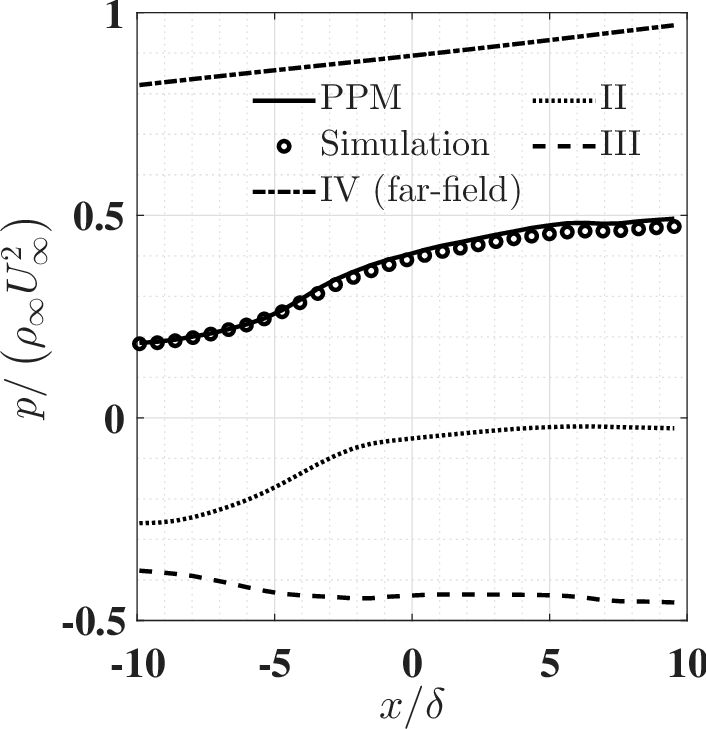}
    }
    \hspace{2mm}
    \includegraphics[height=0.4\textheight]{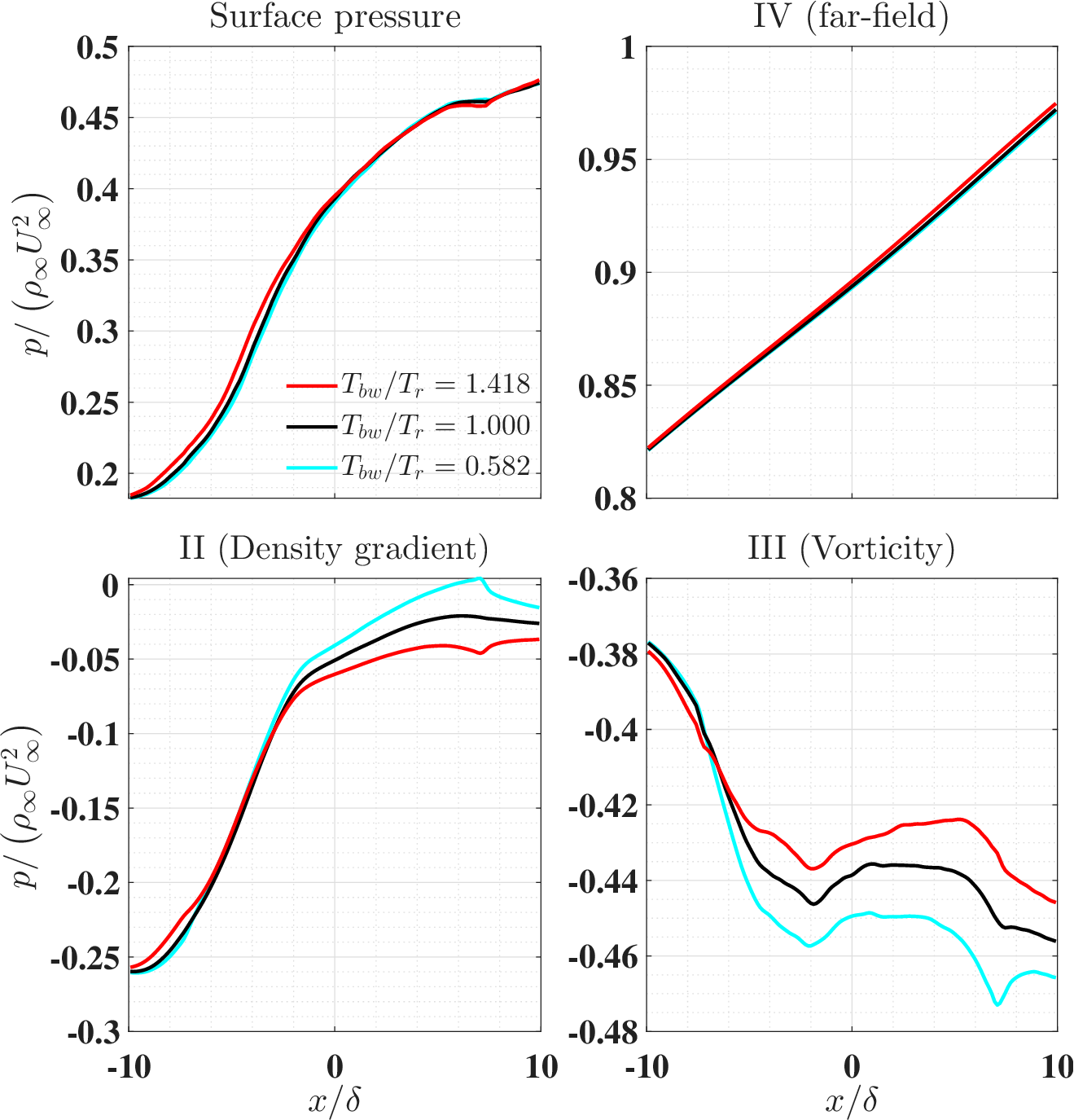}
    \caption{Time-averaged surface pressure and PPM contributions along the panel midspan. Left: reconstructed and directly sampled pressure for the adiabatic case (STBLI-FAc), together with terms II, III, and IV. Right: comparison of the mean pressure and these three terms for the adiabatic, cooled, and heated panels.}
    \label{fig:mid-span_line_PPM}%
\end{figure}

Figure~\ref{fig:mid-span_line_PPM} compares the mean surface pressure and its largest partition contributions along the midspan. The mean pressure and term IV remain close across the three thermal conditions, while the density-gradient and vorticity terms show clearer differences. The density-gradient contribution is negative near the onset of the interaction at $x/\delta\approx-10$, where the mean pressure begins to rise. It becomes less negative through the separated region and approaches a plateau downstream of reattachment, at $x/\delta\gtrsim-0.1$.
The density-gradient and vorticity profiles are similar upstream. Differences among the thermal cases become apparent between separation and reattachment for the density-gradient term and near separation, at $x/\delta\approx-6$, for the vorticity term. The change in slope of the cooled and heated density-gradient profiles near $x/\delta\approx7$ occurs close to the downstream edge of the compliant panel, where the wall becomes rigid and the surface thermal condition changes.

Downstream of separation, cooling makes the density-gradient contribution less negative and the vorticity contribution more negative. These opposing changes help explain why the individual partitions respond more visibly to cooling than the mean surface pressure does.

\begin{figure}[hbt!]
    \centering
    \begin{overpic}[width=0.85\linewidth]{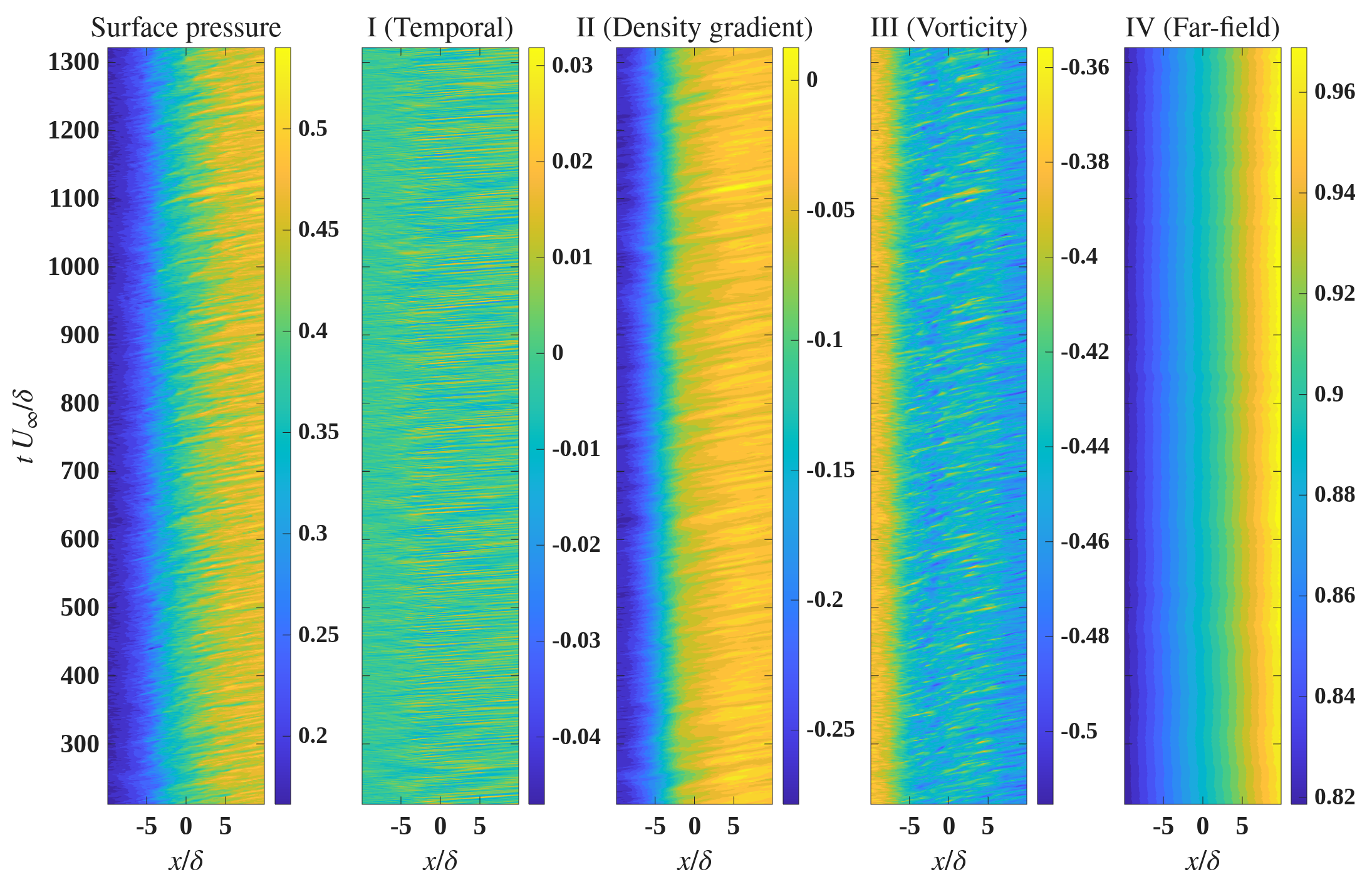} 
    \end{overpic}
    \caption{Space--time maps of surface pressure and selected PPM terms along the panel midspan for the adiabatic compliant case STBLI-FAc.}
    \label{fig:time_history_of_terms}%
\end{figure}

Figure~\ref{fig:time_history_of_terms} shows how the surface pressure and its partitions vary along the midspan in the adiabatic case. The records were acquired at a sampling frequency of $f_s\delta/U_\infty=0.714$, with the same rate used for the cooled and heated cases. Inclined bands in the surface-pressure map indicate downstream motion of coherent pressure patterns.
Similar bands are visible in the temporal, density-gradient, and vorticity terms, while the time variation in the boundary term is weaker on the plotted scale. The cooled and heated cases show similar space--time patterns. We quantify their apparent propagation speeds using the correlations below.

We estimate the propagation speed of the surface-pressure and partition fluctuations using a normalized space--time correlation, following Kim and Hussain \cite{kim1993space_time_correlation},
\begin{equation}
    R(x,\Delta x,\Delta t)
    =
    \frac{
        \left\langle q'(x,t)\,
        q'(x+\Delta x,t+\Delta t)\right\rangle_t
    }{
        q'_{\mathrm{rms}}(x)\,
        q'_{\mathrm{rms}}(x+\Delta x)
    }.
    \label{eq:correlation}
\end{equation}
Here, $q'$ is the fluctuation of pressure or of an individual partition about its local time mean, and $q'_{\mathrm{rms}}$ is the local root-mean-square fluctuation. The brackets denote a time average, and $\Delta x$ and $\Delta t$ are the streamwise and temporal lags.

\begin{figure}[hbt!]
    \centering
    \includegraphics[height=0.35\textheight]{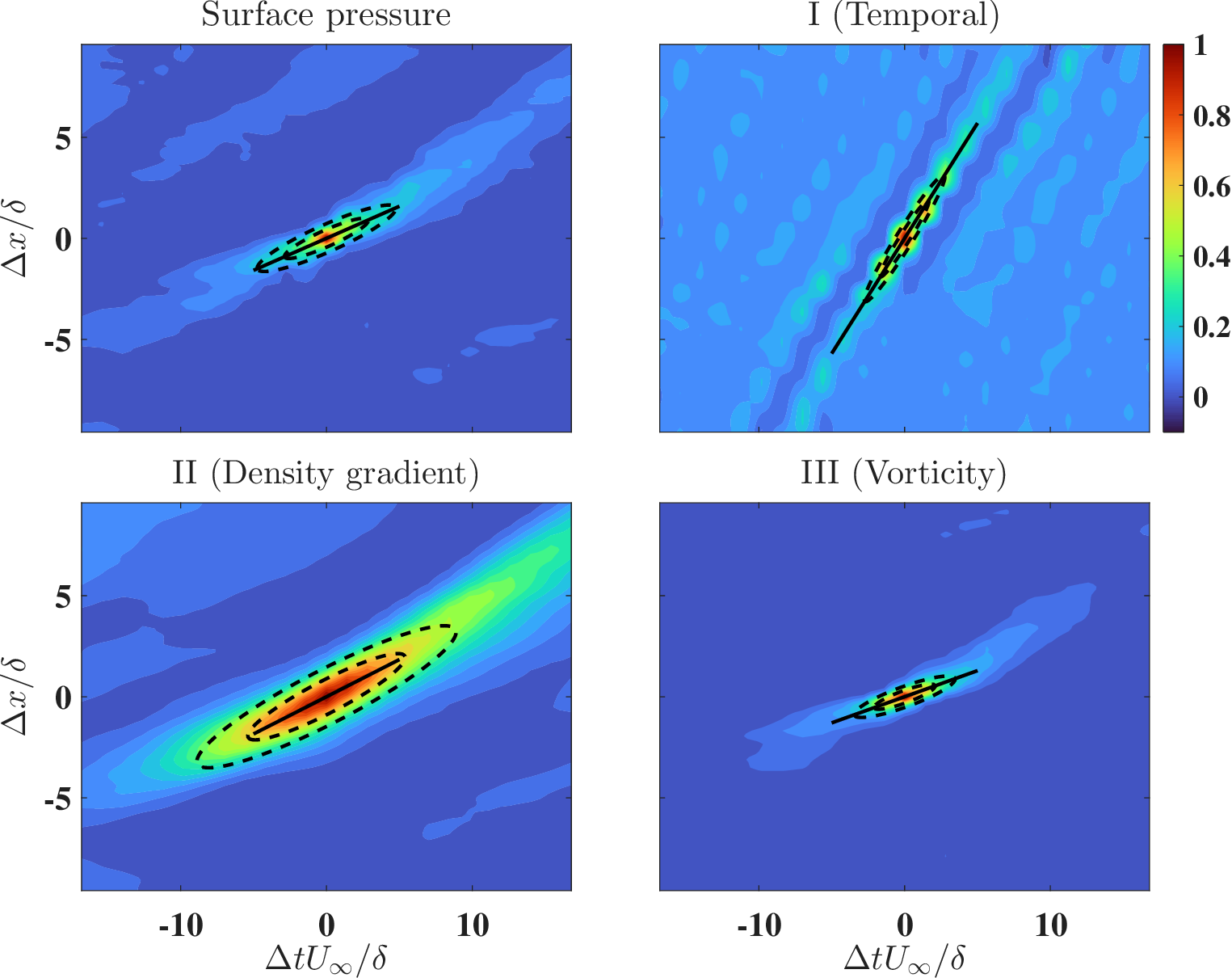}
    \caption{Space--time correlations of surface pressure and terms I--III at the midspan station $x/\delta=0.32$ for STBLI-FAc. The dashed ellipses show the two-dimensional Gaussian fits, and the solid lines mark their major axes. The estimated propagation speed $U_p/U_\infty$ is obtained from the ratio of the normalized streamwise and temporal lags along each major axis.}
    \label{fig:prop_speed_R_map}%
\end{figure}

\begin{figure}[hbt!]
    \centering
    \raisebox{0.05\textheight}{%
     \includegraphics[ width=0.25\textwidth,
        trim={0 0 0 0}, clip]{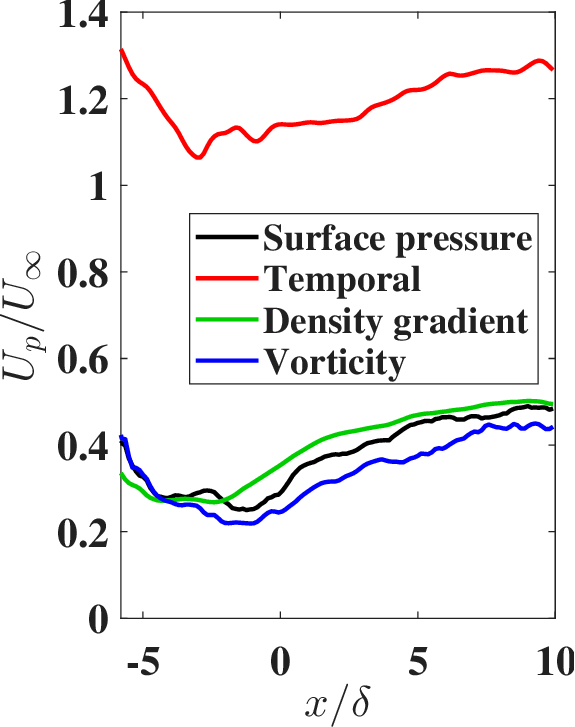} 
    }
    \hspace{4mm}
    \includegraphics[ width=0.5\textwidth,
        trim={0 0 0 0}, clip]{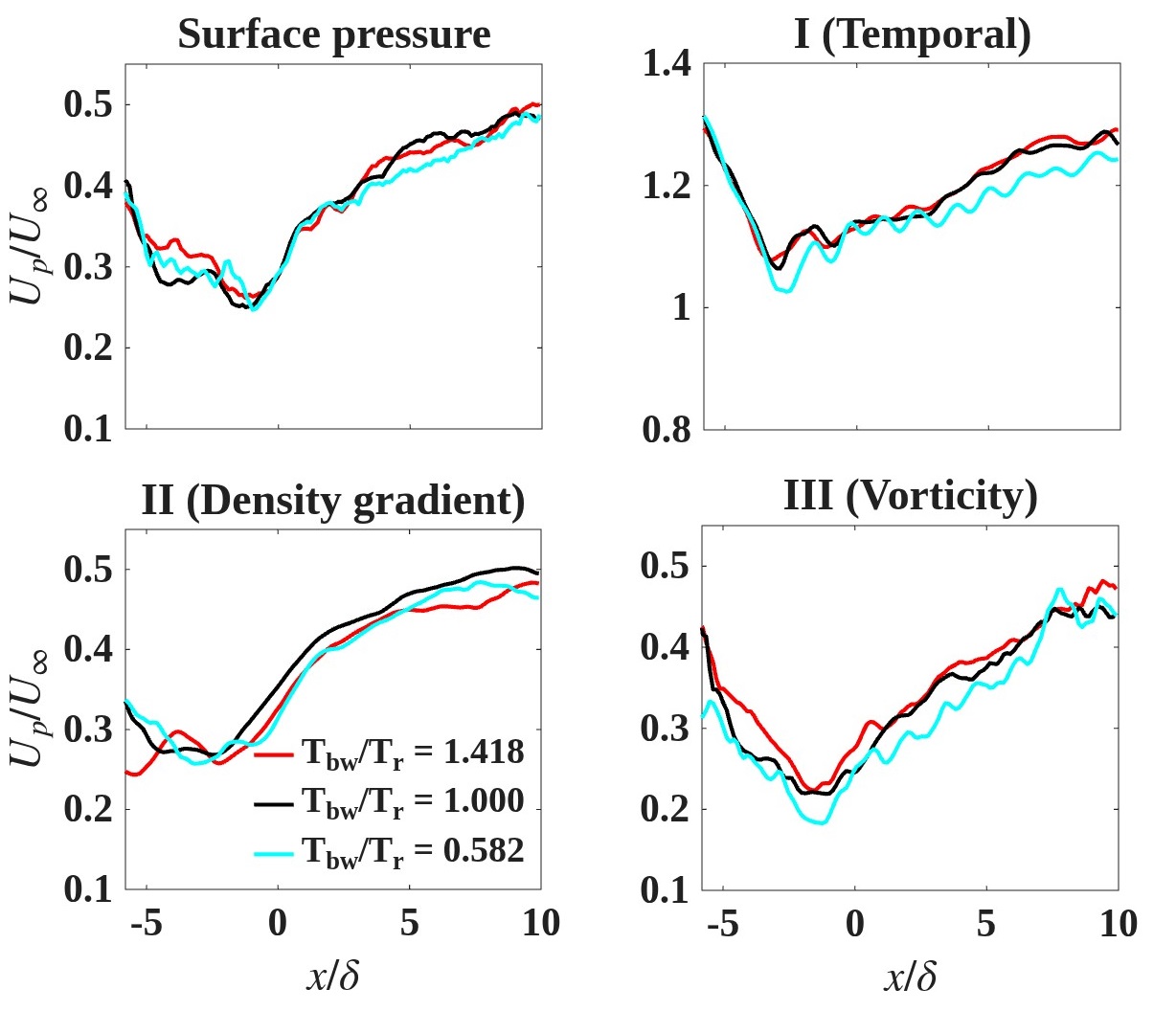} 
    \caption{Midspan propagation speeds estimated from the major axes of the space--time correlation fits. Left: surface pressure and terms I--III for the adiabatic case STBLI-FAc. Right: comparison of the same quantities for the adiabatic, cooled, and heated panels.}
    \label{fig:prop_speed}%
\end{figure}

Figure~\ref{fig:prop_speed_R_map} shows the correlation maps and the corresponding two-dimensional Gaussian fits. We use the orientation of the major axis of each fit to estimate $U_p/U_\infty$ as the ratio of the streamwise lag $\Delta x/\delta$ to the time lag $\Delta t U_\infty/\delta$ along that axis. The inclined correlation lobes indicate downstream propagation of the pressure and partition patterns.
The temporal term has a distinct space--time correlation despite its small contribution to the mean pressure. Its estimated pattern speed is approximately $1.05\lesssim U_p/U_\infty\lesssim1.3$, while the surface pressure and the density-gradient and vorticity terms give values of approximately $0.2\lesssim U_p/U_\infty\lesssim0.5$ over the retained streamwise range (Fig.~\ref{fig:prop_speed}).

The estimated speeds generally decrease within the separated region and rise farther downstream (Fig.~\ref{fig:prop_speed}). Some of the station-to-station variation may reflect the finite record used to estimate the correlations. We evaluate the correlations along the midspan to retain a common sampling line across the three cases, given the spanwise variation of the deformation of the clamped panel.
Upstream of $x/\delta=-5.8$, the correlation lobes are too weak to give reliable Gaussian orientations, so the speed profiles are shown only downstream of this station. The three thermal cases follow similar trends through the retained part of the separated region and downstream of reattachment. Differences among the thermal cases are small compared with the streamwise changes in each profile.

To identify the scales associated with the propagation seen in the correlations, we compute wavenumber--frequency spectra along the midspan over $-10<x/\delta<10$~\cite{Yang2022kf_spectrum,FoleyY2011kf_spectrum}. The two-dimensional Fourier transform of a fluctuation $q'(x,t)$ is
\begin{equation}
    \widehat{q'}(k,f)
    =\iint q'(x,t)\exp[-\mathrm{i}(kx-2\pi f t)]\,\mathrm{d}x\,\mathrm{d}t,
\end{equation}
where $k$ is the streamwise angular wavenumber and $f$ is the temporal frequency in cycles per unit time. The squared modulus of $\widehat{q'}$ gives the spectral power as a function of wavenumber and frequency.

A ridge in the spectrum identifies a band of wavenumbers and frequencies with a consistent propagation signature. For $k\ne0$, a point on the ridge has phase velocity $U_{\mathrm{ph}}=2\pi f/k$, while the local slope gives the spectral streak-speed estimate $U_{\mathrm{streak}}=2\pi\,\mathrm{d}f/\mathrm{d}k$. The two estimates coincide for a straight ridge through the origin.

\begin{figure}[hbt!]
    \centering
     \includegraphics[ width=1\textwidth,
        trim={0 37 0 0}, clip]{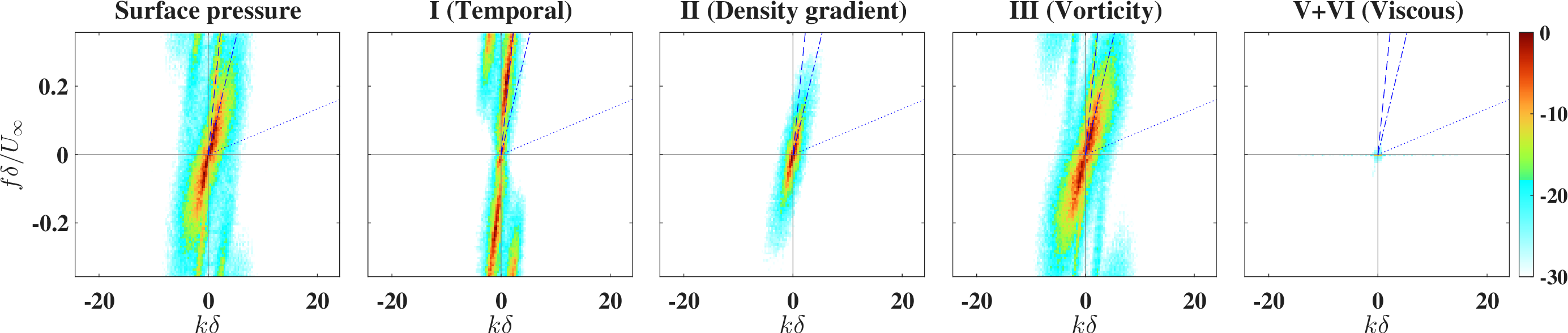} 
     
    \includegraphics[ width=1\textwidth,
        trim={0 37 0 22}, clip]{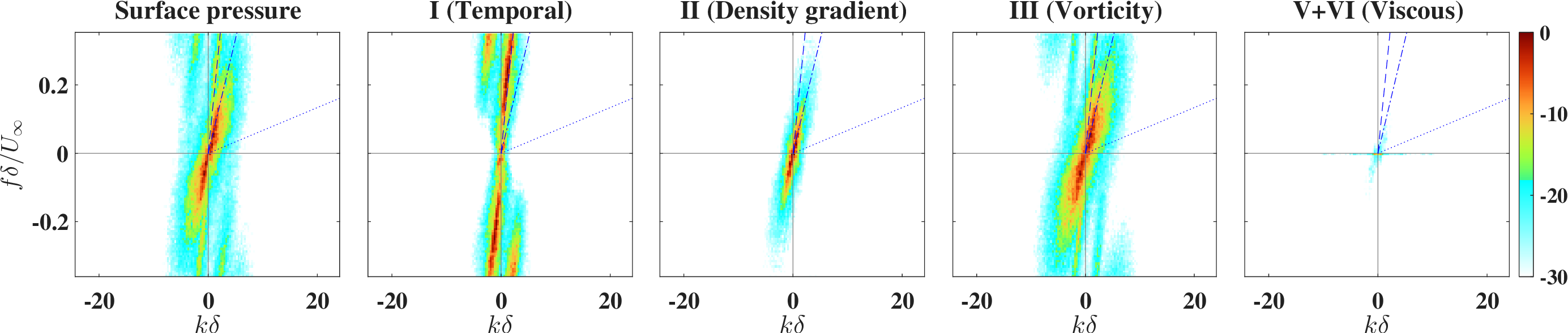} 
    
    \includegraphics[ width=1\textwidth,
        trim={0 0 0 22}, clip]{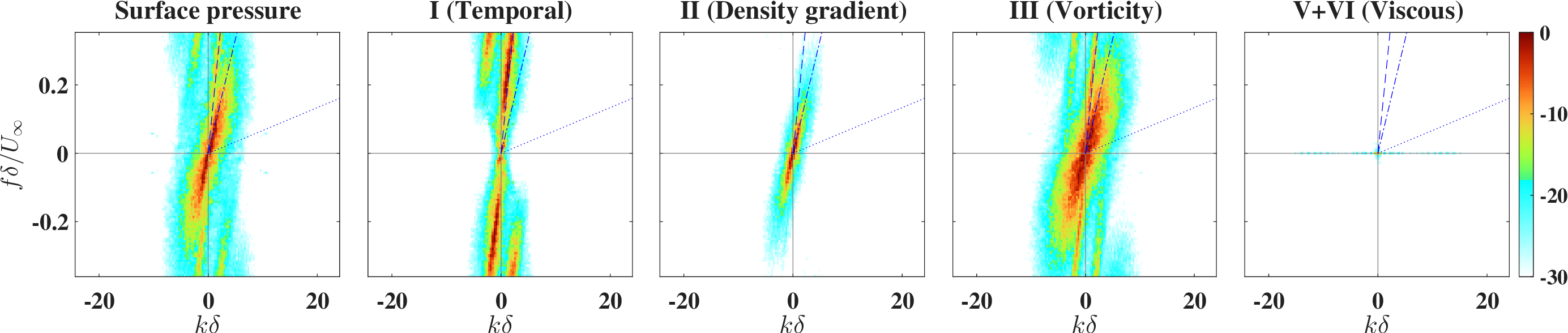}
    \caption{Wavenumber--frequency spectra of surface-pressure and PPM fluctuations along the midspan over $-10<x/\delta<10$. From top to bottom, the cases are heated (STBLI-FHc, $T_{bw}/T_r=1.418$), adiabatic (STBLI-FAc), and cooled (STBLI-FCc, $T_{bw}/T_r=0.582$). Colors show $10\log_{10}(P/P_{\max})$ for each spectrum. The dotted, dash-dotted, and dashed guides denote $U_{\mathrm{ph}}/U_\infty=0.042$, $0.420$, and $1.000$, respectively.}
    \label{fig:kf_power_spectra}%
\end{figure}

The spectra in Fig.~\ref{fig:kf_power_spectra} are estimated using 22 time segments, each containing one-eighth of the record, with $66.67\%$ overlap between adjacent segments. The sampling interval is $1.4\,\delta/U_\infty$, and the full record spans approximately $1.1\times10^3\,\delta/U_\infty$. Each segment is tapered with a Tukey window of shape parameter $\alpha=0.3$ to reduce spectral leakage. A Hamming window gave similar ridge patterns.
Each map shows the spectral power $P(k,f)$ in relative decibels, $10\log_{10}(P/P_{\max})$, with $P_{\max}$ taken from the spectrum displayed in that panel. The maps therefore compare ridge locations and the distribution of energy within each spectrum.

The surface-pressure spectrum has a broad ridge with a slope corresponding to $U_{\mathrm{streak}}/U_\infty\approx0.42$ and two secondary ridges with slopes corresponding to approximately $1.2$. These estimates fall within the slower and faster ranges obtained from the space--time correlations, respectively. The secondary ridges reach the upper frequency limit of the sampled data, so the available record constrains how far they can be followed in the spectrum.

The slower ridge corresponds to approximately $10u_\tau$, using the inflow friction velocity. This estimate is comparable to the near-wall convection speeds reported for velocity and vorticity perturbations in turbulent channel flow~\cite{kim1993space_time_correlation,Cao2008convection_velocity}. For pressure disturbances, Kim and Hussain~\cite{kim1993space_time_correlation} reported a somewhat higher value of about $12.5u_\tau$.

Within the displayed spectral range, the temporal term is associated mainly with the faster ridges, and the density-gradient term shows the clearest signature of the slower ridge. The vorticity spectrum shows both signatures, with the faster ridge more visible in the normalized map for the cooled case. The physical viscous terms have power concentrated near the origin, at small resolved wavenumbers and frequencies.

\begin{figure}[hbt!]
    \centering
     \includegraphics[ width=1\textwidth,
        trim={0 37 0 0}, clip]{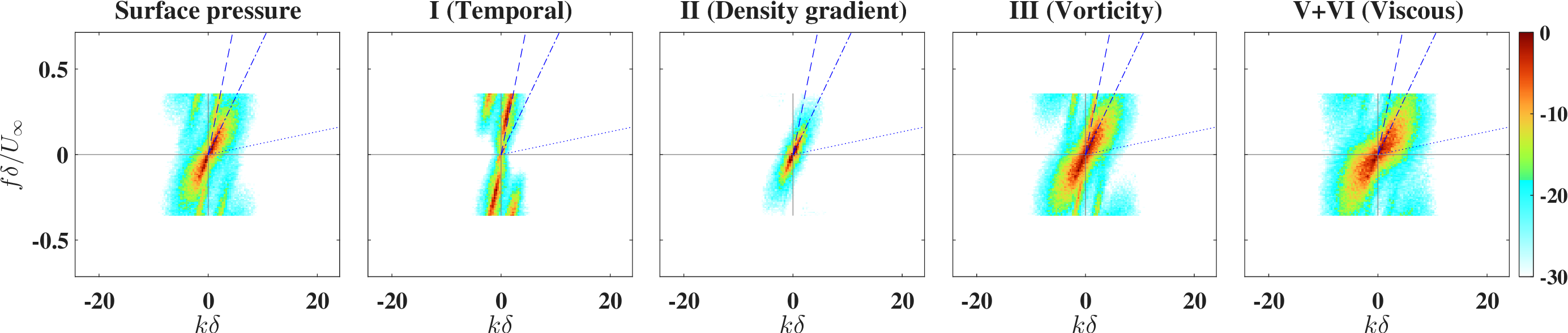} 
    
    \includegraphics[ width=1\textwidth,
        trim={0 0 0 22}, clip]{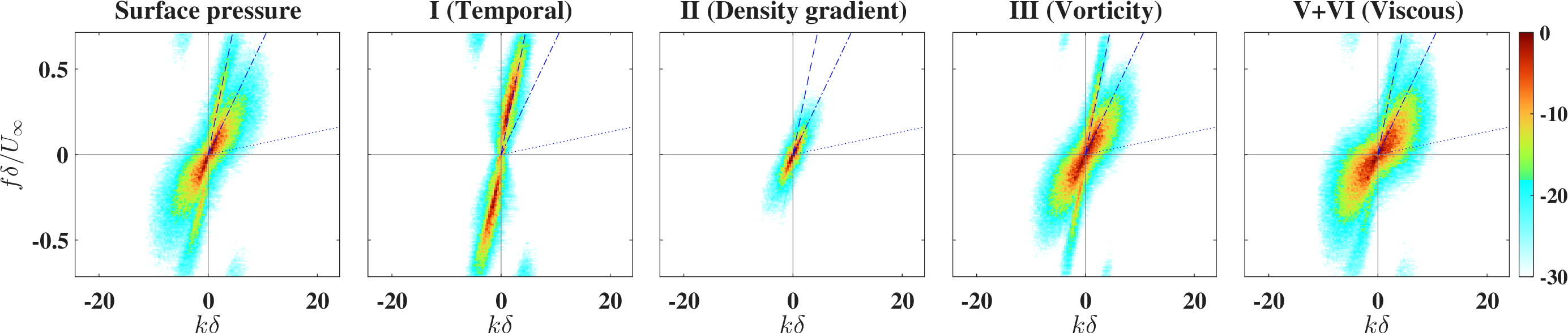}
    \caption{Temporal sampling check for the rigid-wall case STBLI-Rc. Wavenumber--frequency spectra of surface pressure and PPM fluctuations along the midspan over $-10<x/\delta<10$ are compared at $\Delta t=1.4\,\delta/U_\infty$ (top) and $0.7\,\delta/U_\infty$ (bottom). The dotted, dash-dotted, and dashed guides denote $U_{\mathrm{ph}}/U_\infty=0.042$, $0.420$, and $1.000$, corresponding to $u_\tau$, $10u_\tau$, and $U_\infty$, respectively.}
    \label{fig:kf_sampling_check}%
\end{figure}

The sampling interval $\Delta t U_\infty/\delta=1.4$ gives a temporal Nyquist limit of $f_N\delta/U_\infty\approx0.357$. For constant-speed lines at $U/U_\infty=1.2$ and $0.42$, this limit is reached at $|k|\delta\approx1.87$ and $5.34$, respectively. The streamwise sampling interval $\Delta x/\delta=0.13$ gives a spatial Nyquist limit of $|k|\delta\approx24.17$, and the spectral bin spacings are $\Delta k\,\delta\approx0.315$ and $\Delta f\,\delta/U_\infty\approx0.0076$. To check for sampling frequency effects, Fig.~\ref{fig:kf_sampling_check} compares the rigid-wall case STBLI-Rc at sampling intervals of $1.4\,\delta/U_\infty$ and $0.7\,\delta/U_\infty$ over the same record duration. The secondary ridge persists even at the finer sampling interval.

\begin{figure}[hbt!]
    \centering

    \includegraphics[ width=0.8\textwidth,
        trim={0 53 0 0}, clip]{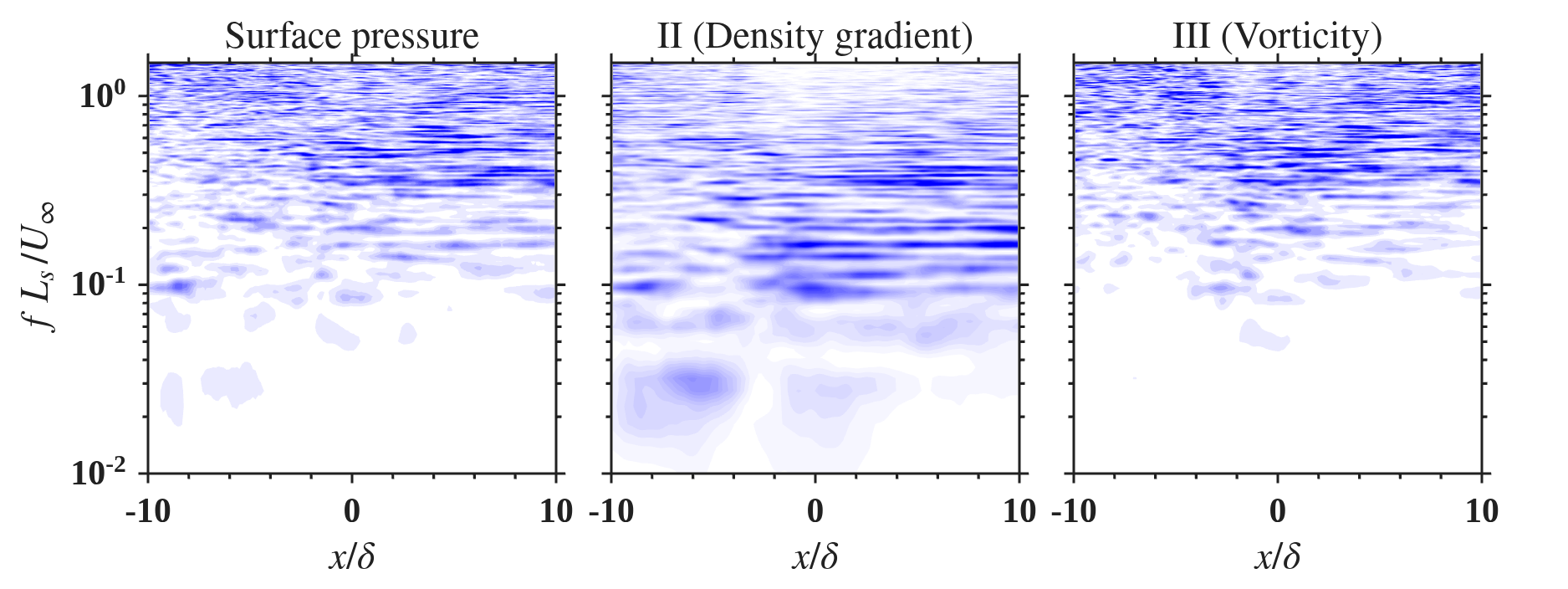} 

    \includegraphics[ width=0.8\textwidth,
        trim={0 53 0 34}, clip]{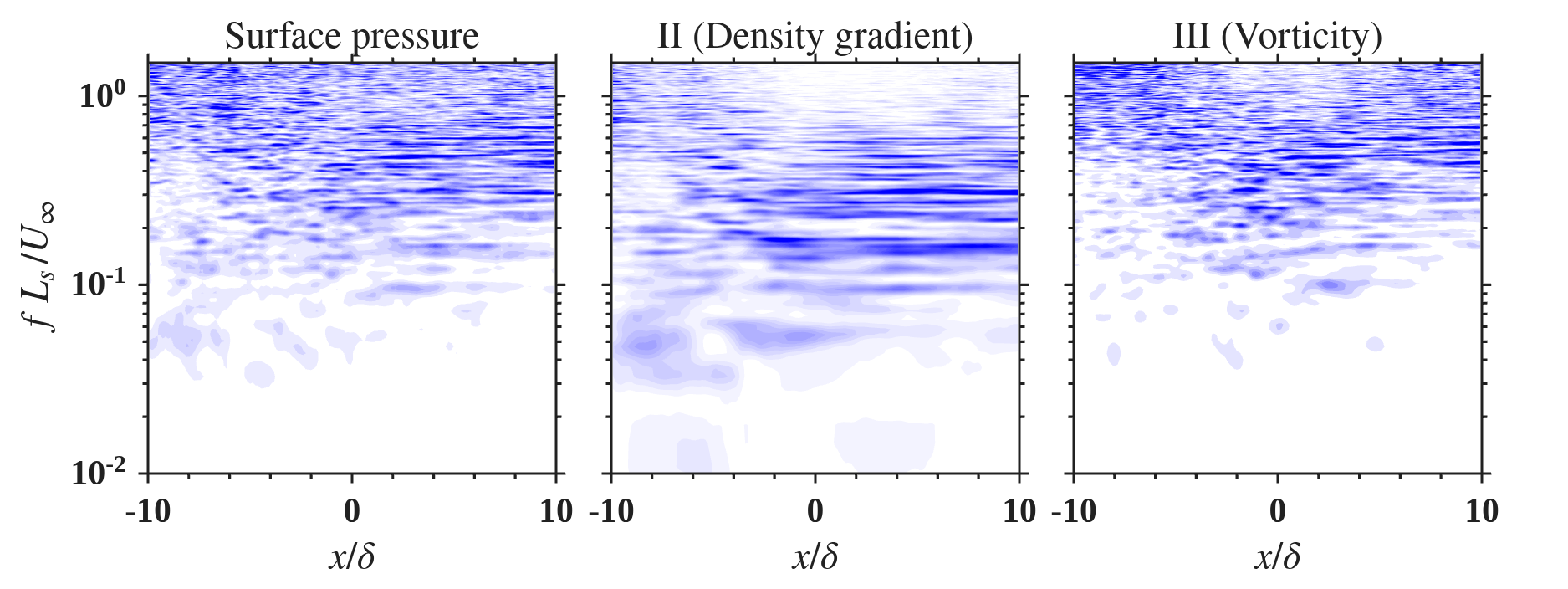} 

    \includegraphics[ width=0.8\textwidth,
        trim={0 0 0 34}, clip]{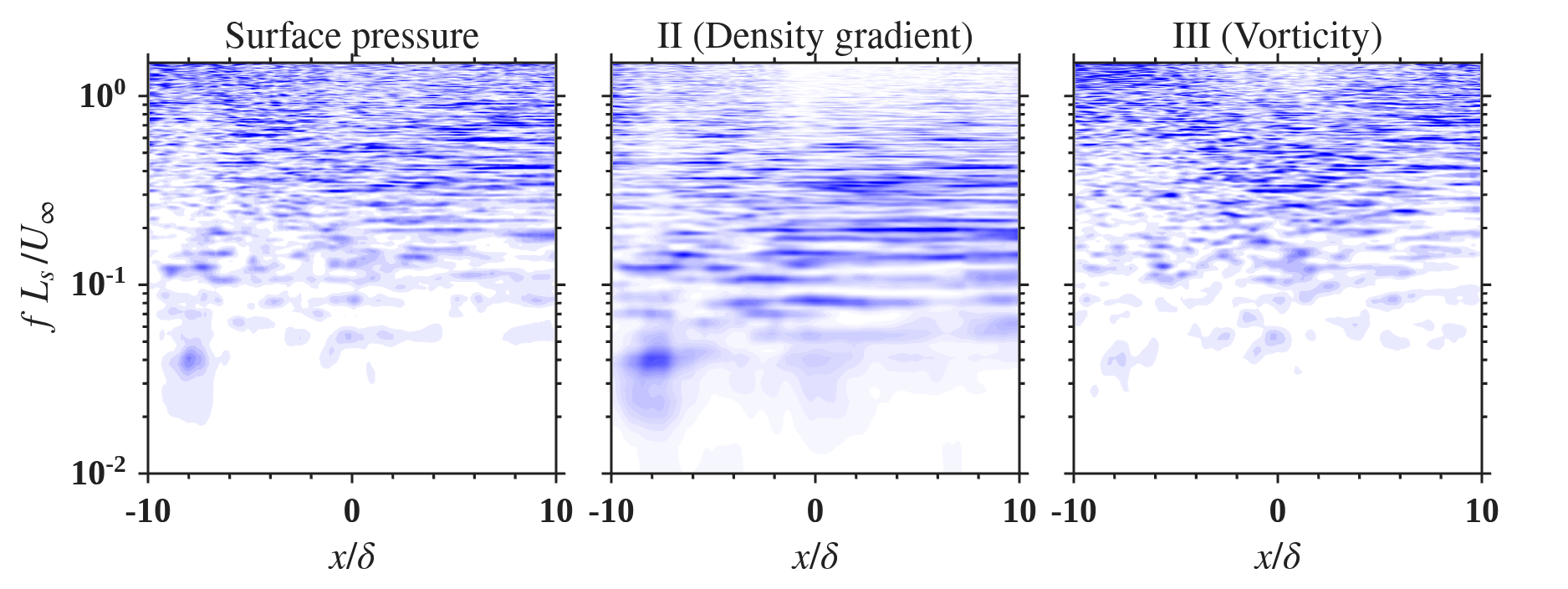} 
    \caption{One-sided premultiplied power spectral densities of surface-pressure, density-gradient, and vorticity fluctuations along the midspan. Each spectrum is normalized by the variance of that quantity at the same streamwise station. From top to bottom, the cases are heated (STBLI-FHc), adiabatic (STBLI-FAc), and cooled (STBLI-FCc). All maps use the same color limits, $[0,3]$.}
    \label{fig:PSD_PPM}%
\end{figure}

Figure~\ref{fig:PSD_PPM} shows the local spectra of the surface pressure and the density-gradient and vorticity terms. The one-sided PSDs are estimated using Welch's method with three Hamming-windowed segments, each spanning half the record, and $50\%$ overlap between adjacent segments. The sampling interval is $1.4\,\delta/U_\infty$ and the record duration is approximately $1.1\times10^3\,\delta/U_\infty$. The plotted quantity is $fS_{qq}(x,f)/\langle q'^2(x,t)\rangle_t$, where $S_{qq}$ is the one-sided PSD of the quantity being examined.
For all three thermal conditions, the surface-pressure maps show a low-frequency feature near the onset of the interaction at $x/\delta\approx-10$, in the range $10^{-2}\lesssim St_{L_s}\lesssim10^{-1}$. These maps are less smooth than the rigid-wall spectra in Fig.~\ref{fig:rigid_adia_PSD}, which use a longer record and spanwise averaging.

The Strouhal number is defined as $St_{L_s}=fL_s/U_\infty$, where $L_s$ is the distance between the mean separation and reattachment locations. For the compliant cases, these locations are estimated from the sign changes of the time-averaged midspan skin-friction coefficient obtained with the immersed boundary method described in Sec.~\ref{sec:STBLI_over_rigid_wall}. The reported Strouhal numbers therefore use a separation length estimated at the production-grid resolution. We use the spectra to identify the frequency band and streamwise extent of the low-frequency feature.

Near the onset of the interaction, the density-gradient term shows a pronounced low-frequency feature in the same band as the surface-pressure spectrum. The corresponding feature is weaker in the normalized vorticity spectrum and is particularly faint for the heated panel. Farther downstream, for $x/\delta\gtrsim-6$, the density-gradient maps also show elevated power in the band $10^{-1}\lesssim St_{L_s}\lesssim1$ for all three thermal conditions.
The variance normalization shows how the power of each quantity is distributed across frequency at a given station. Quantifying how much of the surface-pressure variance is associated with a frequency band would also require the absolute partition spectra and their cross-spectra, including contributions involving the reconstruction residual.

The partitioning shows that the mean pressure can remain similar across the thermal cases even where the density-gradient and vorticity contributions change. The fluctuation analysis distinguishes a slower propagation signature shared by the surface pressure and the density-gradient and vorticity terms from a faster signature that is clearest in the temporal term. The density-gradient spectrum also shares the low-frequency feature of the surface pressure near interaction onset, while the midspan propagation-speed estimates vary little across the three thermal conditions within and downstream of the separated region.

\section{Conclusion}
We investigated shock-wave/turbulent-boundary-layer interaction at Mach~2 over a clamped compliant panel with adiabatic, cooled, and heated back-face conditions. A partitioned fluid--thermal--structure interaction framework couples a finite-difference compressible flow solver with a finite-element thermoelastic solver through the exchange of aerodynamic loads, panel motion, and thermal conditions at the interface. The solid model accounts for thermal expansion and the resulting stresses using fixed material properties. We assessed the flow solver using rigid-wall turbulent boundary-layer and shock-interaction cases before applying the coupled framework to the compliant panels.

The mean temperature differences were largest near the panel, particularly around the recirculating flow at shock impingement, while the upstream Reynolds stress profiles remained close across the three cases. Over the cooled panel, the density-weighted streamwise normal stress increased near $y^+\approx150$, in the same wall-normal region where the shear covariance was most negative. At the downstream station, the cooled and adiabatic stress profiles were close for $y^+<10$, with more visible differences farther from the wall. Thus, the changes in turbulence over the cooled panel persisted beyond its trailing edge, with their extent depending on the distance from the wall.

Around the recirculation region, heating reduced the peak streamwise normal stress relative to the adiabatic case, whereas cooling increased it. The heated case also showed lower spanwise normal stress over parts of the profile. The van Driest-transformed mean velocity deviated more from the adiabatic reference under heating than under cooling, both near the recirculation station and downstream over the rigid wall. These differences in the mean flow accompany changes in both wall temperature and panel motion.

The first POD mode had the largest eigenvalue weight in all three cases and primarily represented the mean deflected shape, which was retained in the displacement snapshots. Its largest magnitude occurred downstream of nominal shock impingement, consistent with the larger pressure difference across that part of the panel. Several higher-order modes showed more spanwise variation, and their time coefficients became more pronounced during parts of the later record.
Cooling increased the relative eigenvalue weights of modes 5--9. The third and fourth adiabatic patterns visually resembled the fourth and third cooled patterns, respectively, and the fifth adiabatic pattern resembled the eighth cooled pattern. The heated case remained closer to the adiabatic case in its leading mode shapes and relative eigenvalue weights, with more visible shape differences among modes 5--9.

We adapted the pressure partitioning method (PPM) to the three-dimensional turbulent interaction over the deforming panel. The reconstruction followed the mean pressure rise for all three thermal conditions, with the largest reported discrepancy of about $0.026\,\rho_\infty U_\infty^2$ near the downstream edge of the panel. The density-gradient, vorticity, and boundary terms gave the largest mean contributions. The mean temporal and physical viscous contributions were of order $10^{-3}\rho_\infty U_\infty^2$, approximately two to three orders of magnitude smaller than the larger mean terms.
The mean temporal term was more pronounced downstream in the heated case, and the viscous contours for both the heated and cooled cases showed the outline of the thermally active panel. Along the midspan, the mean surface pressure and the boundary term (IV) remained close across the three thermal conditions. Downstream of separation, cooling made the density-gradient contribution less negative and the vorticity contribution more negative. These changes act in opposite directions, helping to explain the weak variation in the total mean pressure across cases.

Space--time correlations and wavenumber--frequency spectra identified two ranges of downstream pattern speeds along the midspan. The surface pressure and the density-gradient and vorticity terms gave correlation-based speeds of approximately $0.2$--$0.5\,U_\infty$, while the temporal term gave approximately $1.05$--$1.3\,U_\infty$. The surface-pressure spectrum showed a broad ridge near $0.42\,U_\infty$ and faster secondary ridges near $1.2\,U_\infty$, consistent with these two ranges.
The density-gradient spectrum showed the clearest slower signature, and the temporal term was associated mainly with the faster ridges. Both signatures appeared in the vorticity spectrum, with the faster ridge more visible in the normalized map for the cooled case. The physical viscous spectrum was concentrated at small resolved wavenumbers and frequencies. Within and downstream of the separated region, the estimated speeds followed similar streamwise trends across the three thermal conditions.

Near the onset of the interaction, at $x/\delta\approx-10$, the normalized density-gradient spectrum showed a pronounced feature in the same low-frequency band as the surface pressure, $10^{-2}\lesssim St_{L_s}\lesssim10^{-1}$. The corresponding feature was weaker in the normalized vorticity spectrum and particularly faint for the heated panel. The shared frequency band links the density-gradient term to the observed low-frequency signature, while quantifying its share of the pressure variance would require the absolute partition spectra and their cross-spectra.

Cooling and heating leave different signatures in the turbulent flow and in the panel deformation. Heating produces the larger departure in mean velocity, while cooling produces the clearer change in the relative weights of higher-order deformation modes. The mean surface pressure and midspan propagation speed estimates are similar across the thermal cases. Together, these results show why the thermal response is better understood by examining the loading, flow statistics, and panel motion together.

A systematic variation of cavity pressure, Young's modulus, thermal expansion coefficient, specific heat, and the back-face thermal condition would help identify which parameters govern the coupled response. Comparing oscillation amplitudes around each case's mean shape and tracking deformation patterns across cases would help establish how thermal loading affects the panel dynamics. Evaluating the thermally induced stress would also clarify its role in the clamped panel’s effective stiffness.

\section*{Author Contributions}
\textbf{Akash K. Mittal}: Validation of the STBLI simulations; conceptualization, methodology, software, investigation, data analysis, visualization, and writing---original draft for the pressure partitioning method (PPM) and its application to STBLI data.
\textbf{Al Shahriar}: Methodology, validation, software, investigation, and writing---original draft for the STBLI simulations.
\textbf{Kourosh Shoele}: Supervision, conceptualization, project administration, and writing---review and editing. All authors reviewed and approved the final manuscript.

\section*{Acknowledgments}
This study is partially funded by the Defense Advanced Research Projects Agency (DARPA) under Grant No. D19AP00035 and the National Science Foundation (NSF) under Award No. 2341192. The authors also acknowledge the support of the Research Computing Center at Florida State University, which provided the necessary resources to conduct the research reported in this paper.

\bibliographystyle{elsarticle-num}
\bibliography{bibliography}

\end{document}